\documentclass[acmsmall,screen,nonacm]{acmart}

\usepackage{style}

\setcopyright{acmlicensed}
\copyrightyear{2026}
\acmYear{2026}
\acmDOI{XXXXXXX.XXXXXXX}

\title{UCFX: Effects and Handlers for Universal Composability}
\author{Jesse Sigal}
\affiliation{
  \institution{The University of Edinburgh}
  \country{UK}
}
\author{Danel Ahman}
\affiliation{
  \institution{University of Tartu}
  \country{Estonia}
}
\author{Pooya Farshim}
\affiliation{
  \institution{Input Output}
  \country{Switzerland}
}
\author{Dylan Kerr}
\affiliation{
  \institution{The University of Edinburgh}
  \country{UK}
}
\author{Markulf Kohlweiss}
\affiliation{
  \institution{The University of Edinburgh}
  \country{UK}
}
\author{Sam Lindley}
\affiliation{
  \institution{The University of Edinburgh}
  \country{UK}
}
\author{Sabine Oechsner}
\affiliation{
  \institution{Vrije Universiteit Amsterdam}
  \country{The Netherlands}
}

\begin{document}

\begin{abstract}
The Universal Composability (UC) framework supports modular security reasoning
about cryptographic protocols. Its formal foundation is a system of interactive
Turing machines. These low-level state machines offer little support for
abstraction, making protocol descriptions cumbersome to write and
understand. Cryptographers therefore typically specify protocols and their
security goals in prose or informal pseudocode.
Ambiguities in these specifications can obscure control flow and adversarial
capabilities, allowing a security proof to establish guarantees that do not
match the intended goal.
We present UCFX, a typed language which uses effect handlers to express UC's
cooperative control flow and adversarial interaction. Its syntax and type system
enforce key constraints on communication between UC entities.
We prove type safety and provide an implementation to illustrate how
cryptographers can express, compose, and execute protocols and their security
models with precise semantics.
The expressiveness of UCFX is demonstrated by two case studies from the
cryptographic literature, a secure channel construction and a classic result
about the subtleties in defining security of digital signature schemes.
\end{abstract}

\maketitle{}

\section{Introduction}
\label{sec:intro}

The Universal Composability (UC)
framework~\citep{FOCS:Canetti01,EPRINT:Canetti00} is a standard setting for
security reasoning about cryptographic
protocols.
A protocol is proved secure by comparison with an \emph{ideal functionality}, a
simpler and trusted specification of the protocol's intended task. At a high
level, a protocol is deemed secure if no adversary can distinguish interacting
with the real protocol from interacting with the ideal functionality. A
UC-secure protocol provides security even under concurrent composition with other arbitrary protocols.
Moreover, the UC framework enables a modular security
analysis: Protocol components can be analyzed separately, and the
\emph{universal composition} theorem guarantees security of protocols formed as
composition of these components.

UC is used throughout cryptography and is now standard in the analysis of
complex protocols~\citep{DBLP:conf/provsec/GajekMPSS08,DBLP:conf/crypto/CanettiJSV22,DBLP:journals/joc/BadertscherMTZ24}. Its foundations, however, sit at a low level of abstraction.
Its traditional computational model is a system of interactive Turing machines (ITMs)
governed by numerous side conditions that the model itself does not enforce,
such as constraints on how machines are activated and how control passes between
them. Consequently, protocols and their security notions are usually written in
prose or informal pseudocode. This introduces the possibility of ambiguity and
underspecified behavior and obscures the intended behavior. For example, Roy
and Xu~\citep{PKC:RoyXu23} demonstrate that the widely used ideal functionality
$\mathcal{F}_\text{PAKE}$ for password-authenticated key exchange (PAKE)
protocols allows one to prove security of the trivial protocol that does not
send any messages between the two parties (and hence does not actually achieve
the intuition of key exchange).  Another example is the ideal functionality
\fsig\ for signature schemes, which went through a series of
iterations~\citep{canetti_universal_2002,backes_how_2004,TCC:CDLLR25} (\citet{TCC:CDLLR25} discuss four generations of \fsig).
Despite the best intentions of cryptographers, such prose descriptions of ideal
functionalities risk being imprecise and unfalsifiable; an ambiguous functionality is neither
testable nor a reliable basis for implementation.

We introduce UCFX, an expressive alternative to ITMs for
describing UC protocols, which enforces substantial UC side-conditions via syntactic and
type restrictions.
We specify UCFX as a typed, first-order calculus with an operational semantics and have
implemented it as a cryptographic programming language.
Our implementation enables cryptographers to succinctly describe protocols while
eliminating the ambiguity inherent in natural language and pseudocode
specifications. While our implementation does not (yet) enable formal
verification of UC-security per se, being executable aids the development
process cryptographers undertake when designing protocols.

UCFX makes essential use of effect
handlers~\citep{plotkin_pretnar_handlers_lmcs}, a language feature
for defining, composing, and interpreting user-defined computational effects.
One of the core effects of UC is a form of cooperative concurrency used to model
adversarial influence and leakage from the ITM model.
UC also employs mutable state and random sampling which are built-in effects in
UCFX.
Both are algebraic effects~\citep{goos_adequacy_2001} and thus compatible with
effect handlers.
The direct-style programming enabled by effect handlers support concise and
understandable UC protocols.

UCFX also facilitates understanding at scale. UC systems are composed of
multiple classes of entities (which we will call \emph{boxes}): functionalities,
protocols, simulators (or adversaries), and the environment. In UC, boxes are
uniformly modeled as interactive Turing machines and are differentiated by
proving suitable properties after the fact.
In UCFX, we separate the kind of box and encode some of their properties
structurally through syntax and typing.
Boxes are first defined and then their instances are combined into a larger
composite system.
In contrast, in traditional UC, multiple instances often map onto a single
Turing machine which must manually keep track of session IDs. The semantics of
messages containing distinct session IDs must then be manually maintained by the
Turing machine. Furthermore, the UC theorem does not a priori apply to the
composite system. For example, the system must respect certain messaging
disciplines not enforced statically by the model.
In UCFX, instances are distinct by design and the messaging discipline is
enforced by the syntax and type system. Thus, through the application of
elementary programming language concepts, we empower cryptographers to focus on
the important aspects of their protocols.

UCFX therefore complements a line of work whose main aim is to
mechanize UC proofs, including IPDL~\citep{gancher_core_2023},
ILC~\citep{liao_ilc_2019}, RILC~\citep{patrignani_universal_2024},
EasyUC~\citep{canetti_easyuc_2019}, and CryptHOL~\citep{basin_crypthol_2020},
where the drive towards machine-checked proof has often come at a cost of
expressivity or usability. The focus of this paper is to lay the foundations for
a clear conceptual model; full mechanized verification of UCFX is future work.

Concretely, we make the following \textbf{contributions}:
\begin{enumerate}[leftmargin=12pt]
	\item \textbf{Core calculus:}
  We describe a typed core calculus (UCFX) for UC based on effects and handlers (\Cref{sec:calculus}).
  We prove its type soundness through progress and preservation theorems.
	\item \textbf{Implementation:}
	We implement a user-facing version of UCFX with additional features such as user-defined types and a more succinct surface syntax (\Cref{sec:overview,sec:case-study}).
	\item \textbf{Case studies:}
	We exhibit the expressiveness of UCFX by transliterating examples from the cryptographic literature.
  Specifically, we evaluate our design on a classic introductory
  example~\citep{TOSCA:Maurer11}, constructing a secure channel from an
  authenticated channel (\Cref{sec:overview}), and on a case study based on the work of
  \citet{backes_how_2004} that demonstrates the surprising subtlety of defining an ideal functionality for digital signatures (\Cref{sec:case-study}).
\end{enumerate}
In \Cref{sec:related,sec:conclusion} we discuss related work and the future outlook of UCFX.

\section{Overview}
\label{sec:overview}

In this section, we illustrate the key features of UCFX
through the example of a simple protocol \protsec\ for secure
communication. The protocol allows two parties to communicate in a
confidential and authenticated way. We discuss how to model the
protocol itself as well as its notion of security.
We focus on the goal of achieving confidentiality when given an authenticated channel \fauth.

\subsection{Protocol overview}

\subsubsection{Goal: A secure channel protocol}\label{sec:overview:overview:channels}

\begin{figure}[t!]
    \centering
    \begin{subfigure}[t]{0.26\textwidth}
        \centering
					\includegraphics[scale=.5]{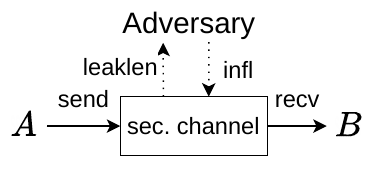}
    \end{subfigure}%
    \begin{subfigure}[t]{0.26\textwidth}
        \centering
					\includegraphics[scale=.5]{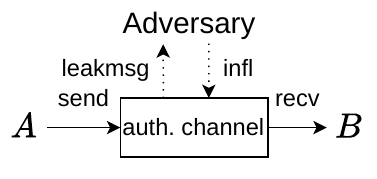}
    \end{subfigure}%
    \begin{subfigure}[t]{0.44\textwidth}
        \centering
					\includegraphics[scale=.5]{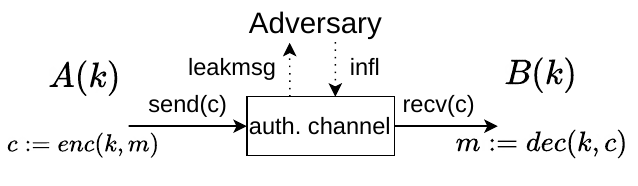}
    \end{subfigure}
    \vspace{-8pt}
    \caption{Schematic of a secure (left) and an authenticated (center) channel between two parties \partyA\ and \partyB, in the presence of an adversary on the communication network.
    The rightmost figure is secure channel protocol where the parties have access to a shared secret key \key, to be used to encrypt their communication.}
    \label{fig:channel}
\end{figure}

A channel allows two parties \partyA\ and \partyB\ to communicate with each other over a network that is potentially under adversarial influence.
Here we focus on the simplest version, a single-use unidirectional channel from the sender \partyA\ to the receiver \partyB.
\Cref{fig:channel} shows a schematic views of such channels.
Each has both an intended functionality of a channel towards its users \partyA\ and \partyB\ (sending and receiving a message $m$, solid arrows) as well as the adversarial capabilities (observing partial information about messages via channel leakage and influencing the channel, dotted arrows).
The adversarial capabilities will vary depending on the channel type, while the intended functionality of sending and receiving messages stays the same:
\begin{itemize}[leftmargin=12pt]
\item
An \emph{authenticated channel} provides authentication and integrity of the communication.
An adversary on the network can observe the content of the message sent over the channel, i.e. an authenticated channel inherently leaks which messages are sent over it.
The adversary can delay the delivery of messages, but not modify their content or inject new messages.
\item
A \emph{secure channel} additionally provides confidentiality of the communication.
The network adversary can no longer observe the content of the message sent over the channel, but only its length (and hence implicitly the fact that a message has been sent).
That is, a secure channel leaks the length of messages sent over it.
The adversary can still delay the delivery of messages, but not observe or modify their content or inject new messages.
\end{itemize}
Our goal for this section will be the construction of a \emph{secure channel} given an \emph{authenticated channel}.

\subsubsection{Protocol idea}

Take an authenticated channel.
To enhance it into a secure channel, we can encrypt the message and send the resulting ciphertext over the authenticated channel.
This requires us to establish a shared secret key between the two parties, which we will model as a trusted dealer that generates and distributes a key.
An encryption scheme with appropriate security guarantees will have the property that ciphertexts ``look'' independent of the encrypted message, and hence can be sent over a channel without leaking its content.
The resulting protocol is in \Cref{fig:channel} (right).

\subsection{The Universal Composability framework}\label{sec:overview:uc}

This section provides a brief overview of the Universal Composability (UC) framework~\citep{FOCS:Canetti01}.

\subsubsection{Model of computation}

In UC, protocol parties, the adversary, and all other UC entities found below are expressed as interactive Turing machines (ITMs).
ITMs are stateful and can perform arbitrary computations, including probabilistic computation.
An ITM $T_1$ can interact with another ITM $T_2$ by writing on one of $T_2$'s communication tapes.
After $T_1$ writes on $T_2$'s communication tape, execution transfers to $T_2$.
Thus, UC is centered around a form of cooperative concurrency.
UC assumes that each ITM has multiple tapes for this purpose, and designates different types of tapes to encode different classes of interactions:
One type of tapes is used for interaction at the protocol level, for instance when a protocol such as \protsec\ sends a message over a channel.
Another type of tapes is used for interactions with the adversary, for instance when the authenticated channel leaks information about a sent message to the adversary.

In our secure channel example for instance, each protocol party would be its own ITM, the authenticated channel would be another ITM, as would be the adversary.
For convenience, the two parties can be treated together as the protocol.
To send a message, Party \partyA\ encrypts its message using the secret key, writes the resulting ciphertext on the input tape of the authenticated channel ITM, which then leaks its length to the adversary by writing it on the adversary ITMs backdoor tape.
Once the adversary decides to schedule the delivery of the ciphertext, it notifies the authenticated channel ITM by writing on its backdoor tape, which triggers the authenticated channel to deliver to Party \partyB\ by writing on the party's input tape.
Comparing to \Cref{fig:channel} (right), writing on input tapes corresponds to solid arrows and writing on backdoor tapes to dotted arrows.

\subsubsection{Ideal functionalities}

UC uses a special type of ITM, called \emph{ideal functionality} and denoted as $\mathcal{F}$, to describe assumptions and security goals such as authenticated and secure channels.
In our example, authenticated and secure channels are modeled as ideal functionalities \fauth\ and \fsec.
In addition, we are going to model the shared secret key and its generation as its own ideal functionality \fkey.
This ideal functionality can be interpreted as a trusted party that generates the key and provides it to the parties upon request.
(In a real-world protocol execution, this could be achieved by one party generating the key followed by a physical key exchange.)
Making the sampling from the key distribution explicit in this way is useful for reasoning about security.

\begin{figure}[t]
    \centering
    \begin{subfigure}[t]{0.24\textwidth}
        \centering
					\includegraphics[scale=.5]{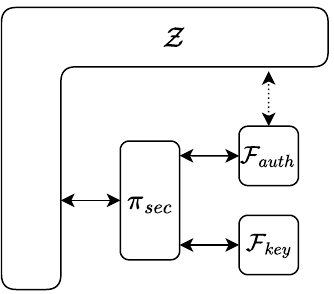}
          \caption{UC real world.}
          \label{fig:uc-real}
    \end{subfigure}%
    \begin{subfigure}[t]{0.23\textwidth}
        \centering
					\includegraphics[scale=.5]{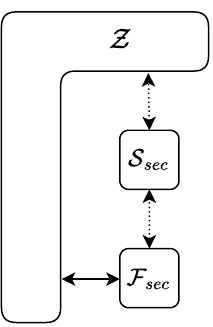}
          \caption{UC ideal world.}
          \label{fig:uc-ideal}
    \end{subfigure}
		\begin{subfigure}[t]{0.24\textwidth}
        \centering
					\includegraphics[scale=.5]{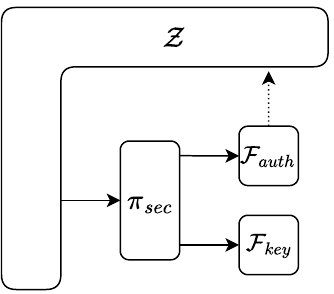}
          \caption{UCFX real world.}
          \label{fig:ucfx-real}
    \end{subfigure}%
    \quad
    \begin{subfigure}[t]{0.23\textwidth}
        \centering
					\includegraphics[scale=.5]{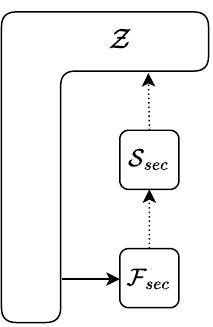}
          \caption{UCFX ideal world.}
          \label{fig:ucfx-ideal}
    \end{subfigure}
    \caption{Schematic overview of the real world (left) and ideal world (right).}
    \label{fig:uc-diagrams}
		\label{fig:ucfx-diagrams}
\end{figure}

\subsubsection{Security as indistinguishability}\label{sec:overview:uc:ucsec}

At a high level, the UC framework defines security of a \emph{protocol} as the indistinguishability of two systems: A ``real world'' is compared to an ideal world that describes an idealized version which is secure by definition.
The real world describes the execution of a protocol; the ideal world is a secure-by-definition abstraction of it.
A special entity called the \emph{environment} acts as distinguisher between the worlds.
It interacts with one of the two worlds and outputs a Boolean representing its guess of which world it interacted with.
In order to distinguish the two worlds, the environment provides the inputs for all protocol parties and obtains their outputs.
Furthermore, the environment acts as adversary and can try to attack the protocol.

In our secure channel example, the real world is the composite system of the protocol \protsec\ instantiated with a suitable authenticated channel \fauth\ and trusted party \fkey\ for key generation.
The ideal world on the other hand consists of the ideal functionality \fsec\ describing an idealized secure channel.
\Cref{fig:uc-diagrams} shows a schematic overview of the real and ideal world for the secure channel case.
In the real world, the environment \environment\ can interact with \protsec\ by providing inputs and receiving outputs (corresponding to sending to and receiving from the secure channel), indicated by solid arrows.
In its capacity of acting as network attacker, the environment can also observe leakage on the network and influence the scheduling, indicated by dotted arrows.
The interaction of \protsec\ with \fauth\ and \fkey\ can be thought of as calls to subprotocols that take care of key distribution and communication over an existing channel, though here in the form of idealized versions.
Note that \fkey\ does not have any behavior that would be observable to a network attacker, and hence there is no direct connection between \fkey\ and the environment \environment.
In the ideal world, \environment\ can also provide inputs and receive outputs, but this time by interacting with \fsec.
Since the interface of \fauth\ differs slightly from \fsec's in terms of the information leaked to a network attacker, an additional entity, the \emph{simulator} \simsec, is added to map one interface to the other.
Another, less technical explanation, is to think of the simulator as an ``ideal-world adversary''. Consider security of a protocol to be the absence of attacks in the real system. To prove security, the UC framework essentially asks to map any real-world attack to a corresponding ideal-world attack. However, the ideal world is secure by definition, so if this mapping is successful, then the protocol itself is secure. (Or rather, as secure as the ideal functionality.)
Note that the UC framework ensures that each entity is treated as a black box, i.e. the interface of an entity can be queried without revealing its implementation.

Intuitively, a protocol \protsec, using authenticated channel \fauth\ and trusted party \fkey\ for key generation, is deemed secure (with respect to the idealized secure channel \fsec) if for all environments \environment\ there exists a simulator \simsec\ such that \environment\ cannot distinguish the real world from the ideal world%
\footnote{Technically, the environment and all other UC entities would be expected to run in probabilistic poly time. As is typical for formalizations of cryptography, we omit this restriction for now and focus on expressing the computation itself. Security statements are still meaningful in this case, as long as they are interpreted as being relative to the runtime of the entities.}%
.
More formally, for any environment \environment, we can define $\text{EXEC}_{(\protsec,{\fkey,\fauth}),\environment}$ to be the output distribution of an execution of the real world with \environment.
Similarly, $\text{EXEC}_{(\fsec,\simsec),\environment}$ is the output distribution of an execution of the ideal world with \environment\ and a simulator \simsec.
Security in the style of UC can then be described as the indistinguishability: $\text{EXEC}_{(\protsec,{\fkey,\fauth}),\environment} \simeq \text{EXEC}_{(\fsec,\simsec),\environment}$.

\subsection{The UCFX language}

To capture UC-like computation, we need
probabilistic, stateful computation that can be composed sequentially.
Furthermore, we require a notion of \emph{boxes} (protocols, ideal functionalities,
simulators, environments) with their own local state, and method of executing concurrently in a cooperative fashion.
In order to stay close to UC's model of computation, we choose to make UCFX a first-order calculus.
This design decision also simplifies the operational semantics in \Cref{subsec:semantics}.

We identify a coroutine-style control flow pattern as the key feature to enable cooperative concurrency and design UCFX around it.
Our starting point is a first-order core calculus with effect handlers to which
we add a notion of box.
The control flow of solid arrows in \Cref{fig:uc-diagrams}
is mapped to method calls, while that of dotted arrows will correspond to
performing effects.
In addition, we need to make a choice regarding the direction of arrow.
The result is shown in \Cref{fig:ucfx-diagrams}.
\footnote{
In our core calculus and implementation, simulators may have access to box instances that are private to the simulator, and the simulator may call methods on said instances.
However, these private instances cannot call instances outside of the simulator.
Private box instances are thus solely a code reuse tool for simulators. 
}

\begin{figure}[t!]
    \centering
    \begin{subfigure}[t]{0.22\textwidth}
        \centering
					\includegraphics[scale=.6]{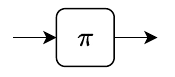}
          \caption{Protocol.}
          \label{fig:ucfx-prot}
    \end{subfigure}%
    \quad
    \begin{subfigure}[t]{0.22\textwidth}
        \centering
					\includegraphics[scale=.6]{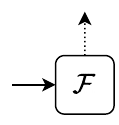}
          \caption{Ideal functionality.}
          \label{fig:ucfx-func}
    \end{subfigure}
		\quad
    \begin{subfigure}[t]{0.22\textwidth}
        \centering
					\includegraphics[scale=.6]{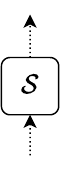}
          \caption{Simulator.}
          \label{fig:ucfx-sim}
    \end{subfigure}
		\quad
    \begin{subfigure}[t]{0.22\textwidth}
        \centering
					\includegraphics[scale=.6]{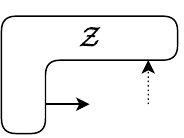}
          \caption{Environment.}
          \label{fig:ucfx-env}
    \end{subfigure}
    \caption{The different UCFX box types, corresponding to UC protocols, ideal functionalities, simulators and environments. Solid arrows represent methods and dotted arrows effects.}
    \label{fig:ucfx-boxes}
\end{figure}

The boxes' interfaces differ in what they handle, in line with the
fundamental constraints imposed by the UC framework itself:
Protocols and environments can call methods, whereas ideal
functionalities and simulators cannot.
On the other hand, protocols and ideal functionalities can provide
methods, whereas environments and simulators cannot.
Similarly, ideal functionalities and simulators may perform effects,
but only simulators and environments are allowed to handle effects.
For instance, in \Cref{fig:channel} (left), the channel is an ideal functionality.
It provides \lstinline{send} and \lstinline{recv} methods, and it is able to perform the \lstinline{leaklen} and \lstinline{infl}
effects.
\Cref{fig:ucfx-boxes} provides a graphical representation.

The ability to call a method can be interpreted as the ability to call
a subprotocol, be it in the form of an actual protocol or an ideal
functionality.
For instance, the protocol \protsec\ can call the \lstinline{send} and \lstinline{recv} methods
provided by the authenticated channel, which represents the idealized version
of an authenticated channel protocol.
The ability to handle an effect can be interpreted as the ability
to learn leaked information (the input to the effect) and perform
computations based on it (the concrete handler implementation).
For example, the authenticated channel can leak the content of the sent
message by performing a leak effect.
This effect can then be handled by the environment which acts as the
adversary.

\subsection{Implementing the secure channel protocol in UCFX}\label{sec:overview:protsec}

With the basics of UCFX in place, we can now walk through our UCFX implementation of the secure channel protocol \protsec\ as well as the UC entities required to describe its security.
\Cref{fig:ucfx-diagrams} shows all box entities that we need to implement.
\Cref{fig:ucfx-boxes} shows each class of box entity, and each class will have a corresponding UCFX construct.
The presence or absence of solid and dotted arrows will be reflected in the UCFX types for each entity.

\subsubsection{Authenticated channel}

\begin{figure*}[t!]
    \centering
    \begin{subfigure}[t]{0.48\textwidth}
        \centering
\begin{lstlisting}[numbers=left]
functionality F_auth[bd : backdoor_auth]  #@\label{line:fauth-name-a}@
    :: Channel:  #@\label{line:fauth-name-b}@
  initialize: #@\label{line:fauth-init}@
    inflight_message := NeverSent()

  define send(m : bitstring) -> unit: #@\label{line:fauth-send}@
    if inflight_message = NeverSent():
      inflight_message := Message(m)
      _ <~ bd.?leakmsg(m) #@\label{line:fauth-leak}@
    return unit

  define recv() -> maybe(bitstring): #@\label{line:fauth-recv}@
    while true:
      if inflight_message = Delivered():
        return Nothing() #@\label{line:fauth-nothing}@
      _ <~ bd.?infl() #@\label{line:fauth-infl}@
      match inflight_message:
        case NeverSent(): skip
        case Delivered(): skip
        case Message(m):
          inflight_message := Delivered()
          return Just(m) #@\label{line:fauth-just}@
\end{lstlisting}
    \end{subfigure}%
    \quad
    \begin{subfigure}[t]{0.48\textwidth}
        \centering
\begin{lstlisting}[numbers=left]
functionality F_sec[bd : backdoor_sec]
    :: Channel: #@\label{line:fsec-name}@
  initialize:
    inflight_message := NeverSent()

  define send(m : bitstring) -> unit: #@\label{line:fsec-send}@
    if inflight_message = NeverSent():
      inflight_message := Message(m)
      _ <~ bd.?leaklen(length(m)) #@\label{line:fsec-leak}@
    return unit

  define recv() -> maybe(bitstring): #@\label{line:fsec-recv}@
    while true:
      if inflight_message = Delivered():
        return Nothing() #@\label{line:fsec-nothing}@
      _ <~ bd.?infl() #@\label{line:fsec-infl}@
      match inflight_message:
        case NeverSent(): skip
        case Delivered(): skip
        case Message(m):
          inflight_message := Delivered()
          return Just(m) #@\label{line:fsec-just}@
\end{lstlisting}
    \end{subfigure}
    \caption{Ideal functionalities \fauth\ (left) and \fsec\ (right).}
    \label{fig:ideal-functionalities}
\end{figure*}

We begin by implementing the authenticated ideal functionality \fauth, found in \Cref{fig:channel} (center).
Recall that an authenticated channel provides an interface for sending and receiving methods (the solid arrow) and furthermore an interface for leakage and influence to the adversary (the dotted arrow).
In UCFX, we use methods to capture the functionality of a channel and algebraic effects for the adversarial capabilities.
Thus, a definition of an ideal functionality contains a method interface type and effect type.
For instance, the declaration of \lstinline{F_auth} on \cref{line:fauth-name-a,line:fauth-name-b} gives \lstinline{Channel} (\lstinline{interface Channel: send(bitstring) -> unit; recv() -> maybe(bitstring)}) as the method interface type and \lstinline{backdoor_auth} (\lstinline{effect backdoor_auth: ?leakmsg(bitstring) -> unit; ?infl() -> unit}) as the effect type.
The \lstinline{Channel} interface constrains \lstinline{F_auth} to implement the \lstinline{send} and \lstinline{recv} methods.
The \lstinline{send} method takes a \lstinline{bitstring} and returns \lstinline{unit} while \lstinline{recv} takes no arguments and returns \lstinline{maybe(bitstring)}.
The \lstinline{backdoor_auth} effect type allows \lstinline{F_auth} to perform the \lstinline{?leakmsg} and \lstinline{?infl} effects in method implementations.

UCFX ideal functionalities can have local state which is accessible in method definitions.
The execution of UCFX systems proceeds in two stages, with the first stage initializing the local state given after the \lstinline{initialize} keyword.
For instance, \cref{line:fauth-init} declares one box local variable \lstinline{inflight_message} used to store the \lstinline{status} (\lstinline{type status: NeverSent; Message of bitstring; Delivered}) of the singular message \lstinline{F_auth} can deliver.
The initial value of \lstinline{inflight_message} is set to \lstinline{NeverSent()} in the first stage of execution.

Methods belonging to an ideal functionality in UCFX consist of imperative computations which can manipulate box local state and method local state, perform effects and sample random values.
Importantly, these computations cannot call other methods as ideal functionalities have no outgoing solid arrows, c.f.\ \Cref{fig:ucfx-func}.
\lstinline{F_auth} implements \lstinline{send} and \lstinline{recv}.
On input of a message \lstinline{m}, the \lstinline{send} method first checks if a message has previously been sent (in which case it simply returns), otherwise it saves \lstinline{m} in the box local state variable \lstinline{inflight_message} and performs the \lstinline{?leakmsg} effect.
\lstinline{?leakmsg} informs the adversary that the sending of message \lstinline{m} has been requested.
When the \lstinline{recv} method is called, it repeatedly polls the adversary by performing the \lstinline{?infl} effect, each time pausing execution.
The pause in execution allows the adversary to schedule the delivery of the message through handling \lstinline{?infl}.
However, pausing permits multiple calls of \lstinline{recv} to execute concurrently.
A call to \lstinline{recv} can thus terminate in two different ways, either by delivering the message itself (\cref{line:fauth-just}) or by observing that another call to \lstinline{recv} already has done so (\cref{line:fauth-nothing}).

\subsubsection{Shared secret key}

\begin{figure*}[t!]
    \centering
        \begin{subfigure}[t]{0.5\textwidth}
        \begin{center}
\begin{lstlisting}[numbers=left,xleftmargin=16pt]
functionality F_key[](N : nat) :: Key:
  initialize:
    key := Nothing()

  define sender_key() -> bitstring:
    match key:
      case Nothing():
        k <$ uniform_bitstring(N)
        key := Just(k)
        return k
      case Just(k): return k

  define recver_key() -> bitstring:
    match key:
      case Nothing():
        k <$ uniform_bitstring(N)
        key := Just(k)
        return k
      case Just(k): return k
\end{lstlisting}
				\end{center}
    \end{subfigure}%
    ~
      \begin{subfigure}[t]{0.5\textwidth}
        \begin{center}
\begin{lstlisting}[numbers=left,xleftmargin=16pt]
protocol P_sec  #@\label{line:psec-name}@
    :: (Dealer : Key, Comm : Channel)
       -> Channel:
  define send(m : bitstring) -> unit: #@\label{line:psec-send}@
    # k and m are length N bitstrings
    k <= Dealer.sender_key() #@\label{line:psec-dealer-sender}@
    c := xor(m, k)
    _ <= Comm.send(c) #@\label{line:psec-comm-send}@
    return unit

  define recv() -> maybe(bitstring): #@\label{line:psec-recv}@
    k <= Dealer.recver_key() #@\label{line:psec-dealer-recver}@
    r <= Comm.recv() #@\label{line:psec-comm-recv}@
    match r:
      case Nothing(): return Nothing()
      case Just(c):
        m := xor(c, k)
        return Just(m)
\end{lstlisting}
				\end{center}
    \end{subfigure}
    \caption{Ideal functionality \fkey\ (left) and protocol \protsec\ (right).}
    \label{fig:sec}
\end{figure*}

Our next ideal functionality is \fkey, implemented in \Cref{fig:sec} (left).
\fkey\ generates a random secret key which the sending and receiving parties can then request.
\lstinline{F_key} implements the \lstinline{Key} method interface (consisting of \lstinline{sender_key} and \lstinline{recver_key} methods) and has empty effect interface (denoted by \lstinline{[]}).
A new feature of \lstinline{F_key} is the declaration of a constant parameter \lstinline{N} (the key length) which can be used in method bodies.
The \lstinline{sender_key} method allows the sending party to request the key and the \lstinline{recver_key} method the receiver.
Their bodies are identical.
The first time a method is called, random sampling \lstinline{<$} of a bitstring is used to generate the key.
The result of the sampling is stored in \lstinline{k}, a method local variable, and then \lstinline{key}, a box local variable.
Both variables are mutable, although here \lstinline{k} is not mutated.
For every subsequent call, the stored \lstinline{key} is returned.

\subsubsection{The protocol \protsec}

We now implement \protsec, our first example of a protocol in UCFX, in \Cref{fig:sec} (right).
Recall that protocols, found in \Cref{fig:ucfx-prot}, have solid arrows as both inputs and outputs.
The additional solid arrow of protocols, as compared to ideal functionalities, represents the ability of UCFX protocols to \emph{call} methods.
The declaration of \lstinline{P_sec}, starting on \cref{line:psec-name}, thus differs from an ideal functionality declaration.
Specifically, the fragment \lstinline{(Dealer : Key, Comm : Channel) -> Channel} represents that \lstinline{P_sec} is allowed to call the methods of \lstinline{Dealer} and \lstinline{Comm} which have the method interfaces \lstinline{Key} and \lstinline{Channel} respectively.
Intuitively, \lstinline{P_sec} implements a \lstinline{Channel} interface by using implementations of a \lstinline{Key} and \lstinline{Channel} interface.
\lstinline{P_sec}'s type thus expresses transformation of one sort of \lstinline{Channel} into another.

The methods \lstinline{send} and \lstinline{recv} of the \lstinline{Channel} interface implement a simple concrete encryption scheme, the one-time pad (OTP) encryption scheme.
To encrypt a message $m\in \{0,1\}^N$, OTP requires a key $\key \in \{0,1\}^N$ of the same length.
The ciphertext $c$ is computed by the sender as $c = m \xor \key$ as XOR of $m$ and $\key$, which is then transmitted.
Upon receiving $c$, the receiver can recover $m$ by calculating $c \xor \key = (m \xor k) \xor k = m \xor (k \xor k) = m \xor 0 = m$.
These calculations require the two parties to have access to a shared secret key $\key$, which is conveniently provided by \fkey.
In UCFX \lstinline{P_sec}'s \lstinline{send} method requests the key via a call to \lstinline{Dealer}'s \lstinline{sender_key} method on \cref{line:psec-dealer-sender} using the method call syntax \lstinline{<=}, and analogously in \lstinline{recv}. In order to transmit the ciphertext, \lstinline{P_sec} also makes calls to \lstinline{Comm}.

Note that the \lstinline{Dealer} and \lstinline{Comm} arguments of \lstinline{P_sec} represent particular box instances.
The instances are determined only once the full system has been assembled.
If we use \lstinline{F_key} from \Cref{fig:sec} (left) and \lstinline{F_auth} from \Cref{fig:ideal-functionalities}, the resulting system has the interface \lstinline{Channel} and performs effects \lstinline{backdoor_auth}.

\subsubsection{Executing \protsec}

\begin{figure*}[t!]
    \centering
    \begin{subfigure}[t]{0.5\textwidth}
        \begin{center}
\begin{lstlisting}[numbers=left,xleftmargin=16pt]
environment Z(N : nat) :: (Comm : Channel){bd : backdoor_auth}:
  body:
    m <$ uniform_bitstring(N)
    k0 <~ create(Comm.send) #@\label{line:env-insec-create-send}@
    run k0(m): #@\label{line:env-insec-run-send}@
      return(x): skip #@\label{line:env-insec-run-send-return}@
      bd.?leakmsg(k0', c): #@\label{line:env-insec-handle-leak}@
        k1 <~ create(Comm.recv) #@\label{line:env-insec-create-recv}@
        run k1(): #@\label{line:env-insec-run-recv}@
          return(x): skip
          bd.?infl(k1'): #@\label{line:env-handle-infl}@
            run k0'(unit): #@\label{line:env-insec-continue-leak}@
              return(x): skip
            run k1'(unit): #@\label{line:env-insec-continue-infl}@
              return(received): return (Just(m) = received) #@\label{line:env-insec-result}@
\end{lstlisting}
				\end{center}
    \end{subfigure}%
    ~
    \begin{subfigure}[t]{0.5\textwidth}
      \medskip
      \medskip
      \medskip
      \medskip
      \medskip
        \begin{center}
\begin{lstlisting}[numbers=left,xleftmargin=16pt]
simulator S_sec
      [bd_sec : backdoor_sec](N : nat)
    ::  {bd_auth : backdoor_auth}:
  handle bd_sec.?leaklen(len):
    leakage <$ uniform_bitstring(N)
    _ <~ bd_auth.?leakmsg(leakage)
    resume unit

  handle bd_sec.?infl():
    _ <~ bd_auth.?infl()
    resume unit
\end{lstlisting}
				\end{center}
    \end{subfigure}
    \caption{Example environment using a \lstinline{Channel} (left) and simulator \simsec\ (right).}
    \label{fig:envsim}
\end{figure*}

The protocol \protsec\ cannot execute by itself, it must be part of a larger composite system, e.g.\ the system of \Cref{fig:ucfx-real}.
We have implemented each component of \Cref{fig:ucfx-real} in \Cref{fig:ideal-functionalities,fig:sec} except the environment \environment.
Recall that environments can both call methods and handle effects, c.f.\ \Cref{fig:ucfx-env}.
We implement a basic environment \lstinline{Z} in \Cref{fig:envsim} (left).
The declaration of \lstinline{Z} declares a parameter \lstinline{N} as before.
A new aspect of of \lstinline{Z}'s declaration is the \lstinline|(Comm : Channel){bd : backdoor_auth}| fragment.
This fragment records that \lstinline{Z} executes against \lstinline{Comm}, a system of method interface type \lstinline{Channel}.
Furthermore, the system performs effects of effect type \lstinline{backdoor_auth}.

A complete UC or UCFX system contains precisely one environment which is furthermore the first box to run during a system execution.
Therefore, in UCFX, an environment consists solely of a \lstinline{body} computation which will kick off a composite systems execution.
In UCFX, environments have the ability to handle effects performed by the rest of the system.
The body of \lstinline{Z} is allowed to use the methods provided by \lstinline{Comm}.
We choose to implement a simple, first-order, non-scoping variant of effect handlers to be consistent with our goal of staying close to UC's computational model.
Method use and effect handlers are thus manifested through two constructs: \lstinline{create} and \lstinline{run}.

The \lstinline{create} construct allows the creation of continuations from methods.
\Cref{line:env-insec-create-send} creates a continuation \lstinline{k0} from the \lstinline{send} method of \lstinline{Comm}.
The creation of \lstinline{k0} does not immediately begin the execution of the body of \lstinline{send}.
Instead, we must use the \lstinline{run} construct as on \cref{line:env-insec-run-send}.
Invoking \lstinline{run} begins the execution of \lstinline{k0} by providing the argument \lstinline{m} of type \lstinline{bitstring}, i.e.\ the argument type of \lstinline{send}, and is further composed of two clauses.
The \lstinline{return} clause on \cref{line:env-insec-run-send-return} executes if \lstinline{k0} terminates without performing any effects.
The \lstinline{bd.?leakmsg} clause on \cref{line:env-insec-handle-leak} executes if \lstinline{k0} performs the corresponding effect.
If \lstinline{?leakmsg} is performed, the argument of \lstinline{?leakmsg} is bound to \lstinline{c}, and the remaining continuation is bound to \lstinline{k0'}.
As \lstinline{k0'} is a variable, it can either be used immediately or later (as we do here).
In particular, we begin an execution of \lstinline{Comm}'s \lstinline{recv} on \cref{line:env-insec-run-recv} before resuming \lstinline{k0'}.
Thus, the environment can create multiple concurrent threads, achieving the cooperative concurrency intrinsic to UC.
\lstinline{Z} terminates with a check that the value of \lstinline{received}, transmitted through \lstinline{Comm}, equals the message sent.

With \lstinline{Z}, we finally have a complete system to execute: \lstinline|system ExecReal: Z{bd. P_sec(F_key, F_auth[bd])}|.
In this system description, \lstinline{Z} introduces the effect tag \lstinline{bd} which is then used by \lstinline{F_auth}.
Thus, any effect performed by \lstinline{F_auth} is handled by \lstinline{Z}.
Executing this system produces the value \lstinline{true}, suggesting that \lstinline{P_sec} statisfies a basic functional correctness criteria.
Note that \lstinline{Z} is a \emph{particular} environment.
If one wishes to establish security of a protocol (such as \protsec) w.r.t.\ an ideal functionality (such as \fsec), then one must consider all possible environments with a type compatibile with said protocol.

\subsection{Implementing the ideal world in UCFX}\label{sec:overview:secdef}

We will now finish implementing the remaining boxes in \Cref{fig:ucfx-diagrams}, namely \fsec\ and \simsec.

\paragraph{Secure channel and simulator}
The UC ideal functionality \fsec\ for a secure channel works similarly to that of an authenticated channel.
The implementation \lstinline{F_sec} in \Cref{fig:ideal-functionalities} (right) is almost identical to that of \fauth\ in \Cref{fig:ideal-functionalities} (left).
The only difference is in the effect type (\lstinline{backdoor_sec} vs.\ \lstinline{backdoor_auth}) and the associate leak effect type (\lstinline{?leaklen} leaks an integer).

There is a mismatch in effect types between the real world system \lstinline{P_sec(F_key, F_auth[bd])} (\lstinline{backdoor_auth}) and the ideal functionality \lstinline{F_sec[bd]} (\lstinline{backdoor_sec}).
This is expected given our discussion of a similar mismatch in the UC setting in \Cref{sec:overview:uc:ucsec}, where the interface of the real system and the ideal functionality do not align.
Recall that simulators have input and output dotted arrows, c.f.\ \Cref{fig:ucfx-sim}, and so can be interposed to fix mismatches.
We implement a simulator \lstinline{S_sec} in \Cref{fig:envsim} (right).
The declaration records that \lstinline{S_sec} handles \lstinline{backdoor_auth} effects and can perform \lstinline{backdoor_sec} effects.

\lstinline{S_sec} is composed of \lstinline{handle} definitions, one for each of the operations of \lstinline{backdoor_auth}.
These handlers differ from environment handler (\lstinline{run}) by being tail-resumptive, i.e.\ every \lstinline{handle} resumes the captured continuation at the end of its body.
Thus, we do not even gain explicit access to the continuation, and instead resume with a new keyword \lstinline{resume} which is the mandatory end to every \lstinline{handle}.
The handling of \lstinline{leaklen} is straightforward, a random bitstring of the correct length is sampled and leaked via \lstinline{leakmsg}.
With \lstinline{S_sec}, we can now define the ideal world:
\lstinline|system ExecIdeal: Z{bd_auth. S_sec[bd_auth]{bd_sec. F_sec[bd_sec]}}|.

\section{Core calculus}\label{sec:calculus}

In this section, we give an overview of the syntax and operational semantics of UCFX's core calculus, including its type system and proof of type safety.
The basis of the calculus is a first-order, imperative, call-by-value language with effects and handlers.
We consider two variants of this base language with different features to define the bodies of the various box components.
Boxes are first defined and the definitions are then composed to form a complete and executable system.
Such a system specification is first evaluated to an analogous runtime syntax which initializes relevant state and produces distinct box instances to be executed.
The initialized system then executes via a small-step operational semantics.
There are two type systems, one for definition syntax and one for runtime syntax.
The key guarantee from these type systems is ensuring the proper handling of effects and enforcing affine continuation use in the environment.
The latter is required to correspond with UC's execution model.
A full, self-contained account is in \Cref{app:core-calculus}.

The core calculus differs from UCFX as previously shown in two ways.
Firstly, protocols can perform effects in the same manner as functionalities.
We use this in \Cref{sec:case-study} to model corruption in an ad-hoc manner.
Secondly, random sampling is not included.
However, extending the small-step semantics by labelling transitions with probabilistic weights easily adds this feature.
When combined with type safety, programs would then evaluate to subprobability distributions on values.

\subsection{Syntax}\label{subsec:syntax}

Terms consist of two classes, values and computations, e.g., as in \citet{levy_fgcbv}'s fine-grain call-by-value calculus, each of which is further split into normal and environment variants.\footnote{The full term syntax can be found in \Cref{app:syntax}.}
Normal terms are used in the definitions of functionalities, protocols, and simulators, while environment terms are used in environments definitions.
\emph{Normal values} $\V$ are either variables $\x$, constants $\c$, value of unit type $\vunit{}$, pairs  $\vpair{\V_1}{\V_2}$, or variant injections $\inj{\ell}{\V}$.
\emph{Environment values} $\W$ are analogous, with the addition of the promotion to ordinary use $\bang{\W}$, which requires that all affine variables have promoted (\BangType{-}'ed) types (see below). Namely, environment variables come from two disjoint sets of variables, the \emph{affine} and \emph{ordinary}, but we write the same metavariable $\x$ for each.

\emph{Normal computations} $\M$ include returning values $\return{\V}$, sequencing $\Let{\x}{\M}{\N}$, applications of built-in functions $\apply{\fun}{\V}$, pattern-matching $\Split{\V}{\x_1}{\x_2}{\M}$ and $\Variant{\V}{\VariantCase{\ell}{\x}{\M}; \ldots}$, loops $\Loop{\V}{\x}{\M}$ (in the style of \citet{elgot_monadic_1975}), effectful operation calls $\operation\alpha\op\V$, state operations $\assign{\loc{l}}{\V}$ and $\lookup{\loc{l}}$, and calls to external methods $\apply{\compid{i}{m}}{\V}$.
Tag variables $\alpha$ come from a countable set of variables used to group effect operations.
Locations $\loc{l}$ come from a countable set of labels for box-local state.
\emph{Environment computations} $\P$ also include returning values $\return{\W}$, sequencing $\Let{\x}{\P}{\Q}$, applications of built-in functions $\apply{\fun}{\W}$, pattern-matching $\Split{\W}{\x_1}{\x_2}{\P}$ and $\Variant{\W}{\VariantCase{\ell}{\x}{\P}; \ldots}$, loops $\Loop{\W}{\x}{\P}$. They do not include the operation calls and state operations, but they do include matching on promoted values $\LetBang{\x}{\W}{\P}$, continuation creation $\Create{i}{m}$, and effect handling $\Handle{\W_1}{\W_2}{\H}$.
Effect handler definitions $\H$ consist of one return clause $\returnClause\x\P$ and zero or more operation clauses $\handlerEntry{\alpha}{\op}{\p}{\k}{\Q}$.

Boxes are first declared and then used via instantiation in box expressions.
For box declarations, there are disjoint countable classes of IDs for functionalities $\funid{f}$, protocols $\proid{p}$, simulators $\simid{s}$, and environments $\envid{z}$.
Furthermore, there is a countable set of instance IDs $\instid{i}$ for dependency information between boxes.
Instance IDs are used in conjunction with the countable set of method IDs $\methodid{m}$ to allow calls to external methods.
\emph{Method declarations} $\Mthd$, written $\method{\methodid{m}}{\x}{\M}$, consist of a method ID $\methodid{m}$, a single argument variable $\x$ as a binder, and the body $\M$ which consists of a normal computation in which the argument variable may be used.
\emph{Handler declarations} $\Hndlr$, written $\handler{op}{\p}{\M}$, consist of an operation $\op$ which they handle, a single parameter variable $\p$ as a binder, and a normal computation $\M$ in which the argument variable may be used.
Building on these, \emph{box declarations} $\Box$ are then used to define functionalities, \emph{protocols}, \emph{simulators}, and \emph{environments}:\footnote{For a syntactic fragment $T$, we use the notation $\many{T}$ to denote $n \geq 0$ instances of $T$, and $\manyone{T}$ to denote $n \geq 1$ instances of $T$.}
\begin{center}
    \begin{newsyntax}
    {\Box}&{\gdefinedby\;\;}  & {\func{\funid{f}}{\alpha\of\e}{\many{\x\of\A}}{\many{\assign{(\loc{l}\of\B)}{\V}}}{\manyone}{\Mthd}}                                                     &                \synname{functionality}   \\
    &\;\;\gor& {\prot{\proid{p}}{\alpha\of\e}{\many{\x\of\A}}{\manyone{\instid{i}\of\IT}}{\many{\assign{(\loc{l}\of\B)}{\V}}}{\manyone{\Mthd}}}              &                           \synname{protocol}        \\
    &\;\;\gor& {\sim{\simid{s}}{\manyone{\alpha\of\e}}{\many{\x\of\A}}{\many{\instid{i}\of\IT}}{\many{\assign{(\loc{l}\of\B)}{\V}}}{\many{\Hndlr}}}             &                           \synname{simulator}       \\
    &\;\;\gor& \env{\envid{z}}{\instid{i}\of\IT}{\P}                                                                                                                  & \synname{environment}     \\
  \end{newsyntax}
\end{center}
Functionalities, protocols, and simulators all bind tag variables $\alpha\of\e$ in their respective bodies.
They also include \emph{constant declarations} $\x\of\A$ (which also bind the $\x$ in $\many{V}$, $\manyone{\Mthd}$, and $\many{\Hndlr}$); constants are restricted to normal value types.
Similarly, \emph{local state declarations} $\loc{l}\of\B$ bring into scope the allowed locations for use in the body of a box; locations are restricted to normal value types and they are initialized to values $V$.
Protocols have \emph{instance arguments} $\instid{i}\of\IT$, which allow external calls to instances in the body of these declarations.
Simulators also have instance arguments $\instid{i}\of\IT$, which allow external calls to instances which are private to the simulator, i.e. ony said simulator can call these instances.
The single instance argument for environments enables continuation creation.
The bodies of functionalities and protocols consist of method declarations $\Mthd$, simulators of handler declarations $\Hndlr$, and the bodies of environments of a single environment computation $\P$.

\emph{Box expressions} $\Exp$ consist of instantiations of functionalities $\funinst{\funid{\funid{f}}}{\alpha}{\many{\V}}$, protocols $\proinst{\proid{p}}{\alpha}{\many{\V}}{\manyone{\Exp}}$, and simulators $\siminst{\simid{s}}{\manyone{\alpha}}{\many{\V}}{\many{\Exp}}{\alpha}{\Exp}$.
Each take one or more tag variables $\alpha$ and a list of values assigned to the constants of a declaration.
Protocols and simulators instantiations take an additional list of instances matching the declared ones.
Simulators also take one additional instance $\alpha$ which is the instance whose effects are handled by said simulator.
Finally, a complete program $\Prog$ is an environment $\envid{z}(\manyone{\alpha}.\Exp)$ closing over a single box instance and binding all remaining tag variables.

\subsection{Type system}\label{subsec:type-system}

UCFX's type and kind system restricts the abilities of the different kinds of boxes, as well as enforces and facilitates the interaction between environments and the system it closes over.
Types and kinds are separated into two different categories: normal and environment.\footnote{The full type and kind system can be found in \Cref{app:type-system}.}
Below, we often use the superscripts $\mathbb{n}$ and $\mathbb{z}$ to distinguish between normal and environment variants of similar concepts.

\emph{Normal value types} $\A$ and environment value types $\X$ are standard; \emph{environment value types} also include a bang type $\BangType{\X}$, and continuation type $\Cont{\T}{\A}{\C}$, which contains a tag context $\T$ describing its effects.
Note that there are no term formers for continuations, they may only be introduced as variables via the continuation creation computation by environments.
\emph{Normal computation types} $\C$ are returner types $\F\A$, and \emph{environment computation types} $\Z$ are returner types $\F\X$.
\emph{Environment handler types} $\HandlerType{\A}{\T}{\Z}$ are annotated with tag context $\T$ describing the effects they handle.
\emph{Effect types} $\e$ are a finite set of distinct operation labels $\set{\op \Arity{\Ar{n}}{\Pa{n}}, \ldots}$ annotated with their input and output types, both of which are restricted to be normal value types.

\emph{Box types} $\BT$ depend on \emph{instance types} $\IT \gdefinedby \left\{ \manyone{\MethodType{\methodid{m}}{\A}{\C}} \right\}$, which describe the methods contained in a box through the input and output types.
A \emph{functionality type} ${\FunType{\e}{\many{\A}}{\IT}}$ describes the allowed effects $\e$, input constant types, and the produced instance types.
The allowed effects will be controlled via tag variable argument of type $\e$.
\emph{Protocol types} ${\ProType{\e}{\many{\A}}{\manyone{\IT_{\text{in}}}}{\IT_{\text{out}}}}$ are analogous and additionally describe the input instance types used for external calls.
\emph{Simulators types} ${\SimType{\manyone{\e}}{\many{\A}}{\many{\IT}}{\e'}}$ describe the allowed effects $\manyone{\e}$, constant and instance inputs, and the effect $\e'$ which is handled.
The $\forall \iota$ notation represents the ability for simulator instantiations to be applied to many different instance types.
\emph{Environment types} $\EnvType{\manyone{\e}}{\IT}$ describe the exact form of the instance type $\IT$ which they close over and the effects $\manyone{\e}$ that $\IT$ may perform, and notes that environments returns a determination between the real and ideal worlds.

The type system uses contexts of normal value types $\G{n}$, ordinary environment value types $\D$, affine environment value types $\G{z}$, locations $\Sigma$, instances $\Inst$, and tag variables $\T$, each of which is a finite sets of distinct variables.
Note that location contexts may only contain normal value types.

UCFX's \emph{kind system} restricts type usage and controls the interaction between the normal and environment categories.
The kinding judgment for effects, $\kinf\e{\EffectKind}$, enforces distinctness of operation labels.
Continuation type kinding, $\kinf{\F{\A}}{\ComputationKind{\T}{n}}$ and $\kinf{\F{\X}}{\ComputationKind{\T}{z}}$, tracks the effects used by the continuation and restricts continuations to only accept and produce normal types.
This discipline prevents continuations from being passed to methods or continuations.
Environment handler kinding $\kinf \HT\ZHandlerKind$ enforces that the handled effects match the effects of the return computation type.
Instance kinding $\kinf \IT\InstanceKind$ ensures all methods have access to the same effects.

The typing judgment for \emph{normal values} $\vinfn{\G{n}}{\V}{\A}$ are standard, as are their typing rules.
Exchange, weakening, and contraction rules for normal variable contexts $\G{n}$ and ordinary environment variable contexts $\D$ are admissible by virtue of contexts being finite sets.
The typing judgment for \emph{environment values} $\vinfz{\D}{\G{z}}{\W}{\X}$ uses a dual context presentation, $\D$ for ordinary variables and $\G{z}$ for affine variables.
Affine contexts are always combined in a disjoint manner.
Thus, exchange and weakening rules for the affine environment variable contexts $\G{z}$ are admissible, but contraction not.
The typing rules for environment value typing judgment are also standard.

In order to connect the normal and environment fragments, we define an embedding of normal value types into environment value types, given by
$(\vUnitTypeN)^{\star} = \vUnitTypeZ$, 
$(\vProdTypeN{\A_1}{\A_2})^{\star} = \vProdTypeZ{\BangType{(\A_1)^{\star}}}{\BangType{(\A_2)^{\star}}}$, 
$(\VariantTypeN{
    \VariantConstructor{\ell_1}{\!\A_1}
    \!\vand\!\ldots\!\vand\!
    \VariantConstructor{\ell_n}{\!\A_n}
  })^{\star} =
  \VariantTypeZ{
    \VariantConstructor{\ell_1}{\!\BangType{(\A_1)^{\star}}}
    \!\vand\!\ldots\!\vand\!
    \VariantConstructor{\ell_n}{\!\BangType{(\A_n)^{\star}}}
  }$.
This operation is used to type handlers.

The \emph{normal computations} typing judgment $\cinfn{\G{n}}{\M}{\C}$ uses a tag context $\T$, instance context $\Inst$, location context $\Sigma$, and normal value context $\G{n}$.
The tag context gives access to effectful operations.
The basic typing rules are standard.
The other typing rules allow for effectful operations $\operation{\alpha}{\op}{\V}$ to be performed, but only if $\alpha \of \e$ is in the tag context $\T$ and $\op \in \e$.
Finally, we note that calling an external function can lead to effects being performed, but they are not tracked in $M$. 

The \emph{environment computations} typing judgment $\cinfz{\D}{\G{z}}{\P}{\Z}$ uses a tag context $\T$, instance context $\Inst$, ordinary environment value context $\D$, and affine environment value context $\G{z}$.
As in the environment value case, the affine variables may only be used zero or one times.
The tag context $\T$ serves a different role here compared to the normal fragment above.
We can create a continuation from any method of the available instances and this is the sole way to create a value of a continuation type.
The tag context $\T$ is included in this continuation type.
The result of a continuation creation can then be sequenced to give access to a variable of continuation type.
\emph{Environment handlers} $\Handle{\W_1}{\W_2}{\H}$ are a restricted form of shallow handlers.
Essentially, they handle the computation that results from applying $\W_1$ to $\W_2$.
Its typing rule is:
\begin{displaymath}
        \inferrule{
        \vinfz{\D}{\G{z}_1}{\W_1}{\Cont{\T}{\A}{\F\B}} \\
        \vinfz{\D}{\G{z}_2}{\W_2}{\X} \\
        \hinf{\D}{\G{z}_3}{\H}{\HandlerType{\B}{\T}{\Z}} \\
        \A^{\star} = \X
      }{
        \cinfz{\D}{\G{z}_1 + \G{z}_2 + \G{z}_3}{\Handle{\W_1}{\W_2}{\H}}{\Z}
      }
\end{displaymath}
The continuation type $\Cont{\T}{\A}{\F\B}$ and the handler type $\HandlerType{\B}{\T}{\Z}$ must have matching $\T$'s.
The typing of the environment handlers $\hinf{\D}{\G{z}}{\H}{\HT}$ then propagates $\T$, requiring $\H$ to handle all effects.
The handler typing judgment also ensures compatibility of value types through $(-)^{\star}$.

The type system for boxes consists of \emph{declarations typing judgment} $\dinf{\Box}{\BT}$ and \emph{expressions typing judgment} $\binf{\T}{\Exp}{\IT}$, where $\delta$ is a finite set of well-typed declarations with distinct IDs.
Declarations' typing rules ensure that defined methods match the given interface type for functionalities and protocols.
They also ensure that only the allowed effects are performed in any box component, and that effects which must be handled in a simulator or environment are handled.
Finally, they also restrict state manipulation to valid locations.
Box expressions typing rules enforce a linear variable usage for tag variables through a disjointedness requirement on tag environments for protocols and simulators.
The most interesting such typing rule is for simulators:
\begin{displaymath}
        \inferrule{
        \simid{s}\of{\SimType{\manyone{\e}}{\many{\A}}{\IT_1, \ldots, \IT_n}{\e'}} \in \delta \\
        \many{\vinfn{\cdot}{\V}{\A}} \\\\
        \binf{\T_1}{\Exp_1}{\IT_{1}} \\
        \cdots \\
        \binf{\T_n}{\Exp_n}{\IT_{n}} \\
        \binf{\T', \alpha'\of\e'}{\Exp'}{\IT'}
      }{
        \binf{\T_1, \ldots, \T_n, \T', \manyone{\alpha\of\e}}{\siminst{\simid{s}}{\manyone{\alpha}}{\many{\V}}{\Exp_1, \ldots, \Exp_n}{\alpha'}{\Exp'}}{\IT'}
      }
\end{displaymath}
Instantiating a simulator declaration binds the tag variable $\alpha'$ in $\Exp'$, which allows the simulator to handle the effectful operations of $\Exp'$.
The instantiation also introduces multiple new tag variables $\manyone{\alpha}$, which allow the simulator to perform effects from each of them.
The box expressions $\Exp_i$ are the internal instances of the simulator and act as if they were part of the simulator.
Thus, their tag contexts $\T_i$ remain active.
The programs typing judgment $\pinf{\Prog}$ and rules are straightforward.

\subsection{Small step operational semantics}\label{subsec:semantics}

The semantics is divided into two phases, the \emph{initialization phase} and the \emph{runtime phase}.\footnote{The full details of the operational semantics can be found in \Cref{app:semantics}.}
The initialization phase takes a program and assembles its components into runtime syntax through the initialization of state, generation of effect tags, and creation of runtime instances.
The runtime phase is an abstract machine semantics that hews close to the original UC framework's collection of interactive Turing machines by virtue of tracking which instance is actively running.

We write runtime syntax as sans serif to distinguish it from static syntax, i.e.\ normal computations $\M$ become $\Mr$.
The runtime syntax replaces tag variables $\alpha$ with tags $\tau$, locations $\loc{l}$ with references $\refr{r}$, and instance variables $\instid{i}$ with instance names $\iota$.
\emph{Continuations} (written $\kappa$) now have constructors, and are either $\ContNil$ or $\ContCons{\iota}{\x}{\Mr}{\kappa}$, where $\Mr$ is the computation to resume to in the context of instance $\iota$.
Runtime environment computations have an additional form $\Execr{\Mr}{\iota}{\kappa}{\Hr}$ for a currently executing $\Mr$, reflecting the small step configuration for a normal computation.
Finally, runtime environment values $\Wr$ have continuations $\kappa$ as inhabitants of the continuation type.

Configurations also use auxiliary data.
Box local state is tracked with $\rho$, a finite map from instance names $\iota$ to reference maps which themselves are finite maps from references $\refr{r}$ to runtime normal values $\Vr$.
Method definitions are tracked with $\mu$, a finite map from instance names $\iota$ to method maps which themselves are finite maps from method IDs $\methodid{m}$ to method bodies $\y .\ \Mr$. 
Effect handling is tracked with $\sigma$, a finite map from tags $\tau$ to either (i) a distinguished atom $\bullet$ or (ii) pairs of instance names $\iota$ with operation maps which themselves are finite maps from operations $\op$ to operation clauses $\p .\ \Mr$.
The atom $\bullet$ denotes that an effect tag will be handled by the environment.

The \emph{initialization relation} $\init$ takes a definition and produces the data needed to form a configuration.
It is parameterized by a finite set of well-typed declarations $\delta$ (with distinct IDs).
Specifically, for a well-typed box expression $\binf{\manyone{\alpha\of\e}}{\Exp}{\IT}$ and a distinct list of tags $\manyone{\tau}$ (where $\text{len}(\manyone{\tau}) = \text{len}(\manyone{\alpha})$), $\left\langle\manyone{\tau} \mid \manyone{\alpha}.\ \Exp\right\rangle \init \langle \iota, \rho, \mu, \sigma \rangle$ states that $\iota$ is the instance name for $\Exp$, $\rho$ contains all initialized state, $\mu$ the runtime version of defined methods, and $\sigma$ the connection between effect performers and handlers.
Program initialization $\Prog \init \langle\Pr, \rho, \mu, \sigma \rangle$ is similar, where $\Pr$ is derived from $\Prog$.

\begin{figure}[t]
  \begin{center}
    \begin{tabular}{l}
      \(
      \mathbf{Contexts}
      \begin{array}[t]{l@{\quad\!\!}*3{l@{}}l@{\quad\!\!}*3{l@{}}}
        \CN &\gdefinedby{} & \hole \gor \CN[\Let{\x}{\hole}{\Nr}] & \syncat{normal} & \quad\CZ &\gdefinedby{} & \hole \gor \CZ[\Let{\x}{\hole}{\Qr}] & \syncat{environment}
      \end{array}
      \)
      \\[6pt]
      \figheading{Reduction} $\quad \boxed{\confign{\Mr}{\iota}{\kappa}{\rho} \reduceston \confign{\Mr'}{\iota'}{\kappa'}{\rho'}} \quad \boxed{ \configz{\Pr}{\rho} \reducestoz \configz{\Pr'}{\rho'}}$
        \medskip \\
      \(
        \begin{array}{c}
        \inferrule*[left=Call-Conf]{
            \iota' \in \Dom[\!\!]{\mu} \\
            \methodid{m} \in \Dom[\!\!]{\mu[\iota']} \\
            \mu[\iota'][\methodid{m}] = {\x}.\ {\Mr}\\
            \y \text{ fresh}
          }{
            \confign{\CN[\apply{\compidr{\iota'}{m}}{\Vr}]}{\iota}{\kappa}{\rho}
            \reduceston
            \confign{\substitute{\Mr}{\for{\Vr}{\x}}}{\iota'}{\ContCons{\iota}{\y}{\CN[\return{\y}]}{\kappa}}{\rho}
          }
        \inferlabel{call-conf-ex}[Call-Conf]
        \\[9pt]
        \inferrule*[left=Eff-Conf$^\mathbb{n}$]{
            \tau \in \Dom[\!\!]{\sigma} \\
            \sigma[\tau] = \langle \iota', \vec{\op}\rangle \\
            \op \in \Dom[\!\!]{\vec{\op}} \\
            \vec{\op}[\op] = \p.\ \Mr \\
            \y \text{ fresh}
          }{
            \confign{\CN[\operation{\tau}{\op}{\Vr}]}{\iota}{\kappa}{\rho}
            \reduceston
            \confign{\substitute{\Mr}{\for{\Vr}{\p}}}{\iota'}{\ContCons{\iota}{\y}{\CN[\return{\y}]}{\kappa}}{\rho}
          }
        \inferlabel{eff-conf-n-ex}[Eff-Conf$^\mathbb{n}$]
        \\[9pt]
        \inferrule[Start-Conf]{
          ~
        }{
          \configz{\CZ[\Handle{\ContCons{\iota}{\x}{\Mr}{\kappa}}{\Wr}{\Hr}]}{\rho}
          \reducestoz
          \configz{\CZ[\Execr{\substitute{\Mr}{\for{\Wr_{\star}}{\x}}}{\iota}{\kappa}{\Hr}]}{\rho}
        }
        \inferlabel{start-conf-ex}[Start-Conf]
        \\[9pt]
        \inferrule[Step-Conf]{
          \confign{\Mr}{\iota}{\kappa}{\rho}
          \reduceston
          \confign{\Mr'}{\iota'}{\kappa'}{\rho'}
        }{
          \configz{\CZ[\Execr{\Mr}{\iota}{\kappa}{\Hr}]}{\rho}
          \reducestoz
          \configz{\CZ[\Execr{\Mr'}{\iota'}{\kappa'}{\Hr}]}{\rho'}
        }
        \inferlabel{step-conf-ex}[Step-Conf]
        \\[9pt]
        \inferrule[Eff-Conf$^\mathbb{z}$]{
          \tau \in \Dom[\!\!]{\sigma} \\
          \sigma[\tau] = \bullet \\
          \tau.\op \in \Dom[\!\!]{\Hr} \\
          \handlerOp{\Hr}{\tau.\op} = \p,\k.\ \Pr \\
          \z \text{ fresh}
        }{
          \configz{\CZ[\Execr{\CN[\operation{\tau}{\op}{\Vr}]}{\iota}{\kappa}{\Hr}]}{\rho}
          \reducestoz
          \configz{\CZ[\substitute{\Pr}{\for{\Vr^{\star}}{\p},\for{(\ContCons{\iota}{\z}{\CN[\return{\z}]}{\kappa})}{\k}}]}{\rho}
        }
        \inferlabel{eff-conf-z-ex}[Eff-Conf$^\mathbb{z}$]
        \end{array}
      \)
    \end{tabular}
  \end{center}
  \caption{Operational semantics, selected rules}
  \label{fig:operational-selected}
\end{figure}

\emph{Environment configurations} $\configz{\Pr}{\rho}$ and \emph{normal configurations} $\confign{\Mr}{\iota}{\kappa}{\rho}$ step via $\reducestoz$ and $\reduceston$ respectively.
Selected rules and the definition of evaluation contexts are in \Cref{fig:operational-selected}.
Beta reductions are as expected, and occur in any evaluation context.
The selected rules highlight what happens during method calls (\inferref{call-conf-ex}), the handling of a performed effect (\inferref{eff-conf-n-ex} and \inferref{eff-conf-z-ex}), and the interaction between the reduction relations (\inferref{start-conf-ex} and \inferref{step-conf-ex}).

\subsection{Type safety}

We prove type safety for environment configurations through an auxiliary type system for runtime syntax.\footnote{The full account of type safety can be found in \Cref{app:type-safety}.}
The purpose of the runtime type system is to capture well-definedness invariants on $\rho$, $\mu$, and $\sigma$.
Specifically, it ensures that all box local state usage is backed by a store, all called methods exist, and all performed effects have an installed handler.
Additionally, it ensures that all involved terms are well-typed.
These invariants are captures through three contexts: $\MM$ for methods, $\SS$ for tags and effects, and $\RR$ for state references.
We have typing judgments for $\rho$, $\mu$, and $\sigma$ as well as for configurations $\configz{\Pr}{\rho}$ and $\confign{\Mr}{\iota}{\kappa}{\rho}$.
We then prove that initialization $\init$ preserves well-typedness, and combined with progress and preservation we obtain the type safety result:
\begin{theorem}[Type safety]
  Let $\delta$ be a finite set of well-typed box declarations.
  If $\pinf{\envid{z}(\manyone{\alpha}.\Exp)}$, then there exists $\Pr$, $\rho$, $\mu$, $\sigma$ such that $\envid{z}(\manyone{\alpha}.\Exp) \init \langle \Pr, \rho, \mu, \sigma \rangle$.
  Moreover, there exist $\MM$, $\SS$, and $\RR$ such that $\configzinfr{\configz{\Pr}{\rho}}{\EnvBodyType}$.
  Also, any $\reducestoz$-reduction sequence of $\configz{\Pr}{\rho}$ is infinite or terminates in a configuration $\configz{\return{\Wr}}{\rho'}$ where $\vinfzr{\cdot}{\cdot}{\Wr}{\VariantTypeZ{\VariantConstructor{\text{real}}{\vUnitTypeZ}\vand\VariantConstructor{\text{ideal}}{\vUnitTypeZ}}}$.
\end{theorem}

\section{Case study}\label{sec:case-study}

Our case study is concerned with digital signature schemes.
In order to use a digital signature scheme as a building block for larger UC systems, it must be captured as an ideal functionality \fsig.
However, defining \fsig\ has proven to be a non-trivial task.
Here, we revisit one of the first versions of \fsig\ due to \citet{canetti_universal_2002} as well as the result of \citet{backes_how_2004} demonstrating that Canetti-Rabin's \fsig\ is fatally flawed.
By doing so, we will exhibit the process and difficulties of translating less formal descriptions of UC entities, as well as the benefits of executable semantics: In this case, it prevents underspecification and ambiguity, and allows us to test a protocol by executing it in the presence of different environments.

\subsection{Digital signature schemes}

\subsubsection{Syntax}
A signature scheme with signing key type $\mathbf{S}$, verification key type $\mathbf{V}$, message type $\mathbf{M}$, and signature type $\Sigma$ consists of three functions
\begin{displaymath}
  \text{gen} \colon 1 \to \mathbf{V} \times \mathbf{S} \quad
  \text{sign} \colon \mathbf{S} \times \mathbf{M} \to \Sigma \quad
  \text{ver} \colon \mathbf{V} \times \mathbf{M} \times \Sigma \to \text{bool}
\end{displaymath}
used to \emph{gen}erate key pairs, \emph{sign} messages to produces signatures, and \emph{ver}ify signatures.
The $\text{gen}$ and $\text{sign}$ functions are probabilistic, which allows for multiple valid signatures per key-message pair.
A signature scheme is \emph{correct} if for every key pair $(vk, sk)$ produced by $\text{gen}()$ and for every message $m$, $\text{ver}(vk, m, \text{sign}(sk,m))$ outputs true.
In order to illustrate the deficiencies identified by \citet{backes_how_2004}, we will only need stub implementations of these data, and so we define a stub implementation in \Cref{fig:sig_scheme} (\Cref{sec:extra-code}).
It defines \lstinline{type signing_key: SigKey of string}, \lstinline{type verification_key: VerKey of string}, \lstinline{type message: Message of string} and \lstinline{type signature: Signature of string} as well as stubs of $\text{gen}$,$\text{sign}$, and $\text{ver}$.
While trivial, this stub does satisfy the correctness requirement.

\subsubsection{Security}

The standard security notion for signature schemes (outside of UC) is \emph{existential unforgeability against chosen-message attacks} (EUF-CMA security).
An adversary \adv\ performing a chosen-message attack has access to the verification key $vk$ of a signer $S$, as well as to a signing oracle that outputs signatures of arbitrary adversarially-chosen messages under the signing key of $S$.
Existential unforgability then means no adversary \adv\ can forge a valid message-signature pair $(m,\sigma)$ for a signature $\sigma$ that was not output by the signing oracle, except with negligible probability.

\begin{figure}[t]
\setlength\fboxsep{4pt}
\fbox{\parbox{\textwidth}{

\begin{center}
  \textbf{Functionality $\mathcal{F}_{sig}$}
\end{center}

\noindent$\mathcal{F}_{sig}$ proceeds as follows, running with parties $P_1, \dots, P_n$ and an adversary $\mathcal{S}$.

\begin{description}[leftmargin=12pt]
  \item[Set-up:] In the first activation, expect to receive a value $(\mathtt{signer}, sid)$ from some party $P_i$.
  Then, send $(\mathtt{signer}, sid, P_i)$ to the adversary.
  From now on, ignore all $(\mathtt{signer}, sid)$ values.

  \item[Signature Generation:] Upon receiving a value $(\mathtt{sign}, sid, m)$ from $P_i$, hand $(\mathtt{sign}, sid, m)$ to the adversary.
  Upon receiving $(\mathtt{signature}, sid, m, \sigma)$ from the adversary, set $s_m = \sigma$, send $(\mathtt{signature}, sid, m, \sigma)$ to $P_i$, and request the adversary to deliver this message immediately.
  Save the pair $(m, s_m)$ in memory.

  \item[Signature Verification:] Upon receiving a value $(\mathtt{verify}, sid, P_{i'}, m, \sigma)$ from $P_j$, do:
  \begin{enumerate}
    \item If $i' = i$ (i.e., the sender identity in the verification request agrees with the identity of the actual signer) then do:
    If $m$ was never signed then let $f = 0$.
    If $m$ was signed before (i.e., $s_m$ is defined) and $\sigma = s_m$ then let $f = 1$.
    If $m$ was signed but $s_m \neq \sigma$ then let the adversary decide on the value of $f$.
    (That is, hand $(\mathtt{verify}, sid, P_j, P_{i'}, m, \sigma)$ to the adversary. Upon receiving $\phi \in \{0, 1\}$ from the adversary, let $f = \phi$.)
    \item If $i' \neq i$ then do:
    If $P_{i'}$ is uncorrupted then set $f = 0$.
    If $P_{i'}$ is corrupted then let the adversary decide on the value of $f$, as in Step 1.
    \item Once the value of $f$ is set, send $(\mathtt{verified}, sid, m, f)$ to $P_j$, and request the adversary to deliver this message immediately.
  \end{enumerate}
\end{description}
}}

\medskip

\centering
\begin{subfigure}[t]{0.46\textwidth}
    \begin{center}
\begin{lstlisting}[numbers=left,xleftmargin=16pt,breaklines=true,firstline=11,lastline=34,firstnumber=1]
type signing_party:
  NotSet
  Signer of party

effect sig_leakage: #@\label{line:fsig-effect}@
  ?signer(party) -> unit
  ?sign(message) -> signature
  ?verify(party, party, message, signature) -> bool

interface Sig: #@\label{line:fsig-interface}@
  signer(party) -> unit
  sign(party, message) -> maybe(signature)
  verify(party, party, message, signature) -> bool

functionality F_sig[t : sig_leakage] :: Sig: #@\label{line:fsig}@
  initialize: #@\label{line:fsig-state}@
    signer := NotSet()
    sigs[] := ({} : set(signature)) : dict(message, set(signature))

  define signer(P : party) -> unit: #@\label{line:fsig-signer}@
    if signer = NotSet():
      _ <~ t.?signer(P) #@\label{line:fsig-signer-effect}@
      signer := Signer(P) #@\label{line:fsig-signer-save}@
    return unit
\end{lstlisting}
    \end{center}
\end{subfigure}%
~
\begin{subfigure}[t]{0.54\textwidth}
    \begin{center}
\begin{lstlisting}[numbers=left,xleftmargin=16pt,breaklines=true,firstline=36,lastline=63,firstnumber=26]
  define sign(P : party, m : message) -> maybe(signature): #@\label{line:fsig-sign}@
    match signer:
      case NotSet():
        return Nothing()
      case Signer(S):
        if !!(P = S):
          return Nothing()
        else: 
          sig <~ t.?sign(m)
          # set union
          sigs[m] := sigs[m] @ {sig} #@\label{line:fsig-sign-sigs}@
          return Just(sig)

  define verify(P : party, S' : party, m : message, sig' : signature) -> bool: #@\label{line:fsig-verify}@
    match signer:
      case NotSet():
        return false
      case Signer(S):
        if S' = S:
          if sigs[m] = {}:
            return false #@\label{line:fsig-verify-flaw}@
          if sig' in sigs[m]:
            return true
          else:
            f <~ t.?verify(P, S', m, sig') #@\label{line:fsig-verify-consistency}@
            return f
        else:
          return false
\end{lstlisting}
    \end{center}
\end{subfigure}
\caption{Broken $\mathcal{F}_{sig}$ \citep{canetti_universal_2002} (2002-04-19 preprint version) and a UCFX implementation}
\label{fig:fsig_broken}
\end{figure}

\subsection{Implementing the ideal functionality \fsig}

One of the first versions of \fsig\ is due to \citet{canetti_universal_2002} which will be the focus of this section.
In contrast to the signature scheme definition above, \fsig\ makes the parties involved in the scheme explicit:
A single signer that generates signatures, and multiple potential verifiers.
The ideal functionality itself abstracts away many details of a signature scheme such as the concrete algorithms or the fact that the scheme uses keys at all.
As \citet{backes_how_2004} point out, care must be taken about the details of this abstraction to prevent unintended behaviours of the ideal functionality.
Before discussing the unrealizability of \fsig\ in \Cref{sec:case-study:realize}, we first need to understand \fsig\ itself in more detail.
Our first step is to implement it in UCFX, and in the process we already encounter a number of underspecifications and ambiguities.

\subsubsection{Canetti-Rabin version}

The core intuition about an existentially unforgeable signature scheme that the Canetti-Rabin \fsig\ \citep{canetti_universal_2002} tries to capture is that only messaged produced by the signer should verify.
For this purpose, \fsig\ keeps a log of all signatures it has ever generated.
However, as we will see (and as was shown by \citet{backes_how_2004}) this is not sufficient.

The proposed \fsig\ of \citet{canetti_universal_2002} (\Cref{fig:fsig_broken}) is taken verbatim from their paper.
\fsig\ provides signing services to $n$ parties $P_1, \ldots, P_n$.
In the model of UC used, each instance of \fsig\ also has a unique \emph{session ID} ($sid$) used to distinguish instances of \fsig\ from each other, and uniqueness of these $sid$'s is required for security under composition.
\fsig\ expects its first activation to designate a party $P_i$ as the signer, given in the \textbf{set-up} item.
Subsequently, $P_i$ alone may request that \fsig\ signs a message $m$, given in the \textbf{signature generation} item.
During signature generation, $m$ is leaked to the adversary $\mathcal{S}$ and \fsig\ waits on $\mathcal{S}$ to respond with a concrete signature $\sigma$.
This signature $\sigma$ is then stored by $\fsig$ and returned to $P_i$.
The prose instructs immediate delivery of the signature. Note that this is the default behavior of UCFX methods. Any influence the adversary has to delay delivery must be expressed explicitly as an effect.

Finally, any party $P_j$ may ask for the verification of a signature-message pair $(m, \sigma)$ under the presumption that $P_{i'}$ was the signer, given in the \textbf{signature verification} item.
If $i' = i$, then the signature may have been produced by the signer.
Thus, \fsig\ checks if $m$ was previously signed.
If it was not, then return false (represented by $0$).
If it was, check if the stored signature matches $\sigma$.
When the signatures match, return true (represented by $1$), otherwise ask the adversary to decide upon the result.
If $i' \neq i$, then the signature was not produced by the signer.
If $P_{i'}$ is not corrupted, then return false, otherwise let the adversary decide as before.
The behavior of \fsig\ here depends on whether $P_{i'}$ is corrupted, but not $P_i$, as corruption appears only in the (2) item and $i' \neq i$.

Let us examine \fsig's behavior and the implications for its implementation.
\begin{description}[leftmargin=12pt]
	\item[Ignoring messages:]
  \textbf{Set-up} states that messages can be ``ignored''.
  This is a defined action in UC, which involves stopping execution of the currently active entity and transferring control to the environment.
  In our later example, \fsig\ will only be called by the environment, so it will be enough to immediately return from the to-be-implemented method.
  \item[Expected first message:]
  As noted by \citet{backes_how_2004}, \fsig\ is underspecified.
  \textbf{Set-up} states that the first activation of \fsig\ must be of the form $(\mathtt{signer}, sid)$, but neither the UC framework nor the conventions in the prose ensures this.
  Thus, if another message such as $(\mathtt{sign}, \cdot, \cdot)$ is received before $(\mathtt{signer}, sid)$, no behavior is specified.
  There are multiple reasonable choices of behavior, such as ignoring these messages or returning an error value. 
  \item[Signature multiplicity:]
  In \textbf{signature generation and verification}, the notation $s_m$ is used to represent a signature for a message $m$.
  Furthermore, the phrase ``$s_m$ is defined'' is used.
  This appears to imply that there should be at most one signature per message $m$.
  However, \citet{canetti_universal_2002} explicitly use the signing scheme of \citet{rivest_signature_1988} which allows otherwise.
  \item[Order of operations:]
  There is a trivial mistake at the end of \textbf{signature generation}, namely that the saving of $(m, s_m)$ occurs after delivering a message.
  Because delivering a message in UC relinquishes execution to the receiver of the message, the save should happen before.
\end{description}

\subsubsection{UCFX implementation}

We now proceed to translate \fsig\ into UCFX, also contained in \Cref{fig:fsig_broken}.
Our ideal functionality \lstinline{F_sig} has method interface \lstinline{Sig} and effect type \lstinline{sig_leakage} that specifies the prescribed leakages to the adversary.
During initialization, the required state of \fsig, namely recording the signer (if it has been set) and a mapping from messages to sets of signatures, are initialized with the default value the empty set.
Observe that the use of a sum type for the value of \lstinline{signer} forces all subsequent uses to handle the case when the signer has not been set.

\lstinline{F_sig} provides three methods \lstinline{signer}, \lstinline{sign} and \lstinline{verify}, corresponding to \fsig's \textbf{Set-up}, \textbf{signature generation} and \textbf{signature verification.}
When called for the first time, the \lstinline{signer} method leaks the signer to the adversary via the \lstinline{?signer} effect, and saves party \lstinline{P} as the signers.
\textbf{Set-up} does not explicitly say to save the signer, but this must be the case for the other items.
However, as both \cref{line:fsig-signer-effect,line:fsig-signer-save} have side effects, the order of these lines matter.
The adversary may arbitrarily delay the resuming from the \lstinline{?signer} request.
A concurrent call to \lstinline{F_sig}'s \lstinline{signer} may happen in the meantime, creating a form of race condition for storing the signer.
Swapping \cref{line:fsig-signer-effect,line:fsig-signer-save} would produce observably different behavior due to said race, and therefore \fsig\ is underspecified here as well.
After the first call to \lstinline{signer}, the method returns a unit value, thereby capturing \emph{ignoring} as discussed above in the form of an immediate return when the signer is already chosen.

The \lstinline{sign} method generates a signature of message \lstinline{m} on behalf of signer \lstinline{P}.
The return type of \lstinline{sign} is \lstinline{maybe(signature)} as opposed to \lstinline{signature} because a value must be returned even when the signer is unset.
Through writing a well-typed program, we are forced to confront the underspecification identified previously regarding unset signers and message order.
The type \lstinline{maybe(signature)} represents either an error value or ignoring a message as only the environment will use \fsig\ in our example.
Also, the type of \lstinline{sigs} clearly shows each message may have multiple signatures under the same key.

The \lstinline{verify} method implements \fsig's signature verification.
The return type is \lstinline{bool}, as we have chosen to return \lstinline{false} when a signer has not been set because no valid signature could have been generated.
The remaining lines implement \fsig\ but ignore the corruption aspects.

The key property of corruption needed for our later example is that a corrupted party in the real world delivers its internal state (including its signing key) to the adversary.
This property is a feature of the UC framework's modeling of protocols, and thus is not explicated in \fsig.

\begin{figure}
\centering
\begin{subfigure}[t]{0.5\textwidth}
    \begin{center}
\begin{lstlisting}[numbers=left,xleftmargin=12pt,breaklines=true,firstline=88,lastline=118,firstnumber=1]
effect corrupted_signer: #@\label{line:sig-corruption}@
  ?leak_sk(signing_key) -> unit

type signing_data:
  NotInitialized
  SigningData of party * verification_key * signing_key

simulator S[q : corrupted_signer] :: {t : sig_leakage}: #@\label{line:sig-simulator}@
  initialize:
    signing_data := NotInitialized()

  handle t.?signer(P):
    vk, sk := gen()
    _ <~ q.?leak_sk(sk) #@\label{line:sig-simulator-leak}@
    signing_data := SigningData(P, vk, sk)
    resume unit
  
  handle t.?sign(m):
    match signing_data:
      case NotInitialized():
        resume Signature("invalid")
      case SigningData(_, _, sk):
        resume sign(sk, m)
  
  handle t.?verify(P, S', m, sig):
    match signing_data:
      case NotInitialized():
        resume false
      case SigningData(S, vk, _):
        if S' = S: resume ver(vk, m, sig)
        else: resume false
\end{lstlisting}
    \end{center}
\end{subfigure}%
~
\begin{subfigure}[t]{0.5\textwidth}
    \begin{center}
\begin{lstlisting}[numbers=left,xleftmargin=12pt,breaklines=true,firstline=120,lastline=149,firstnumber=33]
protocol P_sig[q : corrupted_signer] :: Sig:#@\label{line:sig-protocol}@
  initialize:
    signing_data := NotInitialized()

  define signer(P : party) -> unit:
    if signing_data = NotInitialized():
      vk, sk := gen()
      _ <~ q.?leak_sk(sk) #@\label{line:sig-protocol-leak}@
      signing_data := SigningData(P, vk, sk)
    return unit

  define sign(P : party, m : message) -> maybe(signature):
    match signing_data:
      case NotInitialized():
        return Nothing()
      case SigningData(S, _, sk):
        if !!(P = S):
          return Nothing()
        else:
          return Just(sign(sk, m))

  define verify(P : party, S' : party, m : message, sig' : signature) -> bool:
    match signing_data:
      case NotInitialized():
        return false
      case SigningData(S, vk, _):
        if S' = S:
          return ver(vk, m, sig')
        else:
          return false
\end{lstlisting}
    \end{center}
\end{subfigure}
\vspace{-9pt}
\caption{Simulator \simsig\ and real world protocol \protsig\ for \fsig}
\label{fig:fsig_composability}
\end{figure}

\subsection{Realizability of the Canetti-Rabin \fsig}\label{sec:case-study:realize}

To demonstrate the utility of \fsig, Canetti and Rabin propose a protocol \protsig\ and prove it secure with respect to \fsig, i.e.\ they construct a simulator \simsig\ which, when combined with \fsig, makes the two systems indistinguishable. 
However, while the ideal functionality \fsig\ abstracts away the existence of the signing key, the protocol \protsig\ obviously requires the use of a signing key.
If the signer is corrupted, then this signing key $sk$ is leaked to the environment.
To make up for this difference, Canetti and Rabin construct a simulator \simsig\ that simply samples a fresh key pair and leaks the resulting signing key $sk$.
What Backes and Hofheinz observed is that this leakage can be used to distinguish the real world from the ideal world.
In the real world, signatures generated by the environment using the $\text{sign}$ function with $sk$ will pass the protocol's verification, while they won't in the ideal world since \fsig\ simply checks its signature log.

\subsubsection{Canetti-Rabin protocol does not realize \fsig}
The proposed protocol, shown in its UCFX version in \Cref{fig:fsig_composability}, uses the functions \lstinline{gen}, \lstinline{sign}, and \lstinline{ver} of a digital signature scheme in the obvious manner.
Note that our protocol is an approximation.
We again ignore corruption except in one key place, and so we model it on an ad-hoc basis using effects:
as the attack of \citet{backes_how_2004} depends on corruption of the signer, we introduce the effect \lstinline{corrupted_signer} on \cref{line:sig-corruption} which allows leaking of the signing key.
The simulator \simsig\ in \Cref{fig:fsig_composability} handles the \lstinline{sig_leakage} effect via \lstinline{t} while using the \lstinline{corrupted_signer} effect via \lstinline{q}.
In particular, \lstinline{?leak_sk} is performed while handling the \lstinline{?signer} leakage.
Analogously, the protocol \protsig\ defined on \cref{line:sig-protocol} performs \lstinline{?leak_sk} on \cref{line:sig-protocol-leak}.

\begin{figure}
\centering
\begin{subfigure}[t]{0.47\textwidth}
    \begin{center}
\begin{lstlisting}[numbers=left,xleftmargin=16pt,firstline=151,lastline=169,firstnumber=1]
environment Intended :: (Scheme : Sig) #@\label{line:sig-env-intended}@
    {q : corrupted_signer}:
  body:
    k1 <~ create(Scheme.signer)
    run k1(p"S"):
      return(x): return ("early", false)
      q.?leak_sk(k1', sk):
        run k1'(unit):
          return(x): skip
    k2 <~ create(Scheme.sign)
    run k2(p"S", Message("m")):
      return(possible_sig):
        match possible_sig:
          case Nothing():
            return ("early", false)
          case Just(sig):
            k3 <~ create(Scheme.verify)
            run k3(p"V", p"S", Message("m"), sig):
              return(verified): return ("final", verified)
\end{lstlisting}
    \end{center}
\end{subfigure}%
~
\begin{subfigure}[t]{0.53\textwidth}
    \begin{center}
\begin{lstlisting}[numbers=left,xleftmargin=16pt,breaklines=true,firstline=171,lastline=184,firstnumber=21]
environment Distinguish :: (Scheme : Sig) #@\label{line:sig-env-distinguisher}@
    {q : corrupted_signer}:
  body:
    k1 <~ create(Scheme.signer)
    run k1(p"S"):
      return(x): return ("early", false)
      q.?leak_sk(k1', sk):
        run k1'(unit):
          return(x): skip
        sig := sign(sk, Message("m"))
        k2 <~ create(Scheme.verify)
        run k2(p"V", p"S", Message("m"), sig):
          return(verified):
            return ("final", verified)
\end{lstlisting}
    \end{center}
  \end{subfigure}
\caption{Environments using a signature scheme}
\label{fig:fsig_environments}
\end{figure}

To demonstrate the intended usage of the protocol, we provide the environment \lstinline{Intended} (\Cref{fig:fsig_environments}).
This environment is executed against an instance \lstinline{Scheme} of method type \lstinline{Sig} while handling effects of type \lstinline{corrupted_signer} via \lstinline{q}.
The party $S$ (\lstinline{p"S"} is a party literal) is registered as the signer, with \lstinline{?leak_sk} handled trivially.
$S$ then signs the message \lstinline{"m"}, generating a signature, which is finally verified by $V$.
Thus, both of the following composite systems \lstinline|system ExecReal: Intended{q. P_sig[q]}| and \lstinline|system ExecIdeal: Intended{q. S[q]{t. F_sig[t]}}| return with the value \lstinline{("final", true)}.

To exhibit the flaw in the Canetti-Rabin security proof of \protsig\ identified by Backes and Hofheinz, we need to construct a distinguishing environment.
\lstinline{Distinguish} (\Cref{fig:fsig_environments}) can successfully distinguish the two systems.
Instead of \lstinline{Scheme.sign}, it uses the standalone \lstinline{sign} function directly via the leaked signing key \lstinline{sk}, thus capturing the core idea of \citet{backes_how_2004}'s attack.
Once a concrete signature scheme is fixed and an implementing protocol is proposed, the corruption behavior of the protocol allows the signing of messages directly sans \lstinline{Scheme.sign}.
The systems \lstinline|system ExecReal: Distinguish{q. P_sig[q]}| and \lstinline|system ExecIdeal: Distinguish{q. S[q]{t. F_sig[t]}}| produce different result, \lstinline{ExecReal} returns \lstinline{("final", true)} whereas \lstinline{ExecIdeal} returns \lstinline{("final", false)}.
Why is this so?
\lstinline{P_sig.verify} uses the standalone \lstinline{ver} function which naturally validates the supplied signature and returns true.
On the other hand, the control flow of \lstinline{F_sig.verify} leads to \cref{line:fsig-verify-flaw} as no signature has been registered for the message and so returns false.

\subsubsection{Impossibility of realizing  \fsig}
The theorem of \citet{backes_how_2004} goes even further and proves that for \emph{any} proposed \protsig\ and \simsig, there always exists an environment which distinguishes the two systems.
Thus, \fsig\ is fatally flawed as there are no secure realizations of it.

\section{Related work}
\label{sec:related}

\paragraph{Programming languages for UC}

While there is a degree of subjectivity, we start with the closes related work: languages that are easy to execute and program in.
The Interactive Lambda Calculus (ILC)~\citep{gancher_core_2023} supports the
implementation of a simplified version of UC.
It provides an alterative to interactive Turing machines as the basis for a UC
system, enabling UC to be implemented as a framework in ILC. ILC captures basic
aspects of UC directly, such as explicit token passing concurrency and channel
based communication. Thus, ILC acts as a basis for implementing UC as opposed to
capturing UC directly as a core calculus.
(Easy)UC DSL~\citep{petrovic_uc_nodate} is a DSL for specifying UC entities in
Easycrypt~\citep{canetti_easyuc_2019}. Furthermore, it provides an
interpreter which when paired with a separate interpretation script, can execute
a given program. The script plays the role of a fixed UC environment or
adversary, specifying messages to be sent to a system under execution.
Assertions on output messages or modes of failure can also be included in these
scripts. UC DSL entities are explicit state machines where transitions must be
specified.  Entities also have directional ports by which they send and receive
messages. In contrast, UCFX provides suspension points given by performing
effects, obviating the need for manual calculation of machine states.
\citet{patrignani_universal_2024} connect UC with robust compilation (RC), a
framework for secure compilation. They introduce RILC (Reactive ILC), an
extension of ILC with a module system and trace semantics, and use it to
instantiate their framework to exhibit a correspondence between RC and UC. There is no direct implementation of RILC. Instead they create an analogous
models in DEEPSEC~\citep{cheval_deepsec_2018}, a decision procedure
for a process calculus. 

\paragraph{Other formalizations of compositional frameworks}
Symbolic UC~\citep{CSF:BohUnr13} introduces a symbolic UC variant expressed in
the applied pi calculus~\citep{POPL:AbaFou01}, and show how to use
ProVerif~\citep{CSF:Blanchet01} as a tool to prove UC security. The symbolic or
Dolev-Yao model~\citep{FOCS:DolYao81} of cryptography restricts the class of
adversaries considered; hence symbolic UC can be seen as a restricted form of
UC.
EasyUC~\citep{canetti_easyuc_2019} and \citet{CCS:BBGKS21} propose encodings of UC
variants into the EasyCrypt proof assistant~\citep{FOSAD:BDGKSS13}. In both
cases, UC entities must be expressed as pWhile programs though, so the authors
must use workarounds to capture the coroutine style of activation that is
typical for the UC framework.
EasyUC is a UC
library for EasyCrypt that implements UC by replacing interactive Turing
machines with EasyCrypt modules, maintaining an explicit message passing
semantics. In contrast, UCFX replaces explicit message passing with method calls
combined with effects and handlers.

IPDL (Interactive Probabilistic Dependency Logic)~\citep{gancher_core_2023} is a
process calculus designed to support equational reasoning about observational
equivalence.  It is restricted to confluent, i.e.\ data-race free, protocols in
contrast to full UC which has no such restriction.
Constructive Cryptography (CC)~\citep{TOSCA:Maurer11} is an alternative to UC
which also enjoys composition theorems. \citet{lochbihler_formalizing_2019}
extend CryptHOL~\citep{basin_crypthol_2020}, a framework for game-based
cryptographic proofs embedding in Isabelle/HOL, to support the formalization of
CC.

\section{Conclusion and future work}\label{sec:conclusion}

We introduced UCFX, a type-safe core calculus for Universal Composability with a
small step operational semantics based on effects and handlers. The four classes
of UC entities (functionalities, protocols, simulators, environments) are
composed according to their method interfaces and effect types which mediate the
allowed forms of interaction and communication.
Effects enable an adversary to learn leaked information while handlers provide a
means to trigger computation driven by such information. Moreover, the use of
affine shallow handlers in environments allows the adversarial scheduling of
execution. Effects and handlers thus compositionally capture the foundational
aspects of UC.
Finally, through two case studies, we illustrate that the ability to execute UCFX programs can provide evidence of functional correctness through testing, and proof of insecurity through falsification of indistinguishability.

\paragraph{Future work}
In the future we plan to prove a Universal Composition theorem which guarantees
security under composition. Currently, the evaluation of a composed
system into runtime data erases its structure. We plan to adapt our semantics to
maintain this structure throughout runtime execution, which will facilitate the
statement and proof of the UC theorem.  We aim to do so without losing the benefits of taking inspiration from various UC pseudocode approaches.\citep{DBLP:conf/eurocrypt/BobolzCKT26,DBLP:conf/tcc/BobolzFKT24}

Some restrictions enforced by UCFX are easy to lift, e.g. the method calling and
effect handling restrictions. 
Situationally, one does want functionalities to be able to call the methods of other
functionalities, especially those of so called global functionalities~\cite{DBLP:conf/tcc/CanettiDPW07}. Moreover,
it might be beneficial to allow the simulator to call methods, e.g., when acting
on behalf of corrupted parties.

One core component of UC which we have not included in the UCFX language is the notion of corruption, i.e.\ the ability for the adversary to take over an honest party.
Corruption can be either static or adaptive, with the former restricting the occurrence of corruption to before execution and the later allowing it throughout.
Corruption entails the revelation of all internal state of a party, and therefore is another distinct form of communication.
A first-class treatment of corruption in UCFX will require a changes to the type system and semantics to support adaptive corruption.

We also plan to investigate a Markov decision process (MDP) translation of our semantics similar to that of \citet{jourenko_automated_2025,jourenko_automated_2026}, allowing automatic searches for distinguishing environments.
Finite model checking of an MDP translation requires finiteness constraints on all aspects of UCFX, complementing the unbounded nature of our semantics.
When model checking becomes computationally infeasible due to constraint size, testing can still produce insights.

\bibliography{bibliography}

\appendix

\section{Core calculus}
\label{app:core-calculus}

This appendix contains a self-contained and complete account of the UCFX core calculus, its type systems, and proof of type safety.

\subsection{Syntax}\label{app:syntax}

\Cref{fig:term-box-syntax} describes the syntax for terms and boxes.
We use the notation $\many{T}$ to denote $n \geq 0$ instances of $T$, and $\manyone{T}$ to denote $n \geq 1$ instances of $T$.
Terms consist of two classes, values and computations, each of which is further split into normal and environment variants.
Boxes are first declared and used via instantiation in box expressions.

Normal values $\V$ are either variables $\x$, constants $\c$, value of unit type $\vunit{}$, pairs of values $\vpair{\V_1}{\V_2}$, or variant injections $\inj{\ell}{\V}$.
Environment values $\W$ are either variables $\x$, constants $\c$, value of unit type $\vunit{}$, pairs of values $\vpair{\W_1}{\W_2}$, variant injections $\inj{\ell}{\W}$, or promotion to ordinary use $\bang{\W}$.
Environment variables come from two disjoint sets of variables, the affine and ordinary, but we write the same metavariable $\x$ for each.
Normal computations $\M$ include pure computations $\return{\V}$, sequences of computations $\Let{\x}{\M}{\N}$, application of built-in functions $\apply{\fun}{\V}$, product matching $\Split{\V}{\x_1}{\x_2}{\M}$, variant matching $\Variant{\V}{\VariantCase{\ell}{\x}{\M}; \ldots}$, loops $\Loop{\V}{\x}{\M}$, effectful operation calls $\operation\alpha\op\V$, state assignment $\assign{\loc{l}}{\V}$, state lookup $\lookup{\loc{l}}$, and calls to external methods $\apply{\compid{i}{m}}{\V}$.
Tag variables $\alpha$ are a countable set of variables used to group effect operations.
Locations $\loc{l}$ are a countable set of labels for box local state.
Environment computations $\P$ include pure computations $\return{\W}$, sequences of computations $\Let{\x}{\P}{\Q}$, application of built-in functions $\apply{\fun}{\W}$, product matching $\Split{\W}{\x_1}{\x_2}{\P}$, variant matching $\Variant{\W}{\VariantCase{\ell}{\x}{\P}; \ldots}$, loops $\Loop{\W}{\x}{\P}$, binding of promoted values $\LetBang{\x}{\W}{\P}$, continuation creation $\Create{i}{m}$, and effect handling $\Handle{\W_1}{\W_2}{\H}$.
Auxiliary to effect handling are effect handler definitions $\H$ which consist of one return clause and zero or more operation clauses.

There are disjoint countable classes of ID's for functionalities $\funid{f}$, protocols $\proid{p}$, simulators $\simid{s}$, and environments $\envid{z}$ used for box declarations.
Furthermore, there is a countable set of instance ID's $\instid{i}$ for dependency information between boxes.
Instance ID's are used in conjunction with the countable set of method ID's $\methodid{m}$ to allow calls to external methods.
Method declarations $\Mthd$, written $\method{\methodid{m}}{\x}{\M}$, consist of a method ID $\methodid{m}$, a single argument variable $\x$ as a binder, and the body $\M$ which consists of a normal computation in which the argument variable may be used.
Handler declarations $\Hndlr$, written $\handler{op}{\p}{\M}$, consist of an operation $\op$ which they handle, a single parameter variable $\p$ as a binder, and a normal computation $\M$ in which the argument variable may be used.
Box declarations $\Box$ are used to define functionalities, protocols, simulators, and environments.
Functionalities, protocols, and simulators bind tag variables $\alpha\of\e$ in their respective bodies.
An additional commonality to functionalities, protocols, and simulators are constant declarations $\x\of\A$ (which are also binders); constants are restricted to normal value types.
Similarly, local state declarations $\loc{l}\of\B$ bring into scope the allowed locations for use in the body of a box; locations are restricted to normal value types and are initialized to a value possibly depending on constant declarations.
Protocols have instance arguments $\instid{i}\of\IT$, which allow external calls to instances in the body of these declarations.
Simulators also have instance arguments $\instid{i}\of\IT$, which allow external calls to instances which are private to the simulator, i.e. ony said simulator can call these instances.
The single instance argument for environments enable continuation creation.
The bodies of functionalities and protocols consist of method declarations $\Mthd$, simulators of handler declarations $\Hndlr$, and environments of a single environment computation $\P$.

Box expressions $\Exp$ consist of instantiations of functionalities $\funinst{\funid{\funid{f}}}{\alpha}{\many{\V}}$, protocols $\proinst{\proid{p}}{\alpha}{\many{\V}}{\manyone{\Exp}}$, and simulators $\siminst{\simid{s}}{\manyone{\alpha}}{\many{\V}}{\many{\Exp}}{\alpha}{\Exp}$.
Each take one or more tag variables $\alpha$ and a list of values assigned to the constants of a declaration.
Protocols and simulators instantiations take an additional list of instances matching the declared ones.
Simulators also take one additional instance which is the instance whose effects are handled by said simulator, which is accomplished through the binding of a tag variable
Finally, a complete program $\Prog$ is an environment $\envid{z}(\manyone{\alpha}.\Exp)$ closing over a single box instance and binding all remaining tag variables.

\begin{figure}[htbp]
  \begin{center}
    \begin{newsyntax}
      &\mathrlap{\V\gdefinedby}&           & \syncat{normal values} \\
      &    & \x                            & \synname{variables}    \\
      &\gor& \c                            & \synname{constants}    \\
      &\gor& \vunit                        & \synname{unit value}   \\
      &\gor& \mathrlap{\vpair{\V_1}{\V_2}} & \synname{pairing}      \\
      &\gor& \inj{\ell}{\V}                & \synname{variant}      \\
      &    &                               &                        \\
      &\mathrlap{\M, \N\gdefinedby}&                 & \syncat{normal computations} \\
      &    & \mathrlap{\return \V}                   & \synname{returner}           \\
      &\gor& \mathrlap{\Let{\x}{\M}{\N}}             & \synname{sequencing}         \\
      &\gor& \apply{\fun}{\V}                        & \synname{built-in func.'s}   \\
      &\gor& \Split[{                                & \synname{product}            \\
      &    & \quad}]{\V}{\x_1}{\x_2}{\M}             & \synname{matching}           \\
      &\gor& \Variant{\V}{                           & \synname{variant}            \\
      &    & \quad \VariantCase{\ell_1}{\x_1}{\M_1}  & \synname{matching}           \\
      &    & \quad \smash\vdots                      &                              \\
      &    & \quad \VariantCase{\ell_n}{\x_n}{\M_n}} &                              \\
      &\gor& \Loop{\V}{\x}{\M}                       & \synname{looping}            \\
      &\gor& {\operation\alpha\op\V}                 & \synname{operation call}     \\
      &\gor& \assign{\loc{l}}{\V}                    & \synname{assign state}       \\
      &\gor& \lookup{\loc{l}}                        & \synname{lookup state}       \\
      &\gor& \apply{\compid{i}{m}}{\V}               & \synname{external call}      \\
      &    &                                         &                              \\
      &\mathrlap{\W\gdefinedby}&           & \syncat{environment values} \\
      &    & \x                            & \synname{(un)rest. var.'s}  \\
      &\gor& \c                            & \synname{constants}         \\
      &\gor& \vunit                        & \synname{unit value}        \\
      &\gor& \mathrlap{\vpair{\W_1}{\W_2}} & \synname{pairing}           \\
      &\gor& \inj{\ell}{\W}                & \synname{variant}           \\
      &\gor& \bang{\W}                     & \synname{bang}              \\
      &    &                               &                             \\
      &\mathrlap{\P, \Q\gdefinedby}&                 & \syncat{env. computations}       \\
      &    & \mathrlap{\return \W}                   & \synname{returner}               \\
      &\gor& \mathrlap{\Let{\x}{\P}{\Q}}             & \synname{sequencing}             \\
      &\gor& \apply{\fun}{\W}                        & \synname{built-in func.'s}       \\
      &\gor& \Split[{                                & \synname{product}                \\
      &    & \quad}]{\W}{\x_1}{\x_2}{\P}             & \synname{matching}               \\
      &\gor& \Variant{\W}{                           & \synname{variant}                \\
      &    & \quad \VariantCase{\ell_1}{\x_1}{\P_1}  & \synname{matching}               \\
      &    & \quad \smash\vdots                      &                                  \\
      &    & \quad \VariantCase{\ell_n}{\x_n}{\P_n}} &                                  \\
      &\gor& \Loop{\W}{\x}{\P}                       & \synname{looping}                \\
      &\gor& \LetBang{\x}{\W}{\P}                    & \synname{bind promoted val.s} \\
      &\gor& \Create{i}{m}                           & \synname{create continuation}    \\
      &\gor& \mathrlap{\Handle{\W_1}{\W_2}{\H}}      &                                  \\
      &    &                                         & \synname{handling construct}
    \end{newsyntax}
    \hspace{-18pt}
    \begin{newsyntax}
      &\mathrlap{\x, \ldots}&      & \syncat{value variables} \\
      &\mathrlap{\loc{l}, \ldots}& & \syncat{locations}       \\
      &\mathrlap{\alpha, \ldots} & & \syncat{tag variables}   \\
      &    &                       &                          \\
      &\mathrlap{\funid{f}, \ldots}&    & \syncat{functionality ID's} \\
      &\mathrlap{\proid{p}, \ldots}&    & \syncat{protocol ID's}      \\
      &\mathrlap{\simid{s}, \ldots}&    & \syncat{simulator ID's}     \\
      &\mathrlap{\envid{z}, \ldots}&    & \syncat{environment ID's}   \\
      &\mathrlap{\instid{i}, \ldots}&   & \syncat{instance ID's}      \\
      &\mathrlap{\methodid{m}, \ldots}& & \syncat{method ID's}        \\
      &    &                            &                             \\
      &\mathrlap{\H\gdefinedby}&                                           & \syncat{handlers}          \\
      &    & \hOpClauses{\returnClause\x\P}                                & \synname{return clause}    \\
      &\gor& \H \uplus \hOpClauses{\handlerEntry{\alpha}{\op}{\p}{\k}{\Q}} & \synname{operation clause} \\
      &    &                                                               &                            \\
      &\mathrlap{\Mthd\gdefinedby}&        & \syncat{method declaration} \\
      &    & \method{\methodid{m}}{\x}{\M} &                             \\
      &    &                               &                             \\
      &\mathrlap{\Hndlr\gdefinedby}& & \syncat{handler declaration} \\
      &    & \handler{op}{\p}{\M}    &                              \\
      &    &                         &                              \\
      &\mathrlap{\Box\gdefinedby}&                                                                                                                                  & \syncat{box declarations} \\
      &    & \mathrlap{\func{\funid{f}}{\alpha\of\e}{\many{\x\of\A}}{\many{\assign{(\loc{l}\of\B)}{\V}}}{\manyone}{\Mthd}}                                                     &                \\
      &    &                                                                                                                                                        & \synname{functionality}   \\
      &\gor& \mathrlap{\prot{\proid{p}}{\alpha\of\e}{\many{\x\of\A}}{\manyone{\instid{i}\of\IT}}{\many{\assign{(\loc{l}\of\B)}{\V}}}{\manyone{\Mthd}}}              &                           \\
      &    &                                                                                                                                                        & \synname{protocol}        \\
      &\gor& \mathrlap{\sim{\simid{s}}{\manyone{\alpha\of\e}}{\many{\x\of\A}}{\many{\instid{i}\of\IT}}{\many{\assign{(\loc{l}\of\B)}{\V}}}{\many{\Hndlr}}}             &                           \\
      &    &                                                                                                                                                        & \synname{simulator}       \\
      &\gor& \env{\envid{z}}{\instid{i}\of\IT}{\P}                                                                                                                  & \synname{environment}     \\
      &    &                                                                                                                                                        &                           \\
      &\mathrlap{\Exp\gdefinedby}&                                               & \syncat{box expression}       \\
      &    & \funinst{\funid{f}}{\alpha}{\many{\V}}                                      & \synname{functionality inst.} \\
      &\gor& \proinst{\proid{p}}{\alpha}{\many{\V}}{\manyone{\Exp}}                      & \synname{protocol inst.}      \\
      &\gor& \siminst{\simid{s}}{\manyone{\alpha}}{\many{\V}}{\many{\Exp}}{\alpha}{\Exp} & \synname{simulator inst.}     \\
      &    &                                                                     &                               \\
      &\mathrlap{\Prog\gdefinedby}&           & \syncat{program} \\
      &    & \envid{z}(\manyone{\alpha}.\Exp) &
    \end{newsyntax}
  \end{center}
  \caption{Syntax for terms and boxes}
  \label{fig:term-box-syntax}
\end{figure}

\subsection{Type system}\label{app:type-system}

\Cref{fig:kinds-and-types} describes the kinds and types of our system.
Throughout, we have two different categories of types and kinds, normal and environment.

Kinds ensure the well-formedness of types, contexts, handlers, instances, and boxes.
Effect, normal value, environment value, normal computation, and environment computation kinds govern types.
Normal value, affine/ordinary environment value, location, instance, and tag context kinds govern their namesakes.
Furthermore, the handling construct found in environments has a restricted form compared to typical handlers and thus requires kinding.
Finally, box and instance kinds dictate the form of box and instance types.

Box types $\BT$ depend on instance types.
Instance types $\IT$ describe the methods contained in a box through the input and output types.
A functionality type ${\FunType{\e}{\many{\A}}{\IT}}$ describes the allowed effects $\e$, input constant types, and the produced instance types.
The allowed effects will be controlled via tag variable argument of type $\e$.
Protocol types ${\ProType{\e}{\many{\A}}{\manyone{\IT_{\text{in}}}}{\IT_{\text{out}}}}$ are analogous and additionally describe the input instance types used for external calls.
Simulators types ${\SimType{\manyone{\e}}{\many{\A}}{\many{\IT}}{\e'}}$ describe the allowed effects $\manyone{\e}$, constant and instance inputs, and the effect $\e'$ which is handled.
The $\forall \iota$ notation represents the ability for simulator instantiations to be applied to many different instance types.
Environment types $\EnvType{\manyone{\e}}{\IT}$ describe the exact form of the instance type $\IT$ which they close over and the effects $\manyone{\e}$ that $\IT$ may perform, and notes that environments returns a determination between the real and ideal worlds.

Normal value types $\A$ consist of the unit type $\vUnitTypeN$, product types $\vProdTypeN{\A_1}{\A_2}$, and variant types $\VariantTypeN{\VariantConstructor{\ell}{\A} \vand \ldots}$.
Environment value types $\X$ consist of the unit type $\vUnitTypeZ$, product types $\vProdTypeZ{\X_1}{\X_2}$, variant types $\VariantTypeZ{\VariantConstructor{\ell}{\X} \vand \ldots}$, bang types $\BangType{\X}$, and continuation types $\Cont{\T}{\A}{\C}$ which contains a tag context $\T$ describing their effects.
Normal computation types $\C$ are returner types $\F\A$, and environment computation types $\Z$ are returner types $\F\X$.
Environment handler types $\HandlerType{\A}{\T}{\Z}$ are annotated with tag context $\T$ describing the effects they handle.

Effect types $\e$ are a finite set of distinct operation labels $\set{\op \Arity{\Ar{n}}{\Pa{n}}, \ldots}$ with input and output types, which are restricted to be normal value types.

Finally, there are normal value, affine/ordinary environment value, location, instance, and tag contexts, each of which is a finite sets of distinct variables.
Note that location contexts may only contain normal value types.

\begin{figure}[htbp]
  \begin{center}
    \begin{newsyntax}
      &\mathrlap{K\gdefinedby} &                & \syncat{kinds}                         \\
      &    & \EffectKind                        & \synname{effect types}                 \\
      &\gor& \ValueKind{n}                      & \synname{$\mathbb{n}$-value types}     \\
      &\gor& \ValueKind{z}                      & \synname{$\mathbb{z}$-value types}     \\
      &\gor& \mathrlap{\ComputationKind{\T}{n}} & \synname{$\mathbb{n}$-comp. types}     \\
      &\gor& \mathrlap{\ComputationKind{\T}{z}} & \synname{$\mathbb{z}$-comp. types}     \\
      &\gor& \VContextKind{n}                   & \synname{$\mathbb{n}$-value contexts}  \\
      &\gor& \VContextKind{z}                   & \synname{$\mathbb{z}$-value contexts}  \\
      &\gor& \VContextKindUn                    & \synname{$!\mathbb{z}$-value contexts} \\
      &\gor& \LContextKind                      & \synname{location contexts}            \\
      &\gor& \IContextKind                      & \synname{instance contexts}            \\
      &\gor& \TContextKind                      & \synname{tag contexts}                 \\
      &\gor& \ZHandlerKind                      & \synname{env. handlers}                \\
      &\gor& \InstanceKind                      & \synname{instance types}               \\
      &\gor& \BoxKind                           & \synname{box types}                    \\
      &    &                                    &                                        \\
      &\mathrlap{\IT\gdefinedby} &                                              & \syncat{instance types} \\
      &    & \left\{ \manyone{\MethodType{\methodid{m}}{\A}{\C}} \right\}       &                         \\
      &    &                                                                    &                         \\
      &\mathrlap{\BT\gdefinedby} &                                         & \syncat{box types}        \\
      &    & \FunType{\e}{\many{\A}}{\IT}                                  & \synname{functionalities} \\
      &\gor& \mathrlap{\ProType{\e}{\many{\A}}{\manyone{\IT}}{\IT}}        & \synname{protocols}       \\
      &\gor& \mathrlap{\SimType{\manyone{\e}}{\many{\A}}{\many{\IT}}{\e'}} &                           \\
      &    &                                                               & \synname{simulators}      \\
      &\gor& \mathrlap{\EnvType{\manyone{\e}}{\IT}}                        &                           \\
      &    &                                                               & \synname{environments}    \\
      &    &                                                               &                           \\
      &\mathrlap{\Sigma\gdefinedby} &                                  & \syncat{location contexts} \\
      &    & \mathrlap{\loc{l}_1 \of \A_1, \ldots, \loc{l}_n \of \A_n} &                            \\
      &    &                                                           &                            \\
      &\mathrlap{\Inst\gdefinedby} &                                           & \syncat{instance contexts} \\
      &    & \mathrlap{\instid{i}_1 \of \IT_1, \ldots, \instid{i}_n \of \IT_n} &                            \\
      &    &                                                                   &                            \\
      &\mathrlap{\T\gdefinedby} &                                    & \syncat{tag contexts} \\
      &    & \mathrlap{\alpha_1 \of \e_1, \ldots, \alpha_n \of \e_n} &
    \end{newsyntax}
    \qquad
    \begin{newsyntax}
      &\mathrlap{\A,\B\gdefinedby} &                                    & \syncat{$\mathbb{n}$-value types} \\
      &    & \vUnitTypeN                                                & \synname{unit}                    \\
      &\gor& \mathrlap{\vProdTypeN{\A_1}{\A_2}}                         & \synname{products}                \\
      &\gor& \VariantTypeN{\mathrlap{\VariantConstructor{\ell_1}{\A_1}} & \synname{variants}                \\
      &    & \vand\ldots \vand \VariantConstructor{\ell_n}{\A_n}}       &                                   \\
      &    &                                                            &                                   \\
      &\mathrlap{\X,\Y\gdefinedby} &                                    & \syncat{$\mathbb{z}$-value types} \\
      &    & \vUnitTypeZ                                                & \synname{unit}                    \\
      &\gor& \mathrlap{\vProdTypeZ{\X_1}{\X_2}}                         & \synname{products}                \\
      &\gor& \VariantTypeZ{\mathrlap{\VariantConstructor{\ell_1}{\X_1}} & \synname{variants}                \\
      &    & \vand\ldots \vand \VariantConstructor{\ell_n}{\X_n}}       &                                   \\
      &\gor& \BangType{\X}                                              & \synname{bang}                    \\
      &\gor& \Cont{\T}{\A}{\C}                                          & \synname{continuation}            \\
      &    &                                                            &                                   \\
      &\mathrlap{\C\gdefinedby} & & \syncat{$\mathbb{n}$-comp. types} \\
      &    & \F\A                 & \synname{returners}               \\
      &    &                      &                                   \\
      &\mathrlap{\Z\gdefinedby} & & \syncat{$\mathbb{z}$-comp. types} \\
      &    & \F\X                 & \synname{returners}               \\
      &    &                      &                                   \\
      &\mathrlap{\HT \gdefinedby} &              & \syncat{env. handler types} \\
      &    & \mathrlap{\HandlerType{\A}{\T}{\Z}} &                             \\
      &    &                                     &                             \\
      &\mathrlap{\e\gdefinedby} &                       & \syncat{effects}           \\
      &    & \pure                                      & \synname{pure effect}      \\
      &\gor& \set{\op \Arity{\Ar{n}}{\Pa{n}}} \uplus \e & \synname{arity assignment} \\
      &    &                                            &                            \\
      &\mathrlap{\G{n}\gdefinedby} &          & \syncat{$\mathbb{n}$-value contexts} \\
      &    & \x_1\of\A_1, \ldots, \x_n\of\A_n &                                      \\
      &    &                                  &                                      \\
      &\mathrlap{\G{z}\gdefinedby} &          & \syncat{$\mathbb{z}$-value contexts} \\
      &    & \x_1\of\X_1, \ldots, \x_n\of\X_n &                                      \\
      &    &                                  &                                      \\
      &\mathrlap{\D\gdefinedby} &             & \syncat{$!\mathbb{z}$-value contexts} \\
      &    & \x_1\of\X_1, \ldots, \x_n\of\X_n &                                       \\
      &    &                                  &                                       \\
    \end{newsyntax}
  \end{center}
  \caption{Kinds and types}
  \label{fig:kinds-and-types}
\end{figure}

\Cref{fig:kind-system,fig:kind-system-cont} describes the kinding judgments.
The main job of our kind system is to restrict type usage and to control the interaction between the normal and environment categories.
The kinding judgments for effects enforce distinctness of operation labels.
The judgments for normal value, affine/ordinary environment value, location, instance, and tag contexts are straightforward.
Normal and environment value kinding are similar; additional environment cases are the bang and continuation types.
The continuation type tracks the effects used by the continuation and restricts continuations to only accept and produce normal types.
This discipline prevents continuations from being passed to methods or continuations.
Normal and environment computation kinding each allow a value type of the matching category to form a computation type at any effect.
Environment handler kinding enforces that the handled effects matches the effects of the return computation type.
Instance kinding ensures that all methods have access to the same effects.
Box kinding is straightforward.

\begin{figure}[htbp]
  \begin{center}
    \(
      \begin{array}{c}
        \text{\figheading{Effect kinding} $\quad\boxed{\kinf\e{\EffectKind}}$}
        \\[12pt]
        \inferrule{~}{\kinf\emptyset\EffectKind}
        \quad
        \inferrule{
          \kinf{\Pa{n}}{\ValueKind{n}} \\
          \kinf{\Ar{n}}{\ValueKind{n}} \\
          \op\notin\e \\
          \kinf\e\EffectKind
        }{
          \kinf{\set{\op \Arity{\Ar{n}}{\Pa{n}}} \uplus \e}\EffectKind
        }
        \\[12pt]
        \text{\figheading{$\mathbb{n}$-value context kinding} $\quad\boxed{\kinf{\G{n}}{\VContextKind{n}}}$}
        \\[12pt]
        \inferrule{
          \text{for all $\x \in \Dom[\!\!]{\G{n}}$: } \kinf{{\G{n}}(x)}\ValueKind{n}
        }{
          \kinf{\G{n}}{\VContextKind{n}}
        }
      \end{array}
    \)
    \bigskip \\
    \(
      \begin{array}{cc}
        \text{\figheading{$\mathbb{z}$-value context kinding} $\quad\boxed{\kinf{\G{z}}{\VContextKind{z}}}$}
        &
        \text{\figheading{$!\mathbb{z}$-value context kinding} $\quad\boxed{\kinf{\D}{\VContextKindUn}}$} \\[12pt]
        \inferrule{
          \text{for all $\x \in \Dom[\!\!]{\G{z}}$: } \kinf{{\G{z}}(x)}\ValueKind{z}
        }{
          \kinf{\G{z}}{\VContextKind{z}}
        }
        &
        \inferrule{
          \text{for all $\x \in \Dom[\!\!]{\D}$: } \kinf{{\D}(x)}\ValueKind{z}
        }{
          \kinf{\D}{\VContextKindUn}
        }
      \end{array}
    \)
    \bigskip \\
    \(
      \begin{array}{cc}
        \text{\figheading{Location context kinding} $\quad\boxed{\kinf{\Sigma}{\LContextKind}}$}
        &
        \text{\figheading{Tag context kinding} $\quad\boxed{\kinf{\T}{\TContextKind}}$} \\[12pt]
        \inferrule{
          \text{for all $\loc{l} \in \Dom[\!\!]{\Sigma}$: } \kinf{{\Sigma}(\loc{l})}\ValueKind{n}
        }{
          \kinf{\Sigma}{\LContextKind}
        }
        &
        \inferrule{
          \text{for all $\alpha \in \Dom[\!\!]{\T}$: } \kinf{{\T}(\alpha)}\EffectKind
        }{
          \kinf{\T}{\TContextKind}
        }
      \end{array}
    \)
    \bigskip \\
    \(
      \begin{array}{cc}
        \text{\figheading{$\mathbb{n}$-value kinding} $\quad\boxed{\kinf{\A}{\ValueKind{n}}}$}
        &
        \text{\figheading{$\mathbb{z}$-value kinding} $\quad\boxed{\kinf{\X}{\ValueKind{z}}}$} \\[12pt]
        \begin{array}{c}
          \inferrule{~}{\kinf{\vUnitTypeN}{\ValueKind{n}}}
          \\[12pt]
          \inferrule{
            \kinf{\A_1}{\ValueKind{n}} \\
            \kinf{\A_2}{\ValueKind{n}}
          }{
            \kinf{\vProdTypeN{\A_1}{\A_2}}{\ValueKind{n}}
          } \\[12pt]
          \inferrule{
            \text{$\ell_i$'s distinct} \\\\
            \text{for every $1 \leq i \leq n$: } \kinf{\A_i}{\ValueKind{n}}
          }{
            \kinf{\VariantTypeN{
              \VariantConstructor{\ell_1}{\A_1}
              \vand\ldots\vand
              \VariantConstructor{\ell_n}{\A_n}}
            }{
              \ValueKind{n}
            }
          }
        \end{array}
        &
        \begin{array}{c}
          \inferrule{~}{\kinf{\vUnitTypeZ}{\ValueKind{z}}}
          \quad
          \inferrule{
            \kinf{\X_1}{\ValueKind{z}} \\
            \kinf{\X_2}{\ValueKind{z}}
          }{
            \kinf{\vProdTypeZ{\X_1}{\X_2}}{\ValueKind{z}}
          }
          \\[12pt]
          \inferrule{
            \text{$\ell_i$'s distinct} \\\\
            \text{for every $1 \leq i \leq n$: } \kinf{\X_i}{\ValueKind{z}}
          }{
            \kinf{\VariantTypeZ{
              \VariantConstructor{\ell_1}{\X_1}
              \vand\ldots\vand
              \VariantConstructor{\ell_n}{\X_n}}
            }{
              \ValueKind{z}
            }
          }
          \\[12pt]
          \inferrule{
            \kinf{\X}{\ValueKind{z}}
          }{
            \kinf{\BangType{\X}}{\ValueKind{z}}
          }
          \quad
          \inferrule{
            \kinf{\A}{\ValueKind{n}} \\
            \kinf{\C}{\ComputationKind{\T}{n}}
          }{
            \kinf{\Cont{\T}{\A}{\C}}{\ValueKind{z}}
          }
        \end{array}
      \end{array}
    \)
    \bigskip \\
    \(
      \begin{array}{cc}
        \text{\figheading{$\mathbb{n}$-computation kinding}}
        &
        \text{\figheading{$\mathbb{z}$-computation kinding}} \\[6pt]
        \boxed{\kinf{\C}{\ComputationKind{\T}{n}}}$ $(\kinf\T\TContextKind)
        &
        \boxed{\kinf{\Z}{\ComputationKind{\T}{z}}}$ $(\kinf\T\TContextKind)
        \\[12pt]
        \inferrule{\kinf{\A}{\ValueKind{n}}}{\kinf{\F{\A}}{\ComputationKind{\T}{n}}}
        &
        \inferrule{\kinf{\X}{\ValueKind{z}}}{\kinf{\F{\X}}{\ComputationKind{\T}{z}}}
      \end{array}
    \)
    \bigskip \\
    \figheading{Environment handler kinding} $\quad\boxed{\kinf \HT\ZHandlerKind}$
    \bigskip \\
    \(
      \begin{array}{c}
        \inferrule{
          \kinf{\A}{\ValueKind{n}} \\
          \kinf{\T}\TContextKind \\
          \kinf{\Z}{\ComputationKind{\T}{z}}
        }{
          \kinf{\HandlerType{\A}{\T}{\Z}}\ZHandlerKind
        }
      \end{array}
    \)
  \end{center}
  \caption{Kind system}
  \label{fig:kind-system}
\end{figure}

\begin{figure}[htbp]
  \begin{center}
    \(
      \begin{array}{cc}
        \text{\figheading{Instance kinding} $\quad\boxed{\kinf \IT\InstanceKind}$}
        &
        \text{\figheading{Instance context kinding} $\quad\boxed{\kinf{\Inst}{\IContextKind}}$}
        \\[12pt]
        \inferrule{
          \text{$\methodid{m}_i$ distinct} \\
          \text{for every $1 \leq i \leq n$: }\quad \\\\
          \rule{0pt}{11pt}
          \kinf{\A_{i}}{\ValueKind{n}} \\
          \kinf{\C_i}{\ComputationKind{\T}{n}}
        }{
          \kinf{\left\{ \MethodType{\methodid{m}_i}{\A_{i}}{\C_i} \right\}_{i \in \set{1,\ldots,n}}}{\InstanceKind}
        }
        &
        \inferrule{
          \text{for all $\instid{i} \in \Dom[\!\!]{\Inst}$: } \kinf{\Inst(\instid{i})}{\InstanceKind}
        }{
          \kinf{\Inst}{\IContextKind}
        }
      \end{array}
    \)
    \bigskip \\
    \figheading{Box kinding} $\quad\boxed{\kinf \BT\BoxKind}$
    \bigskip \\
    \(
    \begin{array}{c}
      \inferrule{
        \kinf{\e}{\EffectKind} \\
        \many{\kinf{\A}{\ValueKind{n}}} \\
        \kinf{\IT}{\InstanceKind}
      }{
        \kinf{\FunType{\e}{\many{\A}}{\IT}}{\BoxKind}
      }
      \quad
      \inferrule{
        \kinf{\e}{\EffectKind} \\
        \many{\kinf{\A}{\ValueKind{n}}} \\\\
        \rule{0pt}{11pt}
        \manyone{\kinf{\IT_{\text{in}}}{\InstanceKind}} \\
        \kinf{\IT_{\text{out}}}{\InstanceKind}
      }{
        \kinf{\ProType{\e}{\many{\A}}{\manyone{\IT_{\text{in}}}}{\IT_{\text{out}}}}{\BoxKind}
      }
      \\[12pt]
      \inferrule{
        \manyone{\kinf{\e}{\EffectKind}} \\
        \kinf{\e'}{\EffectKind} \\\\
        \rule{0pt}{11pt}
        \many{\kinf{\A}{\ValueKind{n}}} \\
        \many{\kinf{\IT}{\InstanceKind}}
      }{
        \kinf{\SimType{\manyone{\e}}{\many{\A}}{\many{\IT}}{\e'}}{\BoxKind}
      }
      \quad
      \inferrule{
        \manyone{\kinf{\e}{\EffectKind}} \\
        \kinf{\IT}{\InstanceKind}
      }{
        \kinf{\EnvType{\manyone{\e}}{\IT}}{\BoxKind}
      }
    \end{array}
    \)
  \end{center}
  \caption{Kind system continued}
  \label{fig:kind-system-cont}
\end{figure}

\Cref{fig:term-type-system,fig:term-type-system-cont} describes the term type system of our language.
Note that there are no exchange, weakening, or contraction rules for normal variable contexts $\G{n}$ and ordinary environment variable contexts $\D$.
Exchange is subsumed by our contexts being finite sets.
Using a variable zero or many times is achieved through the base rule for variable introduction and the constancy of contexts throughout the judgments.
Similarly, there are no exchange and weakening rules for the affine environment variable contexts $\G{z}$.
Dropping a variable from $\G{z}$ is allowed through the variable introduction rule and bang rule, but multiple use is prevented through the disjoint union, $+$, of affine contexts throughout the judgments.
Value typing is standard for the normal category.
For the environment category, variables can be introduced from either context, but the affine context $\G{z}$ must be split between sub-terms.
Promotion to ordinary use $\bang{\W}$ requires that the affine context can be restricted solely to variables with promoted (\BangType{-}'ed) types.
Note that there is no term former for continuations, they may only be introduced as variables via the continuation creation computation by environments.

Normal computation typing judgments use a tag context $\T$, instance context $\Inst$, location context $\Sigma$, and normal value context $\G{n}$.
The tag context gives access to effectful operations.
The basic typing judgments are standard.
Looping computations are in the style of \citet{elgot_monadic_1975}, but as we have labelled variants we enforce particular and evocative labels.
The normal computation typing rules allow for effectful operations $\operation{\alpha}{\op}{\V}$ to be performed, but only if $\alpha \of \e$ is in the tag context $\T$ and $\op \in \e$.
Finally, note that calling an external function can lead to effects being performed, but these effects are not tracked at the level of computation terms.

In order to connect the normal and environment fragments, we define an embedding of normal value types into environment value types, given by
\begin{gather*}
  (\vUnitTypeN)^{\star} = \vUnitTypeZ
  \quad
  (\vProdTypeN{\A_1}{\A_2})^{\star} = \vProdTypeZ{\BangType{(\A_1)^{\star}}}{\BangType{(\A_2)^{\star}}}
  \\
  (\VariantTypeN{
    \VariantConstructor{\ell_1}{\A_1}
    \vand\ldots\vand
    \VariantConstructor{\ell_n}{\A_n}
  })^{\star} =
  \VariantTypeZ{
    \VariantConstructor{\ell_1}{\BangType{(\A_1)^{\star}}}
    \vand\ldots\vand
    \VariantConstructor{\ell_n}{\BangType{(\A_n)^{\star}}}
  }.
\end{gather*}

The environment computation fragment uses a tag context $\T$, instance context $\Inst$, ordinary environment value context $\D$, and affine environment value context $\G{z}$.
Thus, as in the environment value case, the affine variables may only be used zero times or one time.
The tag context $\T$ serves a different role here compared to the normal fragment.
We can create a continuation from any method of the available instances and this is the sole way to create a value of a continuation type.
The tag context $\T$ is included in this continuation type.
The result of a create call can then be sequenced to give access to a variable of continuation type.
Environment handlers $\Handle{\W_1}{\W_2}{\H}$ are a restricted form of shallow handlers.
Essentially, it handles the computation that results from applying $\W_1$ to $\W_2$.
Observe that the continuation and handler effects, recorded in $\T$, match the tag context of the handler computation.
The typing of the environment handler clauses also ensures compatibility across the two categories of value types.
Finally, we use the $(-)^{\star}$ operation to ensure compatibility between normal and environment value types when needed.

\begin{figure}[htbp]
  \begin{center}
    \figheading{Normal value typing} $\boxed{\vinfn{\G{n}}{\V}{\A}}$ $(\kinf{\G{n}}{\VContextKind{n}},\A\of\ValueKind{n})$
    \medskip \\
    \(
        \begin{array}{c}
          \inferrule[Var$^\mathbb{n}$]{(\x\of{\A}) \in \G{n}}{\vinfn{\G{n}}{\x}{\A}}
          \inferlabel{var-n}[Var$^\mathbb{n}$]
          \quad
          \inferrule[Unit$^\mathbb{n}$]{~}{\vinfn{\G{n}}{\vunit}{\vUnitTypeN}}
          \inferlabel{unit-n}[Unit$^\mathbb{n}$]
          \\[12pt]
          \inferrule[Pair$^\mathbb{n}$]{
            \vinfn{\G{n}}{\V_1}{\A_1} \\
            \vinfn{\G{n}}{\V_2}{\A_2}
          }{
            \vinfn{\G{n}}{\vpair{\V_1}{\V_2}}{\vProdTypeN{\A_1}{\A_2}}
          }
          \inferlabel{pair-n}[Pair$^\mathbb{n}$]
          \quad
          \inferrule[Inj$^\mathbb{n}$]{
            \vinfn{\G{n}}\V{\A_i}
          }{
            \vinfn{\G{n}}{\inj[\VariantTypeN{\ell_i, \A_i}_{i \in I}]{\ell_i}\V}{
              \VariantTypeN{\VariantConstructor{\ell_1}{\A_1}
              \vand\ldots
              \vand\VariantConstructor{\ell_n}{\A_n}}
            }
          }
          \inferlabel{inj-n}[Inj$^\mathbb{n}$]
        \end{array}
    \)
    \bigskip \\
    \figheading{Environment value typing} $\boxed{\vinfz{\D}{\G{z}}{\W}{\X}}$ $(\kinf{\D}{\VContextKindUn}, \G{z}\of\VContextKind{z}, \X\of\ValueKind{z})$
    \medskip \\
    \(
        \begin{array}{c}
          \inferrule[RVar$^\mathbb{z}$]{(\x\of{\X}) \in \G{z}}{\vinfz{\D}{\G{z}}{\x}{\X}}
          \inferlabel{rvar-z}[RVar$^\mathbb{z}$]
          \quad
          \inferrule[UVar$^\mathbb{z}$]{(\x\of{\X}) \in \D}{\vinfz{\D}{\G{z}}{\x}{\X}}
          \inferlabel{uvar-z}[UVar$^\mathbb{z}$]
          \quad
          \inferrule[Unit$^\mathbb{z}$]{~}{\vinfz{\D}{\G{z}}{\vunit}{\vUnitTypeZ}}
          \inferlabel{unit-z}[Unit$^\mathbb{z}$]
          \quad
          \inferrule[Bang]{
            \vinfz{\D}{\G{z}_1}{\W}{\X} \\
            \bang{\G{z}_1}
          }{
            \vinfz{\D}{\G{z}_1 + \G{z}_2}{\bang{\W}}{\BangType{\X}}
          }
          \inferlabel{bang}[Bang]
          \\[12pt]
          \inferrule[Pair$^\mathbb{z}$]{
            \vinfz{\D}{\G{z}_1}{\W_1}{\X_1} \\
            \vinfz{\D}{\G{z}_2}{\W_2}{\X_2}
          }{
            \vinfz{\D}{\G{z}_1 + \G{z}_2}{\vpair{\W_1}{\W_2}}{\vProdTypeZ{\X_1}{\X_2}}
          }
          \inferlabel{pair-z}[Pair$^\mathbb{z}$]
          \quad
          \inferrule[Inj$^\mathbb{z}$]{
            \vinfz{\D}{\G{z}}\W{\X_i}
          }{
            \vinfz{\D}{\G{z}}{\inj[\VariantTypeZ{\ell_i, \X_i}_{i \in I}]{\ell_i}\W}{
              \VariantTypeZ{\VariantConstructor{\ell_1}{\X_1}
              \vand\ldots
              \vand\VariantConstructor{\ell_n}{\X_n}}
            }
          }
          \inferlabel{inj-z}[Inj$^\mathbb{z}$]
        \end{array}
    \)
    \bigskip \\
    \figheading{Normal computation typing} $\quad \boxed{\cinfn{\G{n}}{\M}{\C}}$ $(\kinf{\T}{\TContextKind}, \Inst \of \IContextKind, \Sigma \of \LContextKind, \G{n} \of \VContextKind{n}, \C \of \ComputationKind{\T}{n})$
    \medskip \\
    \(
    \begin{array}{c}
      \inferrule[Return$^\mathbb{n}$]{
        \vinfn{\G{n}}{\V}{\A}
      }{
        \cinfn{\G{n}}{\return\V}{\F\A}
      }
      \inferlabel{return-n}[Return$^\mathbb{n}$]
      \quad
      \inferrule[Let$^\mathbb{n}$]{
        \cinfn{\G{n}}{\M}{\F\A} \\
        \cinfn{\G{n},\x\of\A}{\N}{\C}
      }{
        \cinfn{\G{n}}{\Let{\x}{\M}{\N}}{\C}
      }
      \inferlabel{let-n}[Let$^\mathbb{n}$]
      \\[12pt]
      \inferrule[App$^\mathbb{n}$]{
        \vinfn{\G{n}}{\V}{\A} \\
        \fun \colon \A \to \B
      }{
        \cinfn{\G{n}}{\apply{\fun}{\V}}{\F\B}
      }
      \inferlabel{app-n}[App$^\mathbb{n}$]
      \quad
      \inferrule[Split$^\mathbb{n}$]{
        \vinfn{\G{n}}{\V}{\vProdTypeN{\A_1}{\A_2}} \\\\
        \cinfn{\G{n},\x_1\of\A_1,\x_2\of\A_2}{\M}{\C}
      }{
        \cinfn{\G{n}}{\Split{\V}{\x_1}{\x_2}{\M}}{\C}
      }
      \inferlabel{split-n}[Split$^\mathbb{n}$]
      \\[12pt]
      \inferrule[Case$^\mathbb{n}$]{
        \vinfn{\G{n}}\V{}{\VariantTypeN{\VariantConstructor{\ell_1}{\A_1}\vand\cdots\vand\VariantConstructor{\ell_n}{\A_n}}} \\\\
        \text{for every $1 \leq i \leq n$: } \cinfn{\G{n}, \x_i : \A_i}{\M_i}{\C}
      }{
        \cinfn{\G{n}}{
          \Variant{\V}{
            \VariantCase{\ell_1}{\x_1}{\M_1};
            \cdots;
            \VariantCase{\ell_n}{\x_n}{\M_n}
          }
        }{
          \C
        }
      }
      \inferlabel{case-n}[Case$^\mathbb{n}$]
      \\[12pt]
      \inferrule[Loop$^\mathbb{n}$]{
        \vinfn{\G{n}}{\V}{\A} \\
        \cinfn{\G{n}, \x \of \A}{\M}{\F\VariantTypeN{\VariantConstructor{\text{next}}{\A}\vand\VariantConstructor{\text{stop}}{\B}}}
      }{
        \cinfn{\G{n}}{\Loop{\V}{\x}{\M}}{\F \B}
      }
      \inferlabel{loop-n}[Loop$^\mathbb{n}$]
      \\[12pt]
      \inferrule[Operation]{
        (\alpha\of\e) \in \T \\\\
        (\op\Arity{\Ar{n}}{\Pa{n}}) \in \e \\
        \vinfn{\G{n}}{\V}{\Pa{n}}
      }{
        \cinfn{\G{n}}{\operation\alpha\op{\V}}{\F\Ar{n}}
      }
      \inferlabel{operation}[Operation]
      \\[12pt]
      \inferrule[Set]{
        (\loc{l}\of{\A}) \in \Sigma \\
        \vinfn{\G{n}}{\V}{\A}
      }{
        \cinfn{\G{n}}{\assign{\loc{l}}{\V}}{\F\vUnitTypeN}
      }
      \inferlabel{set}[Set]
      \quad
      \inferrule[Get]{
        (\loc{l}\of{\A}) \in \Sigma
      }{
        \cinfn{\G{n}}{\;\lookup{\loc{l}}}{\F\A}
      }
      \inferlabel{get}[Get]
      \quad
      \inferrule[Call]{
        (\instid{i}\of\IT) \in \Inst \\\\
        \MethodType{\methodid{m}}{\A}{\F\B} \in \IT \\
        \vinfn{\G{n}}{\V}{\A}
      }{
        \cinfn{\G{n}}{\apply{\compid{i}{m}}{\V}}{\F\B}
      }
      \inferlabel{call}[Call]
    \end{array}
    \)
  \end{center}
  \caption{Type system for terms}
  \label{fig:term-type-system}
\end{figure}

\begin{figure}[htbp]
  \begin{center}
    \figheading{Environment computation typing} $\quad \boxed{\cinfz{\D}{\G{z}}{\P}{\Z}}$ $(\kinf{\T}{\TContextKind}, \Inst \of \IContextKind, \D \of \VContextKindUn, \G{z} \of \VContextKind{z}, \Z \of \ComputationKind{\T}{z})$
    \bigskip \\
    \(
    \begin{array}{c}
      \inferrule[Return$^\mathbb{z}$]{
        \vinfz{\D}{\G{z}}{\W}{\X}
      }{
        \cinfz{\D}{\G{z}}{\return\W}{\F\X}
      }
      \inferlabel{return-z}[Return$^\mathbb{z}$]
      \quad
      \inferrule[Let$^\mathbb{z}$]{
        \cinfz{\D}{\G{z}_1}{\P}{\F\X} \\
        \cinfz{\D}{\G{z}_2,\x\of\X}{\Q}{\Z}
      }{
        \cinfz{\D}{\G{z}_1 + \G{z}_2}{\Let{\x}{\P}{\Q}}{\Z}
      }
      \inferlabel{let-z}[Let$^\mathbb{z}$]
      \\[12pt]
      \inferrule[App$^\mathbb{z}$]{
        \vinfz{\D}{\G{z}}{\W}{\X} \\
        \fun \colon \A \to \B \\\\
        \A^{\star} = \X \\
        \B^{\star} = \Y
      }{
        \cinfz{\D}{\G{z}}{\apply{\fun}{\W}}{\F\Y}
      }
      \inferlabel{app-z}[App$^\mathbb{z}$]
      \quad
      \inferrule[Split$^\mathbb{z}$]{
        \vinfz{\D}{\G{z}_1}{\W}{\vProdTypeZ{\X_1}{\X_2}} \\
        \cinfz{\D}{\G{z}_2,\x_1\of\X_1,\x_2\of\X_2}{\P}{\Z}
      }{
        \cinfz{\D}{\G{z}_1 + \G{z}_2}{\Split{\W}{\x_1}{\x_2}{\P}}{\Z}
      }
      \inferlabel{split-z}[Split$^\mathbb{z}$]
      \\[12pt]
      \inferrule[Case$^\mathbb{z}$]{
        \vinfz{\D}{\G{z}_1}\W{}{\VariantTypeZ{\VariantConstructor{\ell_1}{\X_1}\vand\cdots\vand\VariantConstructor{\ell_n}{\X_n}}} \\\\
        \text{for every $1 \leq i \leq n$: } \cinfz{\D}{\G{z}_2, \x_i : \X_i}{\P_i}{\Z}
      }{
        \cinfz{\D}{\G{z}_1 + \G{z}_2}{
          \Variant{\W}{
            \VariantCase{\ell_1}{\x_1}{\P_1};
            \cdots;
            \VariantCase{\ell_n}{\x_n}{\P_n}
          }
        }{
          \Z
        }
      }
      \inferlabel{case-z}[Case$^\mathbb{z}$]
      \\[12pt]
      \inferrule[Loop$^\mathbb{z}$]{
        \vinfz{\D}{\G{z}}{\W}{\X} \\
        \cinfz{\D}{\x \of \X}{\P}{\F\VariantTypeZ{\VariantConstructor{\text{next}}{\X}\vand\VariantConstructor{\text{stop}}{\Y}}}
      }{
        \cinfz{\D}{\G{z}}{\Loop{\W}{\x}{\P}}{\F \Y}
      }
      \inferlabel{loop-z}[Loop$^\mathbb{z}$]
      \\[12pt]
      \inferrule[LetBang]{
        \vinfz{\D}{\G{z}_1}{\W}{\BangType{\X}} \\
        \cinfz{\D,\x\of\X}{\G{z}_2}{\P}{\Z}
      }{
        \cinfz{\D}{\G{z}_1 + \G{z}_2}{\LetBang{\x}{\W}{\P}}{\Z}
      }
      \inferlabel{letbang}[LetBang]
      \quad
      \inferrule[Create]{
        (\instid{i}\of\IT) \in \Inst \\
        \MethodType{\methodid{m}}{\A}{\F\B} \in \IT
      }{
        \cinfz{\D}{\G{z}}{\Create{i}{m}}{\F(\Cont{\T}{\A}{\F\B})}
      }
      \inferlabel{create}[Create]
      \\[12pt]
      \inferrule[Handle]{
        \vinfz{\D}{\G{z}_1}{\W_1}{\Cont{\T}{\A}{\F\B}} \\
        \vinfz{\D}{\G{z}_2}{\W_2}{\X} \\
        \hinf{\D}{\G{z}_3}{\H}{\HandlerType{\B}{\T}{\Z}} \\
        \A^{\star} = \X
      }{
        \cinfz{\D}{\G{z}_1 + \G{z}_2 + \G{z}_3}{\Handle{\W_1}{\W_2}{\H}}{\Z}
      }
      \inferlabel{handle}[Handle]
    \end{array}
    \)
    \bigskip \\
    \figheading{Handler typing} $\quad \boxed{\hinf{\D}{\G{z}}\H\HT}$ $(\kinf{\T}{\TContextKind}, \Inst \of \IContextKind, \D \of \VContextKindUn, \G{z} \of \VContextKind{z}, Q \of \ZHandlerKind)$
    \bigskip \\
    \(
      \begin{array}{c}
      \inferrule[Handler]{
        \cinfz{\D}{\G{z},x\of{\X}'}{\P}{\Z} \\\\
        \text{for all $(\alpha \of \e) \in \T, (\op\Arity{\Ar{n}}{\Pa{n}}) \in \e$: }\quad
        \cinfz{\D}{\G{z},\p\of\Pa{z},\k\of\Cont{\T}{\Ar{n}}{\F{\A'}}}{\Q_{\alpha,\op}}{\Z} \\
        \Pa{n}^{\star} = \Pa{z} \\
        {\A'}^{\star} = \X'
      }{
        \hinf{\D}{\G{z}}
        {\set{\returnClause{\x}{\P}} \uplus \hOpClauses{\handlerEntry{\alpha}{\op}{\p}{\k}{\Q_{\alpha,\op}} \mid (\alpha \of \e) \in \T, (\op\Arity{\Ar{n}}{\Pa{n}}) \in \e}}
        {\HandlerType{\A'}{\T}{\Z}}
      }
      \inferlabel{handler}[Handler]
      \end{array}
    \)
  \end{center}
  \caption{Type system for terms continued}
  \label{fig:term-type-system-cont}
\end{figure}

\Cref{fig:box-type-system} describes the box type system consisting of declarations and expressions.
Functionality declarations ensure that the instance type matches the included methods, and that the method bodies are restricted to the available constants and locations.
Note that the requirement of $\Dom[\!\!]{\manyone{\Mthd}} = \Dom[\!\!]{\IT}$ prevents duplicate method declarations by virtue of instance types containing no duplicate methods.
A functionality binds precisely one tag which represents the influence and leakage behaviors.
Protocol declarations are analogous, with the addition of input instances being available for method bodies which allows external method calls.
Simulator declarations ensure that the effects handled are a valid effect containing no duplicate operations, i.e.\ $\text{handled}(\many{\Hndlr}) = \text{operations}(\e')$.
A simulator can perform effects that belong to multiple tag variables $\manyone{\alpha}$ while handling effects.
The instances $\manyone{\IT}$ fed into a simulator are its so-called ``internal'' instances which act as if they were part of the simulator.
Furthermore, a simulator can be applied to any instance type which we record using the $\forall \iota$ notation.
Finally, environment declarations are a wrapper around an environment computation which has access to one instance and which must handle the remaining tags $\manyone{\alpha}$.
An environment must always return a guess about whether it was fed the real or ideal world.

Box expression typing enforces a linear variable usage for tag variables through a disjointedness requirement on tag environments for protocols and simulators.
These judgments are indexed by a finite set of well-typed declarations $\delta$ (with distinct IDs).
We write, for example, $\funid{f}\of{\FunType{\e}{\many{\A}}{\IT}} \in \delta$ to mean there exists a box declarations with ID $\funid{f}$ in $\delta$ of the given type.
Functionality expressions $\funinst{\funid{f}}{\alpha}{\many{\V}}$ instantiate a functionality declaration and introduce a tag variable $\alpha$ corresponding to the instance.
Protocol expressions $\proinst{\proid{p}}{\alpha}{\many{\V}}{\Exp_1, \ldots, \Exp_n}$ are analogous, and enforce that each input instance $\IT_{\text{in},i}$ is the source of a disjoint portion $\T_i$ of the final tag context.
Simulator expressions $\siminst{\simid{s}}{\manyone{\alpha}}{\many{\V}}{\Exp_1, \ldots, \Exp_n}{\alpha'}{\Exp'}$ are the most involved.
Instantiating a simulator declaration binds the tag variable $\alpha'$ on the box expression $\Exp'$, which allows the simulator to handle the effectful operations of $\Exp'$.
The instantiation also introduces multiple new tag variables $\manyone{\alpha}$ which allow the simulator to perform effects from each of them.
The box expressions $\Exp_i$ are the internal instances of the simulator and act as if they were part of the simulator.
Thus, their tag contexts $\T_i$ remain active.
Finally, a program $\envid{z}(\manyone{\alpha}.\Exp)$ uses an environment to close over a box expression while binding all remaining tag variables.
The binding allows the body of the environment to handle the effects produced by the closed over box expression.

\begin{figure}[htbp]
  \begin{center}
    \figheading{Box declaration typing} $\quad \boxed{\dinf{\Box}{\BT}}$
    \bigskip \\
    \(
      \begin{array}{c}
      \inferrule[FunDecl]{
        \Dom[\!\!]{\manyone{\Mthd}} = \Dom[\!\!]{\IT} \\
        \many{\vinfn{\cdot}{\V}{\B}}
        \\\\
        \text{for every $(\method{\methodid{m}}{{\x}'}{\M}) \in \manyone{\Mthd}$:} \\
        \MethodType{\methodid{m}}{{\A}'}{\C} \in \IT \\
        \cinfn[\alpha\of\e][\cdot][\many{\loc{l}\of\B}]{\many{\x\of\A}, {\x}'\of{\A}'}{\M}{\C}
      }{
        \dinf
        {\func{\funid{f}}{\alpha\of\e}{\many{\x\of\A}}{\many{\assign{(\loc{l}\of\B)}{\V}}}{\manyone{\Mthd}}}
        {\FunType{\e}{\many{\A}}{\IT}}
      }
      \inferlabel{fundecl}[FunDecl]
      \\[12pt]
      \inferrule[ProDecl]{
        \Dom[\!\!]{\manyone{\Mthd}}  = \Dom[\!\!]{\IT_{\text{out}}} \\
        \many{\vinfn{\cdot}{\V}{\B}} \\\\
        \text{for every $(\method{\methodid{m}}{{\x}'}{\M}) \in \manyone{\Mthd}$:} \\
        \MethodType{\methodid{m}}{{\A}'}{\C} \in \IT_{\text{out}} \\
        \cinfn[\alpha\of\e][\manyone{\instid{i}\of\IT_{\text{in}}}][\many{\loc{l}\of\B}]{\many{\x\of\A}, {\x}'\of{\A}'}{\M}{\C}
      }{
        \dinf
        {\prot{\proid{p}}{\alpha\of\e}{\many{\x\of\A}}{\manyone{\instid{i}\of\IT_{\text{in}}}}{\many{\assign{(\loc{l}\of\B)}{\V}}}{\manyone{\Mthd}}}
        {\ProType{\e}{\many{\A}}{\manyone{\IT_{\text{in}}}}{\IT_{\text{out}}}}
      }
      \inferlabel{prodecl}[ProDecl]
      \\[12pt]
      \inferrule[SimDecl]{
        \text{handled}(\many{\Hndlr}) = \text{operations}(\e') \\
        \many{\vinfn{\cdot}{\V}{\B}} \\\\
        \text{for every $(\handler{op}{\p}{\M}) \in \many{\Hndlr}$:} \\
        (\op\Arity{{\Ar{n}}'}{{\Pa{n}}'}) \in \e' \\
        \cinfn[\manyone{\alpha\of\e}][\manyone{\instid{i}\of\IT}][\many{\loc{l}\of\B}]{\many{\x\of\A}, \p\of{\Pa{n}}'}{\M}{\F{\Ar{n}}'}
      }{
        \dinf
        {\sim{\simid{s}}{\manyone{\alpha\of\e}}{\many{\x\of\A}}{\many{\instid{i}\of\IT}}{\many{\assign{(\loc{l}\of\B)}{\V}}}{\many{\Hndlr}}}
        {\SimType{\manyone{\e}}{\many{\A}}{\many{\IT}}{\e'}}
      }
      \inferlabel{simdecl}[SimDecl]
      \\[12pt]
      \inferrule[EnvDecl]{
        \cinfz[\manyone{\alpha\of\e}][\instid{i}\of\IT]{\cdot}{\cdot}{\P}{\EnvBodyType}
      }{
        \dinf
        {\env{\envid{z}}{\instid{i}\of\IT}{\P}}
        {\EnvType{\manyone{\e}}{\IT}}
      }
      \inferlabel{envdecl}[EnvDecl]
      \end{array}
    \)
    \bigskip \\
    \figheading{Box expression typing} $\quad \boxed{\binf{\T}{\Exp}{\IT}}$ $(\kinf{\T}{\TContextKind})$
    \bigskip \\
    \(
      \begin{array}{c}
      \inferrule[FunExp]{
        \funid{f}\of{\FunType{\e}{\many{\A}}{\IT}} \in \delta \\
        \many{\vinfn{\cdot}{\V}{\A}}
      }{
        \binf{\alpha\of\e}{\funinst{\funid{f}}{\alpha}{\many{\V}}}{\IT}
      }
      \inferlabel{funexp}[FunExp]
      \quad
      \inferrule[ProExp]{
        \proid{p}\of{\ProType{\e}{\many{\A}}{\IT_{\text{in},1},\ldots,\IT_{\text{in},n}}{\IT_{\text{out}}}} \in \delta \\
        \many{\vinfn{\cdot}{\V}{\A}} \\\\
        \binf{\T_1}{\Exp_1}{\IT_{\text{in},1}} \\
        \cdots \\
        \binf{\T_n}{\Exp_n}{\IT_{\text{in},n}}
      }{
        \binf{\T_1, \ldots, \T_n, \alpha\of\e}{\proinst{\proid{p}}{\alpha}{\many{\V}}{\Exp_1, \ldots, \Exp_n}}{\IT_{\text{out}}}
      }
      \inferlabel{proexp}[ProExp]
      \\[12pt]
      \inferrule[SimExp]{
        \simid{s}\of{\SimType{\manyone{\e}}{\many{\A}}{\IT_1, \ldots, \IT_n}{\e'}} \in \delta \\
        \many{\vinfn{\cdot}{\V}{\A}} \\\\
        \binf{\T_1}{\Exp_1}{\IT_{1}} \\
        \cdots \\
        \binf{\T_n}{\Exp_n}{\IT_{n}} \\
        \binf{\T', \alpha'\of\e'}{\Exp'}{\IT'}
      }{
        \binf{\T_1, \ldots, \T_n, \T', \manyone{\alpha\of\e}}{\siminst{\simid{s}}{\manyone{\alpha}}{\many{\V}}{\Exp_1, \ldots, \Exp_n}{\alpha'}{\Exp'}}{\IT'}
      }
      \inferlabel{simexp}[SimExp]
      \end{array}
    \)
    \bigskip \\
    \figheading{Program typing} $\quad \boxed{\pinf{\Prog}}$
    \bigskip \\
    \(
      \begin{array}{c}
      \inferrule[EnvProg]{
        \envid{z}\of{\EnvType{\manyone{\e}}{\IT}} \in \delta \\
        \binf{\manyone{\alpha\of\e}}{\Exp}{\IT}
      }{
        \pinf{\envid{z}(\manyone{\alpha}.\Exp)}
      }
      \inferlabel{envprog}[EnvProg]
      \end{array}
    \)
  \end{center}
  \caption{Type system for boxes}
  \label{fig:box-type-system}
\end{figure}

\subsection{Small step semantics}\label{app:semantics}

The operational semantics is divided into two phases, the initialization phase and the runtime phase.
The initialization phase takes a program and assembles its components into runtime syntax through the initialization of state, generation of effect tags, and creation of runtime instances.
The runtime phase is an abstract machine semantics that hews close to the original UC framework's collection of interactive Turing machines by virtue of tracking which instance is actively running.

\Cref{fig:runtime-syntax} contains the runtime syntax.
We write runtime syntax as sans serif to distinguish it from static syntax, i.e.\ normal computations $\M$ become $\Mr$.
In the figure, if a label is $\textit{italics}$, the static construct is replaced with the corresponding runtime construct.
If a label is in $\textbf{bold}$, then the runtime construct is new.
The runtime syntax replaces tag variables $\alpha$ with tags $\tau$, locations $\loc{l}$ with references $\refr{r}$, and instance variables $\instid{i}$ with instance names $\iota$.
Continuations are either empty $\ContNil$ or a cons $\ContCons{\iota}{\x}{\Mr}{\kappa}$, where $\Mr$ is the computation to resume to in the context of instance $\iota$.
Runtime environment computations have an additional form $\Execr{\Mr}{\iota}{\kappa}{\Hr}$ for a currently executing $\Mr$, reflecting the small step configuration for normal computation.
Finally, runtime environment values $\Wr$ have continuations $\kappa$ as inhabitants of the continuation type.

\begin{figure}[htbp]
  \begin{center}
    \begin{newsyntax}
      &\mathrlap{\Mr, \Nr\gdefinedby\ldots}& &                                   \\
      &\gor& \operation{\tau}{\op}{\Vr}      & \synname{\textit{operation call}} \\
      &\gor& \assign{\refr{r}}{\Vr}          & \synname{\textit{assign state}}   \\
      &\gor& \lookup{\refr{r}}               & \synname{\textit{lookup state}}   \\
      &\gor& \apply{\compidr{\iota}{m}}{\Vr} & \synname{\textit{external call}}  \\
      &    &                                 &                                   \\
      &\mathrlap{\Wr\gdefinedby\ldots}& &                                  \\
      &\gor& \kappa                     & \synname{\textbf{continuations}} \\
      &    &                            &                                  \\
      &\mathrlap{\Pr, \Qr\gdefinedby\ldots}& &                                        \\
      &\gor& \Creater{\iota}{m}              & \synname{\textit{create continuation}} \\
      &\gor& \Execr{\Mr}{\iota}{\kappa}{\Hr} & \synname{\textbf{execute}}             \\
      &    &                                 &                                        \\
      &\mathrlap{\Hr\gdefinedby\ldots}&                                    &                                     \\
      &\gor& \Hr \uplus \hOpClauses{\handlerEntry{\tau}{\op}{\p}{\k}{\Qr}} & \synname{\textit{operation clause}} \\
    \end{newsyntax}
    \begin{newsyntax}
      &\mathrlap{\kappa\gdefinedby}&           & \syncat{\textbf{continuations}}       \\
      &\gor& \ContNil                          & \synname{\textbf{empty continuation}} \\
      &\gor& \ContCons{\iota}{\x}{\Mr}{\kappa} & \synname{\textbf{cons continuation}}  \\
      &    &                                   &                                       \\
      &\mathrlap{\MM\gdefinedby}&                                            & \syncat{method context} \\
      &    & \mathrlap{\iota_{1} \of \IT_{1}, \ldots, \iota_{n} \of \IT_{n}} &                         \\
      &    &                                                                 &                         \\
      &\mathrlap{\SS\gdefinedby}&                                                                                                       & \syncat{tag context} \\
      &    & \mathrlap{\langle\tau_{1} \of \e_{1}, \bullet / \circ \rangle, \ldots \langle\tau_{n} \of \e_{n}, \bullet / \circ \rangle} &                      \\
      &    &                                                                                                                            &                      \\
      &\mathrlap{\RR\gdefinedby}&                                                                                                  & \syncat{reference context} \\
      &    & \mathrlap{\iota_{1} \of \set{\many{\refr{r}_{1}\of\A_{1}}}, \ldots, \iota_{n} \of \set{\many{\refr{r}_{n}\of\A_{n}}}} &
    \end{newsyntax}
  \end{center}
  \caption{Runtime syntax for terms}
  \label{fig:runtime-syntax}
\end{figure}

\Cref{fig:initialization} contains the definition of the initialization of a pair $\left\langle\manyone{\tau} \mid \manyone{\alpha}.\ \Exp\right\rangle$ into the data needed for the runtime, parameterized by a finite set of well-typed declarations $\delta$ (with distinct IDs).
Specifically, $\left\langle\manyone{\tau} \mid \manyone{\alpha}.\ \Exp\right\rangle \init \langle \iota, \rho, \mu, \sigma \rangle$ where
\begin{itemize}
  \item $\Exp$ is a well typed box expression $\binf{\manyone{\alpha\of\e}}{\Exp}{\IT}$;
  \item $\manyone{\tau}$ is a list of tags the size as $\manyone{\alpha}$ used to replace the tag variables $\manyone{\alpha}$;
  \item $\iota$ is an instance name used to refer to the instantiated expression;
  \item $\rho$ is a finite map from instance names $\iota$ to reference maps which themselves are finite maps from references $\refr{r}$ to runtime normal values $\Vr$;
  \item $\mu$ is a finite map from instance names $\iota$ to method maps which themselves are finite maps from method IDs $\methodid{m}$ to method bodies $\y .\ \Mr$; and
  \item $\sigma$ is a finite map from tags $\tau$ to either a distinguished atom $\bullet$ or to pairs of instance names $\iota$ with operation maps which themselves are finite maps from operations $\op$ to operation clauses $\p .\ \Mr$.
\end{itemize}
Note that runtime normal values $\Vr$ are the same as static normal values $\V$.
In each of the rules for $\init$, we replace tag variables $\alpha$ with tags $\tau$, locations $\loc{l}$ with references $\refr{r}$, and instance variables $\instid{i}$ with instance names $\iota$.
After theses substitutions we land in the runtime syntactic categories.
Important for every rule is that $\manyone{\tau}$ is the same length as $\manyone{\alpha}$.
This allows us to disjointly distribute the tags to subexpressions via the linear typing regime of box expressions.
Finally, in each case we track which tags are to be handled by the environment with $\bullet$.

$\inferref{funinst}$ is the base case.
A fresh instance name $\iota$ is used, and this maps to the initialized references $\vec{\refr{r}}$ and initialized method bodies $\vec{\methodid{m}}$ of $\funid{f}$.
The tag $\tau$ used is marked as being for the environment with $\bullet$.
$\inferref{proinst}$ is similar, but with the addition of also initializing the expressions which it calls which must have all their tag variables $\alpha$ substituted for tags.
The resulting references and methods are then combined.
$\inferref{siminst}$ is the most involved rule.
As before, the component box expressions $\Exp_i$ are initialized along with fresh references.
The box expression $\Exp'$ which the simulator handles now receives a fresh label $\tau'$ for $\alpha'$, allowing $\Exp'$ to be initialized.
The operation clauses are also initialized into a map $\vec{\op}$.
All of the data obtained through initialization is combined, and importantly the data of $\tau'$ in is updated form $\bullet$ to the instance name $\iota$ of the simulator (used for state) and the operation map.

Program initialization is similar, producing $\langle \Pr, \rho, \mu, \sigma \rangle$ where $\Pr$ is the initialized body of the environment.
$\inferref{envinst}$ closes over its bound expression through generating all remaining labels.
These labels point to a distinguished atom $\bullet$ to record that the effects performed with these tags are handled by the environment.

\begin{figure}[htbp]
  \begin{center}
    \figheading{Box expression initialization} $\quad \boxed{\left\langle\manyone{\tau} \mid \manyone{\alpha}.\ \Exp\right\rangle \init \langle\iota, \rho, \mu, \sigma \rangle}$ $(\kinf{\manyone{\alpha\of\E}}{\TContextKind}, \binf{\manyone{\alpha\of\E}}{\Exp}{\IT}, \text{length}(\manyone{\tau}) = \text{length}(\manyone{\alpha}))$
    \bigskip \\
    \(
      \begin{array}{c}
      \inferrule[FunInst]{
        \left(\func{\funid{f}}{\alpha\of\e}{\many{\x\of\A}}{\many{\assign{(\loc{l}\of\B)}{\V_{\loc{l}}}}}{\manyone{\method{\methodid{m}}{\y_{\methodid{m}}}{\M_{\methodid{m}}}}}\of\FunType{\e}{\many{\A}}{\IT}\right) \in \delta \\
        \iota \text{ fresh} \\
        \many{\refr{r}_{\loc{l}}} \text{ fresh} \\\\
        \rule{0pt}{11pt}
        \vec{\refr{r}} \coloneqq \set*{\many{\refr{r}_{\loc{l}} \mapsto \V_{\loc{l}}}}_{\many{\loc{l}}} \\
        \vec{\methodid{m}} \coloneqq \set*{\methodid{m} \mapsto {y_{\methodid{m}}}.\ {\substitute{\M_{\methodid{m}}}{\for{\tau}{\alpha}, \many{\for{\V_{\x}}{\x}}, \many{\for{\refr{r}_{\loc{l}}}{\loc{l}}}}}}_{\manyone{\methodid{m}}}
      }{
        \left\langle\tau \mid \alpha.\ \funinst{\funid{f}}{\alpha}{\many{\V_{\x}}}\right\rangle
        \init
        \left\langle
        \iota,
        \set*{\iota \mapsto \vec{\refr{r}}},
        \set*{\iota \mapsto \vec{\methodid{m}}},
        \set*{\tau \mapsto \bullet}
        \right\rangle
      }
      \inferlabel{funinst}[FunInst]
      \\[18pt]
      \inferrule[ProInst]{
        \left(\prot{\proid{p}}{\alpha\of\e}{\many{\x\of\A}}{\manyone{\instid{i}\of\IT_{\text{in}}}}{\many{\assign{(\loc{l}\of\B)}{\V_{\loc{l}}}}}{\manyone{\method{\methodid{m}}{\y_{\methodid{m}}}{\M_{\methodid{m}}}}}\of\ProType{\e}{\many{\A}}{\manyone{\IT_{\text{in}}}}{\IT_{\text{out}}}\right)\in \delta \\\\
        \rule{0pt}{11pt}
        \manyone{\instid{i}} = \instid{i}_{1}, \ldots, \instid{i}_{n} \\\\
        \rule{0pt}{11pt}
        \left\langle\manyone{\tau_{\instid{i}_{1}}}\mid\manyone{\alpha_{\instid{i}_{1}}}.\ \Exp_{\instid{i}_{1}}\right\rangle \init \langle \iota_{\instid{i}_{1}}, \rho_{\instid{i}_{1}}, \mu_{\instid{i}_{1}}, \sigma_{\instid{i}_{1}} \rangle \\
        \cdots \\
        \left\langle\manyone{\tau_{\instid{i}_{n}}}\mid\manyone{\alpha_{\instid{i}_{n}}}.\ \Exp_{\instid{i}_{n}}\right\rangle \init \langle \iota_{\instid{i}_{n}}, \rho_{\instid{i}_{n}}, \mu_{\instid{i}_{n}}, \sigma_{\instid{i}_{n}} \rangle \\\\
        \rule{0pt}{15pt}
        \iota \text{ fresh}\\
        \many{\refr{r}_{\loc{l}}} \text{ fresh}\\
        \vec{\refr{r}} \coloneqq \set*{\many{\refr{r}_{\loc{l}} \mapsto \V_{\loc{l}}}}_{\many{\loc{l}}} \\
        \vec{\methodid{m}} \coloneqq \set*{\methodid{m} \mapsto {y_{\methodid{m}}}.\ {\substitute{\M_{\methodid{m}}}{\for{\tau}{\alpha}, \many{\for{\V_{\x}}{\x}}, \many{\for{\refr{r}_{\loc{l}}}{\loc{l}}}, \manyone{\for{\iota_{\instid{i}}}{\instid{i}}}}}}_{\manyone{\methodid{m}}}
      }{
        \left\langle \manyone{\tau_1}, \ldots, \manyone{\tau_n}, \tau \mid \manyone{\alpha_1}, \ldots, \manyone{\alpha_n}, \alpha.\ \proinst{\proid{p}}{\alpha}{\many{\V_{\x}}}{\Exp_{\instid{i}_1}, \ldots, \Exp_{\instid{i}_n}} \right\rangle
        \init \\\\
        \rule{0pt}{16pt}
        \left\langle
        \iota,
        \set*{%
          \iota \mapsto \vec{\refr{r}}
        } \cup
        \left(\medcup_{\manyone{\instid{i}}} \rho_{\instid{i}}\right),
        \set*{%
          \iota \mapsto \vec{\methodid{m}}
        } \cup
        \left(\medcup_{\manyone{\instid{i}}} \mu_{\instid{i}}\right),
        \set*{%
          \tau \mapsto \bullet
        } \cup
        \left(\medcup_{\manyone{\instid{i}}} \sigma_{\instid{i}}\right)
        \right\rangle
      }
      \inferlabel{proinst}[ProInst]
      \\[18pt]
      \inferrule[SimInst]{
        \left(\sim{\simid{s}}{\manyone{\alpha\of\e}}{\many{\x\of\A}}{\many{\instid{i}\of\IT}}{\many{\assign{(\loc{l}\of\B)}{\V}}}{\many{\handler{op}{\p_{\op}}{\M_{\op}}}}\of\SimType{\manyone{\e}}{\many{\A}}{\many{\IT}}{\e'}\right) \in \delta \\\\
        \tau' \text{ fresh} \\
        \left\langle \many{\tau''}, \tau' \mid \many{\alpha''}, \alpha'.\ \Exp'\right\rangle \init \langle \iota', \rho', \mu', \sigma' \rangle \\
        \many{\instid{i}} = \instid{i}_{1}, \ldots, \instid{i}_{n} \\\\
        \rule{0pt}{11pt}
        \left\langle\manyone{\tau_{\instid{i}_{1}}}\mid\manyone{\alpha_{\instid{i}_{1}}}.\ \Exp_{\instid{i}_{1}}\right\rangle \init \langle \iota_{\instid{i}_{1}}, \rho_{\instid{i}_{1}}, \mu_{\instid{i}_{1}}, \sigma_{\instid{i}_{1}} \rangle\\
        \cdots\\
        \left\langle\manyone{\tau_{\instid{i}_{n}}}\mid\manyone{\alpha_{\instid{i}_{n}}}.\ \Exp_{\instid{i}_{n}}\right\rangle \init \langle \iota_{\instid{i}_{n}}, \rho_{\instid{i}_{n}}, \mu_{\instid{i}_{n}}, \sigma_{\instid{i}_{n}} \rangle \\\\
        \rule{0pt}{15pt}
        \iota \text{ fresh} \\
        \many{\refr{r}_{\loc{l}}} \text{ fresh} \\
        \vec{\refr{r}} \coloneqq \set*{\many{\refr{r}_{\loc{l}} \mapsto \V_{\loc{l}}}}_{\many{\loc{l}}} \\
        \vec{\op} \coloneqq \set*{\op \mapsto \p_{\op}.\ {\substitute{\M_{\op}}{\manyone{\for{\tau}{\alpha}}, \many{\for{\V_{\x}}{\x}}, \many{\for{\refr{r}_{\loc{l}}}{\loc{l}}}, \many{\for{\iota_{\instid{i}}}{\instid{i}}}}}}_{\many{\op}}
      }{
        \left\langle\manyone{\tau_{1}}, \ldots, \manyone{\tau_{n}}, \many{\tau''}, \manyone{\tau} \mid \manyone{\alpha_{1}}, \ldots, \manyone{\alpha_{n}}, \many{\alpha''}, \manyone{\alpha}.\ \siminst{\simid{s}}{\manyone{\alpha}}{\many{\V_{\x}}}{\many{\Exp_{\instid{i}}}}{\alpha'}{\Exp'}\right\rangle
        \init \\\\
        \rule{0pt}{16pt}
        \left\langle
        \iota',
        \set*{%
          \iota \mapsto \vec{\refr{r}}
        } \cup
        \rho' \cup \left(\medcup_{\many{\instid{i}}} \rho_{\instid{i}}\right),
        \mu' \cup \left(\medcup_{\many{\instid{i}}} \mu_{\instid{i}}\right),
        \set*{%
          \manyone{\tau \mapsto \bullet}
        } \cup
        \sigma'[\tau' \mapsto \langle\iota, \vec{\op} \rangle] \cup
        \left(\medcup_{\many{\instid{i}}} \sigma_{\instid{i}}\right)
        \right\rangle
      }
      \inferlabel{siminst}[SimInst]
      \end{array}
    \)
    \bigskip \\
    \figheading{Program initialization} $\quad \boxed{\Prog \init \langle\Pr, \rho, \mu, \sigma \rangle}$ $(\kinf{\T}{\TContextKind}, \binf{\T}{\Exp}{\IT})$
    \bigskip \\
    \(
      \begin{array}{c}
      \inferrule[EnvInst]{
        \left(\env{\envid{z}}{\instid{i}\of\IT}{\P}\of\EnvType{\manyone{\e}}{\IT}\right) \in \delta \\
        \manyone{\tau} \text{ fresh} \\
        \langle \manyone{\tau} \mid \manyone{\alpha}.\ \Exp \rangle \init \langle \iota, \rho, \mu, \sigma \rangle \\
      }{
        \envid{z}(\manyone{\alpha}.\Exp)
        \init
        \left\langle
          \substitute{\P}{\manyone{\for{\tau}{\alpha}},\for{\iota}{\instid{i}}},
          \rho,
          \mu,
          \sigma
        \right\rangle
      }
      \inferlabel{envinst}[EnvInst]
      \end{array}
    \)
  \end{center}
  \caption{Initialization}
  \label{fig:initialization}
\end{figure}

\Cref{fig:operational,fig:operational-cont} gives the abstract machine operational semantics based a program initialization.
The semantics is structured in terms of contexts, basic beta reductions, and small step reductions.
Both normal $\CN$ and environment $\CZ$ contexts are one-hole contexts, and due to the simple nature of our language contain only the base case and let-binding.
Beta reductions $\breducesto^{\mathbb{n}}$ for normal computations and $\breducesto^{\mathbb{z}}$ for environment computations are standard.
We presuppose that for every built-in function $\fun$ and closed normal value $\Vr$ we have an assignment to closed normal value $\llcorner \apply{\fun}{\Vr} \lrcorner$.
We furthermore assume that when $\fun \colon \A \to \B$ and $\vinfnr{\cdot}{\Vr}{\A}$, we have $\vinfnr{\cdot}{\llcorner \apply{\fun}{\Vr} \lrcorner}{\B}$.

The small step semantics $\reduceston$ for normal computations is parameterized by a fixed method map $\mu$ and tag map $\sigma$.
It relates configurations $\confign{\Mr}{\iota}{\kappa}{\rho}$ of a runtime normal computation $\Mr$, an active instance name $\iota$ which $\Mr$ is derived from, a continuation $\kappa$, and a store $\rho$.
\inferref{cong-conf-n} gives the context closure of beta reductions.
\inferref{set-conf} and \inferref{get-conf} use the active instance $\iota$ to perform state operations with $\rho$.
\inferref{call-conf} uses the method map $\mu$ to look up the definition of a method $\methodid{m}$ from instance $\iota'$.
The currently evaluating computation is then replaced, updating the active instance to $\iota'$ and creating a continuation fragment recording the paused context and previously active instance $\iota$.
\inferref{return-conf-n} is the dual to this rule, whereby the value of a completed computation is used to pop the top continuation fragment to resume it, and swapping to a new active instance $\iota'$.
\inferref{eff-conf-n} is one of two rules which governs effects.
When an effect $\operation{\tau}{\op}{\Vr}$ is encountered, the tag $\tau$ may point to data $\langle \iota, \vec{\op} \rangle$ derived from a simulator or the atom $\bullet$.
\inferref{eff-conf-n} covers the former case wherein the handle clause of the simulator is evaluated next.
\inferref{return-conf-n} is also the dual of \inferref{eff-conf-n}, reinstalling the recorded data.

The small step semantics $\reducestoz$ for environment computations is also parameterized by $\mu$ and $\sigma$.
It relates configurations $\configz{\Pr}{\rho}$ of a runtime environment computation and a store $\rho$.
The store $\rho$ is not changed by the evaluation of an environment computation directly, it is only changed through the execution of normal computations.
\inferref{cong-conf-z} gives the context closure of beta reductions.
\inferref{create-conf} uses the method map $\mu$ to create an initial continuation from the method definition.
\inferref{start-conf} kicks off the execution of a continuation by feeding it a value, while \inferref{step-conf} allows for the executing continuation to step via $\reduceston$.
\inferref{eff-conf-z} and \inferref{return-conf-z} govern effect handling for environment computations.
These rules us utility functions $(\cdot)_{\star}$ and $(\cdot)^{\star}$ which embed environment values into normal values and vice versa respectively.
The type system ensures that these maps are essentially the identity maps; we include them purely for hygiene.
We will show that there are two stuck cases of $\reduceston$.
\inferref{return-conf-z} covers the first case, where the normal computation finishes computing with a value $\Vr$.
This value $\Vr$ is then substituted into the return clause $\handlerRet{\Hr}$.
\inferref{eff-conf-z} covers the second case, where the normal computation performs an effect $\operation{\tau}{\op}{\Vr}$ which is handled by the environment, determined by the fact that $\sigma[\tau] = \bullet$.
This value $\Vr$ is then substituted into the operation clause $\handlerOp{\Hr}{\op}$ along with the captured continuation, a combination of the active context and the continuation.

\begin{figure}[htbp]
  \begin{center}
    \figheading{Beta reduction} $\quad \boxed{{\Mr}\breducesto^{\mathbb{n}}{\Mr'}} \quad \boxed{{\Pr}\breducesto^{\mathbb{z}}{\Pr'}}$
    \medskip \\
      \begin{reductions}
        (\betalet^{\mathbb{n}}) &
        \Let\x{\return \Vr}\Mr
          &\breducesto^{\mathbb{n}}&
          \substitute\Mr{\for\Vr\x}
        \\
        (\betabuiltin^{\mathbb{n}}) &
        \apply{\fun}{\Vr}
          &\breducesto^{\mathbb{n}}&
          \return{\llcorner \apply{\fun}{\Vr} \lrcorner}
        \\
        (\betaprod^{\mathbb{n}}) &
        \Split{\vpair{\Vr_1}{\Vr_2}}{\x_1}{\x_2}{\Mr}
          &\breducesto^{\mathbb{n}}&
          \substitute\Mr{\for{\Vr_1}{\x_1}, \for{\Vr_2}{\x_2}}
        \\
        (\betasum^{\mathbb{n}}) &
        \Variant{\inj{\ell}{\Vr}}{\ldots\VariantCase{\ell}{\x}{\Mr}\ldots}
          &\breducesto^{\mathbb{n}}&
          \substitute{\Mr}{\for\Vr\x}
        \\
        (\betaloop^{\mathbb{n}}) &
        \Loop{\Vr}{\x}{\Mr}
          &\breducesto^{\mathbb{n}}&
          \Let{\y}{\substitute{\Mr}{\for\Vr\x}}
          {\\ & & &
            \Variant{\y}{
              \\ & & &
              \quad\vand\VariantCase{\text{next}}{\x'}{\Loop{\x'}{\x}{\Mr}}
              \\ & & &
              \quad\vand\VariantCase{\text{stop}}{\z}{\return{\z}
              \\ & & &}
            }
          }
      \\ & & & \text{with $\y, \x', \z$ fresh}
      \\
      (\betabang^{\mathbb{z}}) &
        \LetBang{\x}{{\bang{\Wr}}}{\Pr}
          &\breducesto^{\mathbb{z}}&
          \substitute\Pr{\for\Wr\x}
      \\
      \mathrlap{(\betalet^{\mathbb{z}}), (\betabuiltin^{\mathbb{z}}), (\betaprod^{\mathbb{z}}), (\betasum^{\mathbb{z}}), (\betaloop^{\mathbb{z}}) \text { analogous}}
    \end{reductions}
  \end{center}
  \caption{Operational semantics}
  \label{fig:operational}
\end{figure}

\begin{figure}[htbp]
  \begin{center}
    \begin{tabular}{l}
      \figheading{Contexts} \\
      \begin{newsyntax}
        \CN &\gdefinedby{} & \hole \gor \CN[\Let{\x}{\hole}{\Nr}] & \syncat{normal contexts} \\
        \CZ &\gdefinedby{} & \hole \gor \CZ[\Let{\x}{\hole}{\Qr}] & \syncat{environment contexts}
      \end{newsyntax}
      \\\\
      \figheading{Reduction} $\quad \boxed{\confign{\Mr}{\iota}{\kappa}{\rho} \reduceston \confign{\Mr'}{\iota'}{\kappa'}{\rho'}} \quad \boxed{ \configz{\Pr}{\rho} \reducestoz \configz{\Pr'}{\rho'}}$
        \medskip \\
      \(
        \begin{array}{c}
        \inferrule[Cong-Conf$^\mathbb{n}$]{
            \Mr \breducesto^{\mathbb{n}} \Mr'
          }{
            \confign{\CN[\Mr]}{\iota}{\kappa}{\rho}
            \reduceston
            \confign{\CN[\Mr']}{\iota}{\kappa}{\rho}
          }
        \inferlabel{cong-conf-n}[Cong-Conf$^\mathbb{n}$]
        \\[12pt]
        \inferrule[Set-Conf]
          {
            \iota \in \Dom[\!\!]{\rho} \\
            \refr{r} \in \Dom[\!\!]{\rho[\iota]}
          }{
            \confign{\CN[\assign{\refr{r}}{\Vr}]}{\iota}{\kappa}{\rho}
            \reduceston
            \confign{\CN[\return{\vunit}]}{\iota}{\kappa}{\rho[\iota][\refr{r} \mapsto \Vr]}
          }
        \inferlabel{set-conf}[Set-Conf]
        \\[12pt]
        \inferrule[Get-Conf]
          {
            \iota \in \Dom[\!\!]{\rho} \\
            \refr{r} \in \Dom[\!\!]{\rho[\iota]} \\
            \rho[\iota][\refr{r}] = \Vr
          }{
            \confign{\CN[\lookup{\refr{r}}]}{\iota}{\kappa}{\rho}
            \reduceston
            \confign{\CN[\return{\Vr}]}{\iota}{\kappa}{\rho}
          }
        \inferlabel{get-conf}[Get-Conf]
        \\[12pt]
        \inferrule[Call-Conf]{
            \iota' \in \Dom[\!\!]{\mu} \\
            \methodid{m} \in \Dom[\!\!]{\mu[\iota']} \\
            \mu[\iota'][\methodid{m}] = {\x}.\ {\Mr}\\
            \y \text{ fresh}
          }{
            \confign{\CN[\apply{\compidr{\iota'}{m}}{\Vr}]}{\iota}{\kappa}{\rho}
            \reduceston
            \confign{\substitute{\Mr}{\for{\Vr}{\x}}}{\iota'}{\ContCons{\iota}{\y}{\CN[\return{\y}]}{\kappa}}{\rho}
          }
        \inferlabel{call-conf}[Call-Conf]
        \\[12pt]
        \inferrule[Eff-Conf$^\mathbb{n}$]{
            \tau \in \Dom[\!\!]{\sigma} \\
            \sigma[\tau] = \langle \iota', \vec{\op}\rangle \\
            \op \in \Dom[\!\!]{\vec{\op}} \\
            \vec{\op}[\op] = \p.\ \Mr \\
            \y \text{ fresh}
          }{
            \confign{\CN[\operation{\tau}{\op}{\Vr}]}{\iota}{\kappa}{\rho}
            \reduceston
            \confign{\substitute{\Mr}{\for{\Vr}{\p}}}{\iota'}{\ContCons{\iota}{\y}{\CN[\return{\y}]}{\kappa}}{\rho}
          }
        \inferlabel{eff-conf-n}[Eff-Conf$^\mathbb{n}$]
        \\[12pt]
        \inferrule[Return-Conf$^\mathbb{n}$]
          {~}
          {
            \confign{\return{\Vr}}{\iota}{\ContCons{\iota'}{\x}{\Mr}{\kappa}}{\rho}
            \reduceston
            \confign{\substitute{\Mr}{\for{\Vr}{\x}}}{\iota'}{\kappa}{\rho}
          }
        \inferlabel{return-conf-n}[Return-Conf$^\mathbb{n}$]
        \\[12pt]
        \inferrule[Cong-Conf$^\mathbb{z}$]{
            \Pr \breducesto^{\mathbb{z}} \Pr'
          }{
            \configz{\CZ[\Pr]}{\rho}
            \reducestoz
            \configz{\CZ[\Pr']}{\rho}
          }
        \inferlabel{cong-conf-z}[Cong-Conf$^\mathbb{z}$]
        \\[12pt]
        \inferrule[Create-Conf]{
          \iota \in \Dom[\!\!]{\mu} \\
          \methodid{m} \in \Dom[\!\!]{\mu[\iota]} \\
          \mu[\iota][\methodid{m}] = {\x}.\ {\Mr}
        }{
          \configz{\CZ[\Creater{\iota}{\methodid{m}}]}{\rho}
          \reducestoz
          \configz{\CZ[\return{\ContCons{\iota}{\x}{\Mr}{\ContNil}}]}{\rho}
        }
        \inferlabel{create-conf}[Create-Conf]
        \\[12pt]
        \inferrule[Start-Conf]{
          ~
        }{
          \configz{\CZ[\Handle{\ContCons{\iota}{\x}{\Mr}{\kappa}}{\Wr}{\Hr}]}{\rho}
          \reducestoz
          \configz{\CZ[\Execr{\substitute{\Mr}{\for{\Wr_{\star}}{\x}}}{\iota}{\kappa}{\Hr}]}{\rho}
        }
        \inferlabel{start-conf}[Start-Conf]
        \\[12pt]
        \inferrule[Step-Conf]{
          \confign{\Mr}{\iota}{\kappa}{\rho}
          \reduceston
          \confign{\Mr'}{\iota'}{\kappa'}{\rho'}
        }{
          \configz{\CZ[\Execr{\Mr}{\iota}{\kappa}{\Hr}]}{\rho}
          \reducestoz
          \configz{\CZ[\Execr{\Mr'}{\iota'}{\kappa'}{\Hr}]}{\rho'}
        }
        \inferlabel{step-conf}[Step-Conf]
        \\[12pt]
        \inferrule[Return-Conf$^\mathbb{z}$]{
          \handlerRet{\Hr} = \y.\ \Pr
        }{
          \configz{\CZ[\Execr{\return{\Vr}}{\iota}{\ContNil}{\Hr}]}{\rho}
          \reducestoz
          \configz{\CZ[\substitute{\Pr}{\for{\Vr^{\star}}{\y}}]}{\rho}
        }
        \inferlabel{return-conf-z}[Return-Conf$^\mathbb{z}$]
        \\[12pt]
        \inferrule[Eff-Conf$^\mathbb{z}$]{
          \tau \in \Dom[\!\!]{\sigma} \\
          \sigma[\tau] = \bullet \\
          \tau.\op \in \Dom[\!\!]{\Hr} \\
          \handlerOp{\Hr}{\tau.\op} = \p,\k.\ \Pr \\
          \z \text{ fresh}
        }{
          \configz{\CZ[\Execr{\CN[\operation{\tau}{\op}{\Vr}]}{\iota}{\kappa}{\Hr}]}{\rho}
          \reducestoz
          \configz{\CZ[\substitute{\Pr}{\for{\Vr^{\star}}{\p},\for{(\ContCons{\iota}{\z}{\CN[\return{\z}]}{\kappa})}{\k}}]}{\rho}
        }
        \inferlabel{eff-conf-z}[Eff-Conf$^\mathbb{z}$]
        \end{array}
      \)
    \end{tabular}
  \end{center}
  \caption{Operational semantics continued}
  \label{fig:operational-cont}
\end{figure}

\subsection{Type safety}\label{app:type-safety}

\Cref{fig:runtime-term-type-system,fig:runtime-term-type-system-cont,fig:runtime-contexts,fig:runtime-data-type-system} give the typing system for the runtime syntax and data respectively.
The notation $\bullet/\circ$ denotes either symbol.
The purpose of the type system is to ensure that $\mu$, $\rho$, and $\sigma$ are structured correctly through $\MM$, $\RR$, and $\SS$ respectively.
Note that continuations $\kappa$ are closed, and so substitution does not act upon them.
We make two changes to the type and kinding system.
First, all instances of tag contexts $\T$ are replaced with $\bullet$, i.e.\ $\ComputationKind{\T}{z}$, $\Cont{\T}{\A}{\C}$, and $\HandlerType{\A}{\T}{\Z}$ become $\ComputationKind{\bullet}{z}$, $\Cont{\bullet}{\A}{\C}$, and $\HandlerType{\A}{\bullet}{\Z}$ respectively.
Second, $\Cont{\bullet}{\A}{\C}$ is split into two types, namely $\Contr{\emptyset}{\A}{\C}$ and $\Contr{+}{\A}{\C}$ for the identity continuation $\ContNil$ and non-identity continuations respectively.
Only non-identity continuations $\Contr{+}{\A}{\C}$ can occur as runtime environment values, as witnessed by \inferref{cont-run}.

Note that continuation typing is still unique.
Only one of \inferref{conscont-empty} and \inferref{conscont-nonempty} apply to a continuation of the form $\ContCons{\iota}{\x}{\Mr}{\kappa}$, the former if $\kappa = \ContNil$ and the latter otherwise.
The same holds for \inferref{exec-empty-run} and \inferref{exec-nonempty-run}.

\begin{figure}[htbp]
  \begin{center}
    \figheading{Normal value typing} $\quad\boxed{\vinfnr{\G{n}}{\Vr}{\A}}$ $(\kinf{\G{n}}{\VContextKind{n}},\A\of\ValueKind{n})$
    \bigskip \\
    \(
        \begin{array}{c}
          \inferrule[Var-Run$^\mathbb{n}$]{(\x\of{\A}) \in \G{n}}{\vinfnr{\G{n}}{\x}{\A}}
          \inferlabel{var-run-n}[Var-Run$^\mathbb{n}$]
          \quad
          \inferrule[Unit-Run$^\mathbb{n}$]{~}{\vinfnr{\G{n}}{\vunit}{\vUnitTypeN}}
          \inferlabel{unit-run-n}[Unit-Run$^\mathbb{n}$]
          \quad
          \inferrule[Pair-Run$^\mathbb{n}$]{
            \vinfnr{\G{n}}{\Vr_1}{\A_1} \\
            \vinfnr{\G{n}}{\Vr_2}{\A_2}
          }{
            \vinfnr{\G{n}}{\vpair{\Vr_1}{\Vr_2}}{\vProdTypeN{\A_1}{\A_2}}
          }
          \inferlabel{pair-run-n}[Pair-Run$^\mathbb{n}$]
          \\[12pt]
          \inferrule[Inj-Run$^\mathbb{n}$]{
            \vinfnr{\G{n}}\Vr{\A_i}
          }{
            \vinfnr{\G{n}}{\inj[\VariantTypeN{\ell_i, \A_i}_{i \in I}]{\ell_i}\Vr}{
              \VariantTypeN{\VariantConstructor{\ell_1}{\A_1}
              \vand\ldots
              \vand\VariantConstructor{\ell_n}{\A_n}}
            }
          }
          \inferlabel{inj-run-n}[Inj-Run$^\mathbb{n}$]
        \end{array}
    \)
    \bigskip \\
    \figheading{Environment value typing} $\quad\boxed{\vinfzr{\D}{\G{z}}{\Wr}{\X}}$ $(\kinf{\D}{\VContextKindUn}, \G{z}\of\VContextKind{z}, \X\of\ValueKind{z})$
    \bigskip \\
    \(
        \begin{array}{c}
          \inferrule[RVar-Run$^\mathbb{z}$]{(\x\of{\X}) \in \G{z}}{\vinfzr{\D}{\G{z}}{\x}{\X}}
          \inferlabel{rvar-run-z}[RVar-Run$^\mathbb{z}$]
          \quad
          \inferrule[UVar-Run$^\mathbb{z}$]{(\x\of{\X}) \in \D}{\vinfzr{\D}{\G{z}}{\x}{\X}}
          \inferlabel{uvar-run-z}[UVar-Run$^\mathbb{z}$]
          \quad
          \inferrule[Unit-Run$^\mathbb{z}$]{~}{\vinfzr{\D}{\G{z}}{\vunit}{\vUnitTypeZ}}
          \inferlabel{unit-run-z}[Unit-Run$^\mathbb{z}$]
          \\[12pt]
          \inferrule[Bang-Run]{
            \vinfzr{\D}{\G{z}_1}{\Wr}{\X} \\
            \bang{\G{z}_1}
          }{
            \vinfzr{\D}{\G{z}_1 + \G{z}_2}{\bang{\Wr}}{\BangType{\X}}
          }
          \inferlabel{bang-run}[Bang-Run]
          \quad
          \inferrule[Pair-Run$^\mathbb{z}$]{
            \vinfzr{\D}{\G{z}_1}{\Wr_1}{\X_1} \\\\
            \vinfzr{\D}{\G{z}_2}{\Wr_2}{\X_2}
          }{
            \vinfzr{\D}{\G{z}_1 + \G{z}_2}{\vpair{\Wr_1}{\Wr_2}}{\vProdTypeZ{\X_1}{\X_2}}
          }
          \inferlabel{pair-run-z}[Pair-Run$^\mathbb{z}$]
          \\[12pt]
          \inferrule[Inj-Run$^\mathbb{z}$]{
            \vinfzr{\D}{\G{z}}\Wr{\X_i}
          }{
            \vinfzr{\D}{\G{z}}{\inj[\VariantTypeZ{\ell_i, \X_i}_{i \in I}]{\ell_i}\Wr}{
              \VariantTypeZ{\VariantConstructor{\ell_1}{\X_1}
              \vand\ldots
              \vand\VariantConstructor{\ell_n}{\X_n}}
            }
          }
          \inferlabel{inj-run-z}[Inj-Run$^\mathbb{z}$]
          \quad
          \inferrule[Cont-Run]{
            \kontinfr{\kappa}{\Contr{+}{\A}{\F\B}}
          }{
            \vinfzr{\D}{\G{z}}{\kappa}{\Contr{+}{\A}{\F\B}}
          }
          \inferlabel{cont-run}[Cont-Run]
        \end{array}
    \)
    \bigskip \\
    \figheading{Normal computation typing} $\quad \boxed{\cinfnr{\G{n}}{\Mr}{\C}}$ $(\iota \in \Dom[\!\!]{\RR}, \kinf{\G{n}}{\VContextKind{n}}, \C \of \ComputationKind{\bullet}{n})$
    \bigskip \\
    \(
    \begin{array}{c}
      \inferrule[Return-Run$^\mathbb{n}$]{
        \vinfnr{\G{n}}{\Vr}{\A}
      }{
        \cinfnr{\G{n}}{\return\Vr}{\F\A}
      }
      \inferlabel{return-run-n}[Return-Run$^\mathbb{n}$]
      \quad
      \inferrule[Let-Run$^\mathbb{n}$]{
        \cinfnr{\G{n}}{\Mr}{\F\A} \\
        \cinfnr{\G{n},\x\of\A}{\Nr}{\C}
      }{
        \cinfnr{\G{n}}{\Let{\x}{\Mr}{\Nr}}{\C}
      }
      \inferlabel{let-run-n}[Let-Run$^\mathbb{n}$]
      \\[12pt]
      \inferrule[App-Run$^\mathbb{n}$]{
        \vinfnr{\G{n}}{\Vr}{\A} \\
        \fun \colon \A \to \B
      }{
        \cinfnr{\G{n}}{\apply{\fun}{\Vr}}{\F\B}
      }
      \inferlabel{app-run-n}[App-Run$^\mathbb{n}$]
      \quad
      \inferrule[Split-Run$^\mathbb{n}$]{
        \vinfnr{\G{n}}{\Vr}{\vProdTypeN{\A_1}{\A_2}} \\
        \cinfnr{\G{n},\x_1\of\A_1,\x_2\of\A_2}{\Mr}{\C}
      }{
        \cinfnr{\G{n}}{\Split{\Vr}{\x_1}{\x_2}{\Mr}}{\C}
      }
      \inferlabel{split-run-n}[Split-Run$^\mathbb{n}$]
      \\[12pt]
      \inferrule[Case-Run$^\mathbb{n}$]{
        \vinfnr{\G{n}}\Vr{}{\VariantTypeN{\VariantConstructor{\ell_1}{\A_1}\vand\cdots\vand\VariantConstructor{\ell_n}{\A_n}}} \\\\
        \text{for every $1 \leq i \leq n$: } \cinfnr{\G{n}, \x_i : \A_i}{\Mr_i}{\C}
      }{
        \cinfnr{\G{n}}{
          \Variant{\Vr}{
            \VariantCase{\ell_1}{\x_1}{\Mr_1};
            \cdots;
            \VariantCase{\ell_n}{\x_n}{\Mr_n}
          }
        }{
          \C
        }
      }
      \inferlabel{case-run-n}[Case-Run$^\mathbb{n}$]
      \\[12pt]
      \inferrule[Loop-Run$^\mathbb{n}$]{
        \vinfnr{\G{n}}{\Vr}{\A} \\
        \cinfnr{\G{n}, \x \of \A}{\Mr}{\F\VariantTypeN{\VariantConstructor{\text{next}}{\A}\vand\VariantConstructor{\text{stop}}{\B}}}
      }{
        \cinfnr{\G{n}}{\Loop{\Vr}{\x}{\Mr}}{\F \B}
      }
      \inferlabel{loop-run-n}[Loop-Run$^\mathbb{n}$]
      \\[12pt]
      \inferrule[Operation-Run]{
        (\tau\of\e) \in \Dom[\!\!]{\SS} \\
        (\op\Arity{\Ar{n}}{\Pa{n}}) \in \e \\
        \vinfnr{\G{n}}{\Vr}{\Pa{n}}
      }{
        \cinfnr{\G{n}}{\operation\tau\op{\Vr}}{\F\Ar{n}}
      }
      \inferlabel{operation-run}[Operation-Run]
      \quad
      \inferrule[Set-Run]{
        (\refr{r}\of{\A}) \in \RR[\iota] \\
        \vinfnr{\G{n}}{\Vr}{\A}
      }{
        \cinfnr{\G{n}}{\assign{\refr{r}}{\Vr}}{\F\vUnitTypeN}
      }
      \inferlabel{set-run}[Set-Run]
      \\[12pt]
      \inferrule[Get-Run]{
        (\refr{r}\of{\A}) \in \RR[\iota]
      }{
        \cinfnr{\G{n}}{\;\lookup{\refr{r}}}{\F\A}
      }
      \inferlabel{get-run}[Get-Run]
      \quad
      \inferrule[Call-Run]{
        (\iota'\of\IT) \in \MM \\
        \MethodType{\methodid{m}}{\A}{\F\B} \in \IT \\
        \vinfnr{\G{n}}{\Vr}{\A}
      }{
        \cinfnr{\G{n}}{\apply{\compidr{\iota'}{m}}{\Vr}}{\F\B}
      }
      \inferlabel{call-run}[Call-Run]
    \end{array}
    \)
  \end{center}
  \caption{Type system for runtime terms}
  \label{fig:runtime-term-type-system}
\end{figure}

\begin{figure}[htbp]
  \begin{center}
    \figheading{Environment computation typing} $\quad \boxed{\cinfzr{\D}{\G{z}}{\Pr}{\Z}}$ $(\kinf{\D}{\VContextKindUn}, \G{z}\of\VContextKind{z}, \Z \of \ComputationKind{\bullet}{z})$
    \bigskip \\
    \(
    \begin{array}{c}
      \inferrule[Return-Run$^\mathbb{z}$]{
        \vinfzr{\D}{\G{z}}{\Wr}{\X}
      }{
        \cinfzr{\D}{\G{z}}{\return\Wr}{\F\X}
      }
      \inferlabel{return-run-z}[Return-Run$^\mathbb{z}$]
      \quad
      \inferrule[Let-Run$^\mathbb{z}$]{
        \cinfzr{\D}{\G{z}_1}{\Pr}{\F\X} \\
        \cinfzr{\D}{\G{z}_2,\x\of\X}{\Qr}{\Z}
      }{
        \cinfzr{\D}{\G{z}_1 + \G{z}_2}{\Let{\x}{\Pr}{\Qr}}{\Z}
      }
      \inferlabel{let-run-z}[Let-Run$^\mathbb{z}$]
      \\[12pt]
      \inferrule[App-Run$^\mathbb{z}$]{
        \vinfzr{\D}{\G{z}}{\Wr}{\X} \\
        \fun \colon \A \to \B \\\\
        \A^{\star} = \X \\
        \B^{\star} = \Y
      }{
        \cinfzr{\D}{\G{z}}{\apply{\fun}{\Wr}}{\F\Y}
      }
      \inferlabel{app-run-z}[App-Run$^\mathbb{z}$]
      \quad
      \inferrule[Split-Run$^\mathbb{z}$]{
        \vinfzr{\D}{\G{z}_1}{\Wr}{\vProdTypeZ{\X_1}{\X_2}} \\\\
        \cinfzr{\D}{\G{z}_2,\x_1\of\X_1,\x_2\of\X_2}{\Pr}{\Z}
      }{
        \cinfzr{\D}{\G{z}_1 + \G{z}_2}{\Split{\Wr}{\x_1}{\x_2}{\Pr}}{\Z}
      }
      \inferlabel{split-run-z}[Split-Run$^\mathbb{z}$]
      \\[12pt]
      \inferrule[Case-Run$^\mathbb{z}$]{
        \vinfzr{\D}{\G{z}_1}\Wr{}{\VariantTypeZ{\VariantConstructor{\ell_1}{\X_1}\vand\cdots\vand\VariantConstructor{\ell_n}{\X_n}}} \\\\
        \text{for every $1 \leq i \leq n$: } \cinfzr{\D}{\G{z}_2, \x_i : \X_i}{\Pr_i}{\Z}
      }{
        \cinfzr{\D}{\G{z}_1 + \G{z}_2}{
          \Variant{\Wr}{
            \VariantCase{\ell_1}{\x_1}{\Pr_1};
            \cdots;
            \VariantCase{\ell_n}{\x_n}{\Pr_n}
          }
        }{
          \Z
        }
      }
      \inferlabel{case-run-z}[Case-Run$^\mathbb{z}$]
      \\[12pt]
      \inferrule[Loop-Run$^\mathbb{z}$]{
        \vinfzr{\D}{\G{z}}{\Wr}{\X} \\\\
        \cinfzr{\D}{\x \of \X}{\Pr}{\F\VariantTypeZ{\VariantConstructor{\text{next}}{\X}\vand\VariantConstructor{\text{stop}}{\Y}}}
      }{
        \cinfzr{\D}{\G{z}}{\Loop{\Wr}{\x}{\Pr}}{\F \Y}
      }
      \inferlabel{loop-run-z}[Loop-Run$^\mathbb{z}$]
      \quad
      \inferrule[LetBang-Run]{
        \vinfzr{\D}{\G{z}_1}{\Wr}{\BangType{\X}} \\\\
        \cinfzr{\D,\x\of\X}{\G{z}_2}{\Pr}{\Z}
      }{
        \cinfzr{\D}{\G{z}_1 + \G{z}_2}{\LetBang{\x}{\Wr}{\P}}{\Z}
      }
      \inferlabel{letbang-run}[LetBang-Run]
      \\[12pt]
      \inferrule[Create-Run]{
        (\iota\of\IT) \in \MM \\
        \MethodType{\methodid{m}}{\A}{\F\B} \in \MM[\iota]
      }{
        \cinfzr{\D}{\G{z}}{\Creater{\iota}{m}}{\F(\Contr{+}{\A}{\F\B})}
      }
      \inferlabel{create-run}[Create-Run]
      \\[12pt]
      \inferrule[Exec$^{\emptyset}$-Run]{
        \cinfnr{\cdot}{\Mr}{\F\A} \\
        \kontinfr{\kappa}{\Contr{\emptyset}{\A}{\F\B}} \\
        \hinfr{\D}{\G{z}}{\Hr}{\HandlerType{\B}{\bullet}{\Z}}
      }{
        \cinfzr{\D}{\G{z}}{\Execr{\Mr}{\iota}{\kappa}{\Hr}}{\Z}
      }
      \inferlabel{exec-empty-run}[Exec$^{\emptyset}$-Run]
      \\[12pt]
      \inferrule[Exec$^{+}$-Run]{
        \cinfnr{\cdot}{\Mr}{\F\A} \\
        \kontinfr{\kappa}{\Contr{+}{\A}{\F\B}} \\
        \hinfr{\D}{\G{z}}{\Hr}{\HandlerType{\B}{\bullet}{\Z}}
      }{
        \cinfzr{\D}{\G{z}}{\Execr{\Mr}{\iota}{\kappa}{\Hr}}{\Z}
      }
      \inferlabel{exec-nonempty-run}[Exec$^{+}$-Run]
      \\[12pt]
      \inferrule[Handle-Run]{
        \vinfzr{\D}{\G{z}_1}{\Wr_1}{\Contr{+}{\A}{\F\B}} \\
        \vinfzr{\D}{\G{z}_2}{\Wr_2}{\X} \\
        \hinfr{\D}{\G{z}_3}{\Hr}{\HandlerType{\B}{\bullet}{\Z}} \\
        \A^{\star} = \X
      }{
        \cinfzr{\D}{\G{z}_1 + \G{z}_2 + \G{z}_3}{\Handle{\Wr_1}{\Wr_2}{\Hr}}{\Z}
      }
      \inferlabel{handle-run}[Handle-Run]
    \end{array}
    \)
    \bigskip \\
    \figheading{Handler typing} $\quad \boxed{\hinfr{\D}{\G{z}}\Hr\HT}$ $(\kinf{\D}{\VContextKindUn}, \G{z}\of\VContextKind{z}, Q \of \ZHandlerKind)$
    \bigskip \\
    \(
      \begin{array}{c}
      \inferrule[Handler-Run]{
        \SS_{\bullet} \coloneq \set{(\tau\of\e) \in \SS \given \SS[\tau] = \bullet} \\\\
        \cinfzr{\D}{\G{z},x\of{\X}'}{\Pr}{\Z} \\\\
        \text{for all $(\tau \of \e) \in \SS_{\bullet}, (\op\Arity{\Ar{n}}{\Pa{n}}) \in \e$: }\quad
        \cinfzr{\D}{\G{z},\p\of\Pa{z},\k\of\Contr{+}{\Ar{n}}{\F{\A'}}}{\Qr_{\tau,\op}}{\Z} \\
        \Pa{n}^{\star} = \Pa{z} \\
        {\A'}^{\star} = \X'
      }{
        \hinfr{\D}{\G{z}}
        {\set{\returnClause{\x}{\Pr}} \uplus \hOpClauses{\handlerEntry{\tau}{\op}{\p}{\k}{\Qr_{\tau,\op}} \mid (\tau \of \e) \in \SS_{\bullet}, (\op\Arity{\Ar{n}}{\Pa{n}}) \in \e}}
        {\HandlerType{{\A}'}{\bullet}{\Z}}
      }
      \inferlabel{handler-run}[Handler-Run]
      \end{array}
    \)
  \end{center}
  \caption{Type system for runtime terms continued}
  \label{fig:runtime-term-type-system-cont}
\end{figure}

\begin{figure}[htbp]
  \begin{center}
    \figheading{Continuation typing} $\quad \boxed{\kontinfr{\kappa}{\Contr{\emptyset/+}{\A}{\F\B}}}$
    \bigskip \\
    \(
      \begin{array}{c}
      \inferrule[NilCont]{
        ~
      }{
        \kontinfr{\ContNil}{\Contr{\emptyset}{\A}{\F\A}}
      }
      \inferlabel{nilcont}[NilCont]
      \quad
      \inferrule[ConsCont$^{\emptyset}$]{
        \cinfnr{\x\of\A{}_1}{\Mr}{\F\A{}_2} \\
        \kontinfr{\kappa}{\Contr{\emptyset}{\A{}_2}{\F\A{}_3}}
      }{
        \kontinfr{\ContCons{\iota}{\x}{\Mr}{\kappa}}{\Contr{+}{\A{}_1}{\F\A{}_3}}
      }
      \inferlabel{conscont-empty}[ConsCont$^{\emptyset}$]
      \\[12pt]
      \inferrule[ConsCont$^{+}$]{
        \cinfnr{\x\of\A{}_1}{\Mr}{\F\A{}_2} \\
        \kontinfr{\kappa}{\Contr{+}{\A{}_2}{\F\A{}_3}}
      }{
        \kontinfr{\ContCons{\iota}{\x}{\Mr}{\kappa}}{\Contr{+}{\A{}_1}{\F\A{}_3}}
      }
      \inferlabel{conscont-nonempty}[ConsCont$^{+}$]
      \end{array}
    \)
    \bigskip \\
    \figheading{Context typing} $\quad \boxed{\cninfr{\F\A}{\CN\hole}{\F\B} \quad \cninfr{\F\X}{\CZ\hole}{\F\Y}}$
    \bigskip \\
    \(
      \begin{array}{c}
        \inferrule[Hole$^\mathbb{n}$]{
          ~
        }{
          \cninfr{\F\A}{\hole}{\F\A}
        }
        \inferlabel{hole-run-n}[Hole$^\mathbb{n}$]
        \quad
        \inferrule[LetCtxt$^\mathbb{n}$]{
          \cinfnr{\x\of\A_{1}}{\Nr}{\F\A_{2}} \\
          \cninfr{\F\A_{2}}{\CN\hole}{\F\A_{3}}
        }{
          \cninfr{\F\A_{1}}{\CN[\Let{\x}{\hole}{\Nr}]}{\F\A_{3}}
        }
        \inferlabel{letctxt-run-n}[LetCtxt$^\mathbb{n}$]
        \\[12pt]
        \inferrule[Hole$^\mathbb{z}$]{
          ~
        }{
          \czinfr{\F\X}{\hole}{\F\X}
        }
        \inferlabel{hole-run-z}[Hole$^\mathbb{z}$]
        \quad
        \inferrule[LetCtxt$^\mathbb{z}$]{
          \cinfzr{\cdot}{\x\of\X_{1}}{\Qr}{\F\X_{2}} \\
          \czinfr{\F\X_{2}}{\CZ\hole}{\F\X_{3}}
        }{
          \czinfr{\F\X_{1}}{\CZ[\Let{\x}{\hole}{\Qr}]}{\F\X_{3}}
        }
        \inferlabel{letctxt-run-z}[LetCtxt$^\mathbb{z}$]
      \end{array}
    \)
  \end{center}
  \caption{Type system for continuations and contexts}
  \label{fig:runtime-contexts}
\end{figure}

\begin{figure}[htbp]
  \begin{center}
    \(
      \begin{array}{c}
        \inferrule[Method-Run]{
          \Dom[\!\!]{\mu} = \Dom[\!\!]{\MM} \\
          \text{for all $(\iota\of\IT) \in \MM:$} \quad \Dom[\!\!]{\mu[\iota]} = \Dom[\!\!]{\IT} \\\\
          \text{for all $(\iota\of\IT) \in \MM, (\MethodType{\methodid{m}}{\A}{\C}) \in \IT:$}\quad
          \cinfnr{\x\of\A}{\Mr}{\C} \text{ where } \mu[\iota][\methodid{m}] = \x.\ \Mr
        }{
          \infr{\mu}
        }
        \inferlabel{method-run}[Method-Run]
        \\[12pt]
        \inferrule[Tag-Run]{
          \Dom[\!\!]{\sigma} = \Dom[\!\!]{\SS} \\\\
          \text{for all $(\tau\of\E) \in \Dom[\!\!]{\SS}:$}\quad
          (\SS[\tau] = \bullet \Leftrightarrow \sigma[\tau] = \bullet) \wedge (\SS[\tau] = \circ \Leftrightarrow \exists \iota, \vec{op}.\ \sigma[\tau] = \langle\iota, \vec{\op}\rangle)\\\\
          \rule{0pt}{30pt}
          \text{for all $\langle\tau\of\E, \circ\rangle \in \SS:$}
          \left(
            {\begin{aligned}
              &\iota \in \Dom[\!\!]{\RR} \wedge \\[-4pt]
              &\Dom[\!\!]{\vec{\op}} = \Dom[\!\!]{\e} \wedge \\[-4pt]
              &\forall (\op\Arity{\Ar{n}}{\Pa{n}}) \in \e.\, \cinfnr{\p\of\Pa{n}}{\Mr}{\F\Ar{n}} \\[-4pt]
              &\text{where } \sigma[\tau] = \langle\iota, \vec{\op}\rangle, \vec{\op}[\op] = \p.\ \Mr
            \end{aligned}}
          \right)
        }{
          \infr{\sigma}
        }
        \inferlabel{tag-run}[Tag-Run]
        \\[12pt]
        \inferrule[State-Run]{
          \Dom[\!\!]{\rho} = \Dom[\!\!]{\RR} \\
          \text{for all $\left(\iota\of\set{\many{\refr{r}\of\A}}\right) \in \RR:$} \quad \Dom[\!\!]{\rho[\iota]} = \set{\many{\refr{r}}} \\\\
          \text{for all $\left(\iota\of\set{\many{\refr{r}\of\A}}\right) \in \RR, \left(\refr{r}\of\A\right) \in \set{\many{\refr{r}\of\A}}:$}\quad \vinfnr{\cdot}{\rho[\iota][\refr{r}]}{\A}
        }{
          \infr{\rho}
        }
        \inferlabel{state-run}[State-Run]
        \\[12pt]
        \inferrule[Config$^{\emptyset}$-Run$^\mathbb{n}$]{
          \Dom[\!\!]{\MM} \subseteq \Dom[\!\!]{\RR} \\
          \iota \in \Dom[\!\!]{\RR} \\
          \infr{\rho, \mu, \sigma} \\
          \cinfnr{\cdot}{\Mr}{\F\A} \\
          \kontinfr{\kappa}{\Contr{\emptyset}{\A}{\F\B}}
        }{
          \configninfr{\confign{\Mr}{\iota}{\kappa}{\rho}}{F\B}
        }
        \inferlabel{config-empty-run-n}[Config$^{\emptyset}$-Run$^\mathbb{n}$]
        \\[12pt]
        \inferrule[Config$^{+}$-Run$^\mathbb{n}$]{
          \Dom[\!\!]{\MM} \subseteq \Dom[\!\!]{\RR} \\
          \iota \in \Dom[\!\!]{\RR} \\
          \infr{\rho, \mu, \sigma} \\
          \cinfnr{\cdot}{\Mr}{\F\A} \\
          \kontinfr{\kappa}{\Contr{+}{\A}{\F\B}}
        }{
          \configninfr{\confign{\Mr}{\iota}{\kappa}{\rho}}{F\B}
        }
        \inferlabel{config-nonempty-run-n}[Config$^{+}$-Run$^\mathbb{n}$]
        \\[12pt]
        \inferrule[Config-Run$^\mathbb{z}$]{
          \Dom[\!\!]{\MM} \subseteq \Dom[\!\!]{\RR} \\
          \infr{\rho, \mu, \sigma} \\
          \cinfzr{\cdot}{\cdot}{\Pr}{\EnvBodyType}
        }{
          \configzinfr{\configz{\Pr}{\rho}}{\EnvBodyType}
        }
        \inferlabel{config-run-z}[Config-Run$^\mathbb{z}$]
      \end{array}
    \)
  \end{center}
  \caption{Type system for runtime data}
  \label{fig:runtime-data-type-system}
\end{figure}

\begin{lemma}[Substitution lemmas]
  \phantom{for newline}
  \begin{itemize}
    \item If $\vinfnr{\G{n}}{\Vr}{\A}$ and $\vinfnr{\G{n},\x\of\A}{\Vr'}{\B}$, then $\vinfnr{\G{n}}{\substitute{\Vr'}{\for{\Vr}{\x}}}{\B}$.
    \item If $\vinfnr{\G{n}}{\Vr}{\A}$ and $\cinfnr{\G{n},\x\of\A}{\Mr}{\C}$, then $\cinfnr{\G{n}}{\substitute{\Mr}{\for{\Vr}{\x}}}{\C}$.
    \item If $\vinfzr{\D}{\G{z}_{1}}{\Wr}{\X}$ and $\vinfzr{\D}{\G{z}_{2},\x\of\X}{\Wr'}{\Y}$, then $\vinfzr{\D}{\G{z}_{1} + \G{z}_{2}}{\substitute{\Wr'}{\for{\Wr}{\x}}}{\Y}$.
    \item If $\vinfzr{\D}{\G{z}}{\Wr}{\X}$ and $\vinfzr{\D,\x\of\X}{\G{z}}{\Wr'}{\Y}$, then $\vinfzr{\D}{\G{z}}{\substitute{\Wr'}{\for{\Wr}{\x}}}{\Y}$.
    \item If $\vinfzr{\D}{\G{z}_{1}}{\Wr}{\X}$ and $\cinfzr{\D}{\G{z}_{2},\x\of\X}{\Pr}{\Z}$, then $\cinfzr{\D}{\G{z}_{1} + \G{z}_{2}}{\substitute{\Pr}{\for{\Wr}{\x}}}{\Z}$.
    \item If $\vinfzr{\D}{\G{z}}{\Wr}{\X}$ and $\cinfzr{\D,\x\of\X}{\G{z}}{\Pr}{\Z}$, then $\cinfzr{\D}{\G{z}}{\substitute{\Pr}{\for{\Wr}{\x}}}{\Z}$.
  \end{itemize}
  \begin{proof}
    By induction on typing derivations.
  \end{proof}
\end{lemma}

Analogous statements hold for simultaneous substitution.

\begin{lemma}[Weakening lemmas]
  \phantom{for newline}
  \begin{itemize}
    \item If $\vinfnr{\G{n}}{\Vr}{\A}$, then $\vinfnr{\G{n},\y\of\B}{\Vr}{\A}$ for any fresh variable $\y$.
    \item If $\cinfnr{\G{n}}{\Mr}{\C}$, then $\cinfnr{\G{n},\y\of\B}{\Mr}{\C}$ for any fresh variable $\y$.
    \item If $\vinfzr{\D}{\G{z}}{\Wr}{\X}$, then $\vinfzr{\D,\y\of\Y}{\G{z}}{\Wr}{\X}$ for any fresh variable $\y$.
    \item If $\vinfzr{\D}{\G{z}}{\Wr}{\X}$, then $\vinfzr{\D}{\G{z},\y\of\Y}{\Wr}{\X}$ for any fresh variable $\y$.
    \item If $\cinfzr{\D}{\G{z}}{\Pr}{\Z}$, then $\cinfzr{\D,\y\of\Y}{\G{z}}{\Pr}{\Z}$ for any fresh variable $\y$.
    \item If $\cinfzr{\D}{\G{z}}{\Pr}{\Z}$, then $\cinfzr{\D}{\G{z},\y\of\Y}{\Pr}{\Z}$ for any fresh variable $\y$.
  \end{itemize}
  \begin{proof}
    By induction on typing derivations.
    For the environment cases involving substitution of affine variables, the inductive hypothesis can be applied to any premise when multiple exist.
  \end{proof}
\end{lemma}

\begin{lemma}[Value embedding]
  \phantom{for newline}
  \begin{itemize}
    \item If $\vinfzr{\cdot}{\cdot}{\Wr}{\A^{\star}}$, then $\vinfnr{\cdot}{\Wr_{\star}}{\A}$.
    \item If $\vinfnr{\cdot}{\Vr}{\A}$, then for any $\MM$, $\SS$, and $\RR$ we have $\vinfzr{\cdot}{\cdot}{\Vr^{\star}}{\A^{\star}}$.
  \end{itemize}
  \begin{proof}
    By induction on typing derivations.
  \end{proof}
\end{lemma}

\begin{lemma}[Syntax directedness of continuation rules]
  \phantom{for newline}
  \begin{itemize}
    \item Given $\kontinfr{\ContCons{\iota}{\x}{\Mr}{\kappa}}{\Contr{+}{\A}{\F\B}}$, if $\kappa = \ContNil$ then the term was formed with \inferref{conscont-empty} and if $\kappa \neq \ContNil$ then the term was formed with \inferref{conscont-nonempty}.
    \item Given $\cinfzr{\D}{\G{z}}{\Execr{\Mr}{\iota}{\kappa}{\Hr}}{\Z}$, if $\kappa = \ContNil$ then the term was formed with \inferref{exec-empty-run} and if $\kappa \neq \ContNil$ then the term was formed with \inferref{exec-nonempty-run}.
    \item Given $\configninfr{\confign{\Mr}{\iota}{\kappa}{\rho}}{F\B}$, if $\kappa = \ContNil$ then the term was formed with \inferref{config-empty-run-n} and if $\kappa \neq \ContNil$ then the term was formed with \inferref{config-nonempty-run-n}.
  \end{itemize}
  \begin{proof}
    By case analysis the relevant rules.
  \end{proof}
\end{lemma}

\begin{definition}[Context concatenation]
  For $\cninfr{\F\A_1}{\CN_{1}\hole}{\F\A_2}$ and $\cninfr{\F\A_2}{\CN_{2}\hole}{\F\A_3}$, define $\cninfr{\F\A_1}{\CN_{2}[\CN_{1}\hole]}{\F\A_3}$ to be the inductive concatenation of contexts.
\end{definition}

\begin{lemma}[Context filling typing]
  If $\cninfr{\F\A}{\CN\hole}{\F\B}$ and $\cinfnr{\G{n}}{\Mr}{\F\A}$, then $\cinfnr{\G{n}}{\CN[\Mr]}{\F\B}$.
  If $\czinfr{\F\X}{\CZ\hole}{\F\Y}$ and $\cinfzr{\D}{\G{z}}{\Pr}{\F\X}$, then $\cinfzr{\D}{\G{z}}{\CZ[\Pr]}{\F\Y}$.
  \begin{proof}
    By induction on typing derivations for contexts, noting that well-typed contexts do not have or bind any free variables.
  \end{proof}
\end{lemma}

\begin{lemma}[Context decomposition typing]
  If $\cinfnr{\G{n}}{\CN[\Mr]}{\F\B}$, then there exists a normal value type $\A$ such that $\cninfr{\F\A}{\CN\hole}{\F\B}$ and $\cinfnr{\G{n}}{\Mr}{\F\A}$.
  If $\cinfzr{\D}{\G{z}}{\CZ[\Pr]}{\F\Y}$, then there exists an environment value type $\X$ such that $\czinfr{\F\X}{\CZ\hole}{\F\Y}$ and $\cinfzr{\D}{\G{z}}{\Pr}{\F\X}$.
  \begin{proof}
    By induction on typing derivations for contexts, noting that well-typed contexts do not have or bind any free variables.
  \end{proof}
\end{lemma}

\begin{lemma}[Preservation of normal computations]
  If $\cinfnr{\cdot}{\Mr}{\C}$ and $\Mr \breducesto^{\mathbb{n}} \Mr'$, then $\cinfnr{\cdot}{\Mr'}{\C}$
  \begin{proof}
    We proceed by case splitting.
    \paragraph{Case $(\betalet^{\mathbb{n}})$}
    $\Mr = \Let{\x}{\return{\Vr}}{\Nr}$, and so by \inferref{let-run-n} there exist normal value type $\A$ such that $\cinfnr{\cdot}{\return{\Vr}}{\F\A}$ and $\cinfnr{\x\of\A}{\Nr}{\C}$.
    By \inferref{return-run-n}, we obtain $\vinfnr{\cdot}{\Vr}{\A}$, and thus by the substitution lemma, $\cinfnr{\cdot}{\substitute{\Nr}{\for{\Vr}{\x}}}{\C}$ as desired.
    \paragraph{Case $(\betabuiltin^{\mathbb{n}})$}
    $\Mr = \apply{\fun}{\Vr}$, and so by \inferref{app-run-n} there exist normal value types $\A$ and $\B$ such that $\C = \F\B$, $\vinfnr{\cdot}{\Vr}{\A}$, and $\fun \colon \A \to \B$.
    Then by assumption $\vinfnr{\cdot}{\llcorner \apply{\fun}{\Vr} \lrcorner}{\B}$ and so $\cinfnr{\cdot}{\return{\llcorner \apply{\fun}{\Vr} \lrcorner}}{\F\B}$ as desired.
    \paragraph{Case $(\betaprod^{\mathbb{n}})$}
    $\Mr = \Split{\vpair{\Vr_1}{\Vr_2}}{\x_1}{\x_2}{\Nr}$, and so by \inferref{split-run-n} there exist types $\A_1, \A_2$ such that $\vinfnr{\cdot}{\vpair{\Vr_1}{\Vr_2}}{\vProdTypeN{\A_1}{\A_2}}$ and $\cinfnr{\x_1\of\A_1,\x_2\of\A_2}{\Nr}{\C}$.
    By \inferref{pair-run-n}, we obtain $\vinfnr{\cdot}{\Vr_1}{\A_1}$ and $\vinfnr{\cdot}{\Vr_2}{\A_2}$.
    Finally, $\cinfnr{\cdot}{\substitute{\Nr}{\for{\Vr_1}{\x_1},\for{\Vr_2}{\x_2}}}{\C}$ by the substitution lemma, as desired.
    \paragraph{Case $(\betasum^{\mathbb{n}})$}
    $M = \Variant{\inj{\ell}{\Vr}}{\ldots\VariantCase{\ell}{\x}{\Nr}\ldots}$, and so by \inferref{case-run-n} there exist types $\A_{\ell_i}$ for each label $\ell_i$ such that $\vinfnr{\cdot}{\inj{\ell}{\Vr}}{\VariantTypeN{\VariantConstructor{\ell_1}{\A_1}\vand\cdots\vand\VariantConstructor{\ell_n}{\A_n}}}$ and $\cinfnr{\x\of\A_{\ell}}{\Nr}{\C}$.
    By \inferref{inj-run-n}, we obtain $\vinfnr{\cdot}{\Vr}{\A_{\ell}}$.
    Finally, $\cinfnr{\cdot}{\substitute{\Nr}{\for{\Vr}{\x}}}{\C}$ by the substitution lemma, as desired.
    \paragraph{Case $(\betaloop^{\mathbb{n}})$}
    $M = \Loop{\Vr}{\x}{\Nr}$, and so by \inferref{loop-run-n} there exist types $\A$ and $\B$ such that $\vinfnr{\cdot}{\Vr}{\A}$ and $\cinfnr{\x\of\A}{\Nr}{\F\VariantTypeN{\VariantConstructor{\text{next}}{\A}\vand\VariantConstructor{\text{stop}}{\B}}}$.
    Let $\x', \y, \z$ be fresh variables.
    Our aim to to type
    \begin{displaymath}
      \Let
        {\y}
        {\substitute{\Nr}{\for\Vr\x}}
        {
          \Variant{\y}{
                \VariantCase{\text{next}}{\x'}{\Loop{\x'}{\x}{\Nr}}
            \vand\VariantCase{\text{stop}}{\z}{\return{\z}}
          }
        } \eqqcolon \Mr'
    \end{displaymath}
    as $\C$ in the empty context.
    By the substitution lemma, $\cinfnr{\cdot}{\substitute{\Nr}{\for{\Vr}{\x}}}{\F\VariantTypeN{\VariantConstructor{\text{next}}{\A}\vand\VariantConstructor{\text{stop}}{\B}}}$.
    By the weakening lemma, $\cinfnr{\x\of\A,\x'\of\A}{\Nr}{\F\VariantTypeN{\VariantConstructor{\text{next}}{\A}\vand\VariantConstructor{\text{stop}}{\B}}}$, and so by \inferref{loop-run-n} $\cinfnr{\x'\of\A}{\Loop{\x'}{\x}{\Nr}}{\F\VariantTypeN{\VariantConstructor{\text{next}}{\A}\vand\VariantConstructor{\text{stop}}{\B}}}$.
    Then we can weaken $\Loop{\x'}{\x}{\Nr}$ further by $\y\of\VariantTypeN{\VariantConstructor{\text{next}}{\A}\vand\VariantConstructor{\text{stop}}{\B}}$ and form the case computation by \inferref{case-run-n}.
    Finally, we can use \inferref{let-run-n} to obtain $\cinfnr{\cdot}{\Mr'}{\C}$ as desired.
  \end{proof}
\end{lemma}

\begin{lemma}[Preservation of environment computations]
  If $\cinfzr{\cdot}{\cdot}{\Pr}{\Z}$ and $\Pr \breducesto^{\mathbb{z}} \Pr'$, then $\cinfzr{\cdot}{\cdot}{\Pr'}{\Z}$
  \begin{proof}
    We proceed by case splitting.
    \paragraph{Case $(\betalet^{\mathbb{z}})$}
    $\Pr = \Let{\x}{\return{\Wr}}{\Qr}$, and so by \inferref{let-run-z} there exists an environment value type $\X$ such that $\cinfzr{\cdot}{\cdot}{\return{\Wr}}{\F\X}$ and $\cinfzr{\cdot}{\x\of\X}{\Qr}{\Z}$.
    By \inferref{return-run-z}, we obtain $\vinfzr{\cdot}{\cdot}{\Wr}{\X}$, and thus by the substitution lemma, $\cinfzr{\cdot}{\cdot}{\substitute{\Qr}{\for{\Wr}{\x}}}{\Z}$ as desired.
    \paragraph{Case $(\betabuiltin^{\mathbb{z}})$}
    $\Pr = \apply{\fun}{\Wr}$, and so by \inferref{app-run-z} there exist normal value types $\A$, $\B$ and environment value types $\X$, $\Y$ such that $\Z = \F\Y$, $\vinfzr{\cdot}{\cdot}{\Wr}{\X}$, $\fun \colon \A \to \B$, $\A^{\star} = \X$, and $\B^{\star} = \Y$.
    By the first part of the value embedding lemma, $\vinfnr{\cdot}{\Wr_{\star}}{\A}$.
    Therefore, by assumption on built-in functions, $\vinfnr{\cdot}{\llcorner \apply{\fun}{\Wr_{\star}} \lrcorner}{\B}$.
    By the second part of the value embedding lemma, $\vinfzr{\cdot}{\cdot}{(\llcorner \apply{\fun}{\Wr_{\star}} \lrcorner)^{\star}}{\B^{\star}}$.
    Since $\B^{\star} = \Y$, \inferref{return-run-z} yields $\cinfzr{\cdot}{\cdot}{\return{(\llcorner \apply{\fun}{\Wr_{\star}} \lrcorner)^{\star}}}{\F\Y}$, which is exactly the required result.
    \paragraph{Case $(\betaprod^{\mathbb{z}})$}
    $\Pr = \Split{\vpair{\Wr_1}{\Wr_2}}{\x_1}{\x_2}{\Qr}$, and so by \inferref{split-run-z} there exist types $\X_1$, $\X_2$ such that $\vinfzr{\cdot}{\cdot}{\vpair{\Wr_1}{\Wr_2}}{\vProdTypeZ{\X_1}{\X_2}}$ and $\cinfzr{\cdot}{\x_1\of\X_1,\x_2\of\X_2}{\Qr}{\Z}$.
    By \inferref{pair-run-z}, we obtain $\vinfzr{\cdot}{\cdot}{\Wr_1}{\X_1}$ and $\vinfzr{\cdot}{\cdot}{\Wr_2}{\X_2}$.
    Finally, $\cinfzr{\cdot}{\cdot}{\substitute{\Qr}{\for{\Wr_1}{\x_1},\for{\Wr_2}{\x_2}}}{\Z}$ by the substitution lemma, as desired.
    \paragraph{Case $(\betasum^{\mathbb{z}})$}
    $\Pr = \Variant{\inj{\ell}{\Wr}}{\ldots\VariantCase{\ell}{\x}{\Qr}\ldots}$, and so by \inferref{case-run-z} there exist types $\X_{\ell_i}$ for each label $\ell_i$ such that $\vinfzr{\cdot}{\cdot}{\inj{\ell}{\Wr}}{\VariantTypeZ{\VariantConstructor{\ell_1}{\X_1}\vand\cdots\vand\VariantConstructor{\ell_n}{\X_n}}}$ and $\cinfzr{\cdot}{\x\of\X_{\ell}}{\Qr}{\Z}$.
    By \inferref{inj-run-z}, we obtain $\vinfzr{\cdot}{\cdot}{\Wr}{\X_{\ell}}$.
    Finally, $\cinfzr{\cdot}{\cdot}{\substitute{\Qr}{\for{\Wr}{\x}}}{\Z}$ by the substitution lemma, as desired.
    \paragraph{Case $(\betaloop^{\mathbb{z}})$}
    $\Pr = \Loop{\Wr}{\x}{\Qr}$, and so by \inferref{loop-run-z} there exist types $\X$ and $\Y$ such that $\Z = \F\Y$, $\vinfzr{\cdot}{\cdot}{\Wr}{\X}$, and $\cinfzr{\cdot}{\x\of\X}{\Qr}{\F\VariantTypeZ{\VariantConstructor{\text{next}}{\X}\vand\VariantConstructor{\text{stop}}{\Y}}}$.
    Let $\x'$, $\y$, and $\z$ be fresh variables.
    Our aim is to type
    \begin{displaymath}
      \Let
        {\y}
        {\substitute{\Qr}{\for{\Wr}{\x}}}
        {
          \Variant{\y}{
                \VariantCase{\text{next}}{\x'}{\Loop{\x'}{\x}{\Qr}}
            \vand\VariantCase{\text{stop}}{\z}{\return{\z}}
          }
        } \eqqcolon \Pr'
    \end{displaymath}
    as $\Z$ in the empty context.
    By the substitution lemma, $\cinfzr{\cdot}{\cdot}{\substitute{\Qr}{\for{\Wr}{\x}}}{\F\VariantTypeZ{\VariantConstructor{\text{next}}{\X}\vand\VariantConstructor{\text{stop}}{\Y}}}$.
    Also, $\vinfzr{\cdot}{\x'\of\X}{\x'}{\X}$ by \inferref{rvar-run-z}, and so by \inferref{loop-run-z}, $\cinfzr{\cdot}{\x'\of\X}{\Loop{\x'}{\x}{\Qr}}{\F\Y}$.
    Similarly, $\vinfzr{\cdot}{\z\of\Y}{\z}{\Y}$ by \inferref{rvar-run-z}, and hence $\cinfzr{\cdot}{\z\of\Y}{\return{\z}}{\F\Y}$ by \inferref{return-run-z}.
    Therefore, by \inferref{case-run-z} we obtain the case expression, noting that the required contexts are disjoint.
    Finally, we can use \inferref{let-run-z} to obtain $\cinfzr{\cdot}{\cdot}{\Pr'}{\Z}$ as desired.
    \paragraph{Case $(\betabang^{\mathbb{z}})$}
    $\Pr = \LetBang{\x}{{\bang{\Wr}}}{\Qr}$, and so by \inferref{letbang-run} there exists an environment value type $\X$ such that $\vinfzr{\cdot}{\cdot}{{\bang{\Wr}}}{\BangType{\X}}$ and $\cinfzr{\x\of\X}{\cdot}{\Qr}{\Z}$,
    By \inferref{bang-run}, we obtain $\vinfzr{\cdot}{\cdot}{\Wr}{\X}$.
    Thus the substitution lemma for ordinary variables gives $\cinfzr{\cdot}{\cdot}{\substitute{\Qr}{\for{\Wr}{\x}}}{\Z}$, as desired.
  \end{proof}
\end{lemma}

\begin{definition}[Tag variable erasure]
  For environment value $\kinf{\X}{\ValueKind{z}}$ and computation $\kinf{\Z}{\ComputationKind{\T}{z}}$ types, define $(-)^{\bullet}$ inductively to replace all tag variable contexts $\T$ with $\bullet$ i.e.\ the non-trivial cases are $\left(\Cont{\T}{\A}{\C}\right)^{\bullet} \coloneqq \Contr{+}{\A}{\C}$ and $(\HandlerType{\A}{\T}{\Z})^{\bullet} \coloneqq \HandlerType{\A}{\bullet}{\Z^{\bullet}}$.
\end{definition}

Observe that $\kinf{\X^{\bullet}}{\ValueKind{z}}$ and computation $\kinf{\Z^{\bullet}}{\ComputationKind{\bullet}{z}}$.

\begin{lemma}[Static to runtime typing]
  \phantom{for newline}
  \begin{itemize}
    \item If $\vinfn{\G{n}}{\V}{\A}$, then for $\Vr \coloneqq \V$ we have $\vinfnr{\G{n}}{\Vr}{\A}$.
    \item Let $\cinfn[\many{\alpha\of\E}][\many{\instid{i}\of\IT}][\many{\loc{l}\of\B}]{\G{n}}{\M}{\C}$ and fix $\MM$, $\SS$, and $\RR$.
    If $\many{\left\langle\tau\of\E, \bullet/\circ\right\rangle} \subseteq \SS$, $\many{\iota\of\IT} \subseteq \MM$, and $\iota'\of\set{\many{\refr{r}\of\B}} \in \RR$, then for $\Mr \coloneq \substitute{\M}{\many{\for{\tau}{\alpha}}, \many{\for{\refr{r}}{\loc{l}}}, \many{\for{\iota}{\instid{i}}}}$ we have $\cinfnr[\MM][\SS][\RR][\iota']{\G{n}}{\Mr}{\C}$.
    \item If $\vinfz{\D}{\G{z}}{\W}{\X}$, then for any $\MM$, $\RR$, $\SS$ and $\Wr \coloneqq \W$ we have $\vinfzr{\D}{\G{z}}{\Wr}{\X^{\bullet}}$.
    \item Let $\cinfz[\many{\alpha\of\E}][\many{\instid{i}\of\IT}]{\D}{\G{z}}{\P}{\Z}$ and fix $\MM$, $\SS$, and $\RR$.
    If $\set*{\many{\tau\of\E}} =  \set{(\tau'\of\e') \in \SS \given \SS[\tau'] = \bullet}$ and $\many{\iota\of\IT} \subseteq \MM$, then for $\Pr \coloneqq \substitute{\P}{\many{\for{\tau}{\alpha}},\many{\for{\iota}{\instid{i}}}}$ we have $\cinfzr{\D}{\G{z}}{\Pr}{\Z^{\bullet}}$
  \end{itemize}
  \begin{proof}
    By induction of typing derivations.
  \end{proof}
\end{lemma}

\begin{lemma}[Store update preservation]
  If $\infr{\rho}$, $\left(\iota\of\set{\many{\refr{r}\of\A}}\right) \in \RR$, ($\refr{r}\of\A) \in \set{\many{\refr{r}\of\A}}$, and $\vinfnr{\cdot}{\Vr}{\A}$, then $\infr{\rho[\iota][\refr{r} \mapsto \Vr]}$.
  \begin{proof}
    By definition of $\infr{\rho}$.
  \end{proof}
\end{lemma}

\begin{lemma}[Hereditary fresh instances]
  Suppose we have $\left\langle\manyone{\tau_{1}} \mid \manyone{\alpha_{1}}.\ \Exp_{1}\right\rangle \init \langle\iota_{1}, \rho_{1}, \mu_{1}, \sigma_{1} \rangle,$ $\ldots,$ $\left\langle\manyone{\tau_{n}} \mid \manyone{\alpha_{n}}.\ \Exp_{n}\right\rangle \init \langle\iota_{n}, \rho_{n}, \mu_{n}, \sigma_{n} \rangle$.
  Then the domains of $\rho_{1}, \ldots, \rho_{n}$ are pairwise disjoint and the domains of $\mu_{1}, \ldots, \mu_{n}$ are as well.
  \begin{proof}
    By induction on $\init$, observing that at each stage the added $\iota$'s are fresh.
  \end{proof}
\end{lemma}

\begin{lemma}[Hereditary fresh tags]
  Suppose we have $\left\langle\manyone{\tau_{1}} \mid \manyone{\alpha_{1}}.\ \Exp_{1}\right\rangle \init \langle\iota_{1}, \rho_{1}, \mu_{1}, \sigma_{1} \rangle,$ $\ldots,$ $\left\langle\manyone{\tau_{n}} \mid \manyone{\alpha_{n}}.\ \Exp_{n}\right\rangle \init \langle\iota_{n}, \rho_{n}, \mu_{n}, \sigma_{n} \rangle$.
  If the $\manyone{\tau_{1}},\ldots,\manyone{\tau_{n}}$ are all distinct, then the domains of $\sigma_{1}, \ldots, \sigma_{n}$ are pairwise disjoint.
  \begin{proof}
    By induction on $\init$ using the linear typing regime of box expressions and the freshness of the generated tag for the \inferref{siminst} case.
  \end{proof}
\end{lemma}

\begin{lemma}[Disjoint combination of runtime data]
  Suppose
  $\infr[\MM_{1}][\SS_{1}][\RR_{1}]{\rho_{1}, \mu_{1}, \sigma_{1}}$ and
  $\infr[\MM_{2}][\SS_{2}][\RR_{2}]{\rho_{2}, \mu_{2}, \sigma_{2}}$,
  and the domains of $\MM_{1}, \MM_{2}$, $\SS_{1}, \SS_{2}$, and $\RR_{1}, \RR_{2}$ are pairwise disjoint.
  Then
  $\infr[\MM_{1} \cup \MM_{2}][\SS_{1} \cup \SS_{2}][\RR_{1} \cup \RR_{2}]{\rho_{1} \cup \rho_{2}, \mu_{1} \cup \mu_{2}, \sigma_{1} \cup \sigma_{2}}$.
  \begin{proof}
    Each of the typing rules for $\rho$, $\mu$, and $\sigma$ operate point-wise and the domain of each of these data are completely determined by $\MM$, $\SS$, and $\RR$.
  \end{proof}
\end{lemma}

\begin{theorem}[Initialization]
  \label{thm:initialization}
  Let $\delta$ be a finite set of well-typed box declarations.
  If $\binf{\manyone{\alpha\of\e}}{\Exp}{\IT}$ and $\manyone{\tau}$ are distinct, then there exist $\iota$, $\rho$, $\mu$, and $\sigma$ such that $\langle\manyone{\tau}\mid\manyone{\alpha}.\ \Exp\rangle \init \langle \iota, \rho, \mu, \sigma \rangle$.
  If $\binf{\manyone{\alpha\of\e}}{\Exp}{\IT}$ and $\langle\manyone{\tau}\mid\manyone{\alpha}.\ \Exp\rangle \init \langle \iota, \rho, \mu, \sigma \rangle$ for distinct $\manyone{\tau}$, then there exist $\MM$, $\SS$, and $\RR$ such that $\SS_{\bullet} \coloneqq \set{(\tau'\of\e') \in \SS \given \SS[\tau'] = \bullet} = \set{\manyone{\tau\of\e}}$, $\Dom[\!\!]{\MM} \subseteq \Dom[\!\!]{\RR}$, $\iota \in \Dom[\!\!]{\RR}$, and $\infr{\rho, \mu, \sigma}$.
  If $\pinf{\envid{z}(\manyone{\alpha}.\Exp)}$, then there exist $\Pr$, $\rho$, $\mu$, and $\sigma$ such that $\envid{z}(\manyone{\alpha}.\Exp) \init \langle \Pr, \rho, \mu, \sigma \rangle$.
  If $\pinf{\envid{z}(\manyone{\alpha}.\Exp)}$ and $\envid{z}(\manyone{\alpha}.\Exp) \init \langle \Pr, \rho, \mu, \sigma \rangle$, then there exist $\MM$, $\SS$, and $\RR$ such that $\Dom[\!\!]{\MM} \subseteq \Dom[\!\!]{\RR}$, $\infr{\rho, \mu, \sigma}$, and $\cinfzr{\cdot}{\cdot}{\Pr}{\EnvBodyType}$.
  \begin{proof}
    We proceed by induction.
    The two existence statements are trivial as each rule for $\init$ contains only side conditions mentioning freshness.
    Recall that by definition of $\init$, $\text{length}(\manyone{\tau}) = \text{length}(\manyone{\alpha})$.
    \paragraph{Case \inferref{funinst}}
    Let $\binf{\alpha\of\E}{\funinst{\funid{f}}{\alpha}{\many{\V_{\x}}}}{\IT}$, and so by \inferref{fundecl} we have
    \begin{displaymath}
      \left(\func{\funid{f}}{\alpha\of\e}{\many{\x\of\A}}{\many{\assign{(\loc{l}\of\B)}{\V_{\loc{l}}}}}{\manyone{\method{\methodid{m}}{\y_{\methodid{m}}}{\M_{\methodid{m}}}}}\of\FunType{\e}{\many{\A}}{\IT}\right) \in \delta
    \end{displaymath}
    where $\IT = \left\{\manyone{\MethodType{\methodid{m}}{\A_{\methodid{m}}}{\C_{\methodid{m}}}}\right\}$.
    For fresh $\iota$, and $\many{\refr{r}_{\loc{l}}}$ define
    \begin{displaymath}
      \vec{\refr{r}} \coloneqq \set*{\many{\refr{r}_{\loc{l}} \mapsto \V_{\loc{l}}}}_{\many{\loc{l}}} \qquad
      \vec{\methodid{m}} \coloneqq \set*{\methodid{m} \mapsto {y_{\methodid{m}}}.\ {\substitute{\M_{\methodid{m}}}{\for{\tau}{\alpha}, \many{\for{\V_{\x}}{\x}}, \many{\for{\refr{r}_{\loc{l}}}{\loc{l}}}}}}_{\manyone{\methodid{m}}}
    \end{displaymath}
    so that for any $\tau$ we have
    \begin{displaymath}
      \left\langle\tau \mid \alpha.\ \funinst{\funid{f}}{\alpha}{\many{\V_{\x}}}\right\rangle
      \init
      \left\langle
      \iota,
      \rho \coloneqq \set*{\iota \mapsto \vec{\refr{r}}},
      \mu \coloneqq \set*{\iota \mapsto \vec{\methodid{m}}},
      \sigma \coloneqq \set*{\tau \mapsto \bullet}
      \right\rangle.
    \end{displaymath}
    Let $\MM \coloneqq \iota \of \IT$, $\SS \coloneqq \langle\tau\of\e, \bullet\rangle$, and $\RR \coloneqq \iota \of \set{\many{\refr{r}_{\loc{l}}\of\B}}$.
    Clearly $\SS_{\bullet} = \set{\tau\of\e}$, $\Dom[\!\!]{\MM} \subseteq \Dom[\!\!]{\RR}$ and $\iota \in \Dom[\!\!]{\RR}$.
    Finally, by \inferref{fundecl} and the static to runtime typing lemma, we obtain $\infr{\rho,\mu,\sigma}$.

    \paragraph{Case \inferref{proinst}}
    Let $\binf{\manyone{\alpha_1\of\e_1}, \ldots, \manyone{\alpha_n\of\e_n}, \alpha\of\E}{\proinst{\proid{p}}{\alpha}{\many{\V_{\x}}}{\manyone{\Exp_{\instid{i}}}}}{\IT_{\text{out}}}$, and so by \inferref{prodecl} we have
    \begin{displaymath}
      \left(\prot{\proid{p}}{\alpha\of\e}{\many{\x\of\A}}{\manyone{\instid{i}\of\IT_{\text{in}}}}{\many{\assign{(\loc{l}\of\B)}{\V_{\loc{l}}}}}{\manyone{\method{\methodid{m}}{\y_{\methodid{m}}}{\M_{\methodid{m}}}}}\of\ProType{\e}{\many{\A}}{\manyone{\IT_{\text{in}}}}{\IT_{\text{out}}}\right)\in \delta
    \end{displaymath}
    where $\manyone{\instid{i}} = \instid{i}_{1}, \ldots, \instid{i}_{n}$ and $\IT_{\text{out}} = \left\{\manyone{\MethodType{\methodid{m}}{\A_{\methodid{m}}}{\C_{\methodid{m}}}}\right\}$.
    Take any distinct sequence $\manyone{\tau_1}, \ldots, \manyone{\tau_n}$.
    By induction for each $k = 1, \ldots, n$, we have $\langle\manyone{\tau_{k}}\mid\manyone{\alpha_{k}}.\ \Exp_{\instid{i}_{k}}\rangle \init \langle \iota_{\instid{i}_{k}}, \rho_{\instid{i}_{k}}, \mu_{\instid{i}_{k}}, \sigma_{\instid{i}_{k}} \rangle$ producing $\MM_{k}$, $\SS_{k}$, and $\RR_{k}$ such that $(\SS_{k})_{\bullet} = \set{\manyone{\tau_{k}\of\e_{k}}}$, $\Dom[\!\!]{\MM_{k}} \subseteq \Dom[\!\!]{\RR_{k}}$, $\iota_{k} \in \Dom[\!\!]{\RR_{k}}$, and $\infr[\MM_{k}][\SS_{k}][\RR_{k}]{\rho_{k}, \mu_{k}, \sigma_{k}}$.
    By the hereditary fresh instance lemma, the $\MM_{k}$'s have disjoint domains $\Dom[\!\!]{\MM_{k}} = \Dom[\!\!]{\mu_{k}}$, and likewise for the $\RR_{k}$'s.
    By the hereditary fresh tag lemma, the $\SS_{k}$'s also have disjoint domains $\Dom[\!\!]{\SS_{k}} = \Dom[\!\!]{\sigma_{k}}$, as the $\manyone{\tau_{k}}$'s are distinct.

    For fresh $\iota$ and $\many{\refr{r}_{\loc{l}}}$ define
    \begin{displaymath}
      \vec{\refr{r}} \coloneqq \set*{\many{\refr{r}_{\loc{l}} \mapsto \V_{\loc{l}}}}_{\many{\loc{l}}} \qquad
      \vec{\methodid{m}} \coloneqq \set*{\methodid{m} \mapsto {y_{\methodid{m}}}.\ {\substitute{\M_{\methodid{m}}}{\for{\tau}{\alpha}, \many{\for{\V_{\x}}{\x}}, \many{\for{\refr{r}_{\loc{l}}}{\loc{l}}}, \manyone{\for{\iota_{\instid{i}}}{\instid{i}}}}}}_{\manyone{\methodid{m}}}
    \end{displaymath}
    so that for any $\tau$ distinct from $\manyone{\tau_1}, \ldots, \manyone{\tau_n}$ we have
    \begin{gather*}
      \left\langle \manyone{\tau_1}, \ldots, \manyone{\tau_n}, \tau \mid \manyone{\alpha_1}, \ldots, \manyone{\alpha_n}, \alpha.\ \proinst{\proid{p}}{\alpha}{\many{\V_{\x}}}{\Exp_{\instid{i}_1}, \ldots, \Exp_{\instid{i}_n}} \right\rangle
      \init \\
      \left\langle
      \iota,
      \rho \coloneqq
      \set*{%
        \iota \mapsto \vec{\refr{r}}
      } \cup
      \left(\medcup_{\manyone{\instid{i}}} \rho_{\instid{i}}\right),
      \mu \coloneqq
      \set*{%
        \iota \mapsto \vec{\methodid{m}}
      } \cup
      \left(\medcup_{\manyone{\instid{i}}} \mu_{\instid{i}}\right),
      \sigma \coloneqq
      \set*{%
        \tau \mapsto \bullet
      } \cup
      \left(\medcup_{\manyone{\instid{i}}} \sigma_{\instid{i}}\right)
      \right\rangle.
    \end{gather*}
    Let $\MM \coloneqq \MM_{1}, \ldots, \MM_{n}, \iota \of \IT_{\text{out}}$, $\SS \coloneqq \SS_{1}, \ldots, \SS_{n}, \langle\tau\of\e, \bullet\rangle$, $\RR \coloneqq \RR_{1}, \ldots, \RR_{n}, \iota \of \set{\many{\refr{r}_{\loc{l}}\of\B}}$.
    Clearly $\SS_{\bullet} = \set{\manyone{\tau_{1}\of\e_{1}},\ldots,\manyone{\tau_{n}\of\e_n},\tau\of\e}$, $\Dom[\!\!]{\MM} \subseteq \Dom[\!\!]{\RR}$ and $\iota \in \Dom[\!\!]{\RR}$.
    Finally, by \inferref{prodecl}, the static to runtime typing lemma, and the disjoint combination of runtime data lemma, we obtain $\infr{\rho, \mu, \sigma}$ as desired.

    \paragraph{Case \inferref{siminst}}
    Let $\binf{\T_1, \ldots, \T_n, \T', \manyone{\alpha\of\e}}{\siminst{\simid{s}}{\manyone{\alpha}}{\many{\V}}{\Exp_1, \ldots, \Exp_n}{\alpha'}{\Exp'}}{\IT'}$ and so by \inferref{simdecl} we have
    \begin{displaymath}
      \left(\sim{\simid{s}}{\manyone{\alpha\of\e}}{\many{\x\of\A}}{\many{\instid{i}\of\IT}}{\many{\assign{(\loc{l}\of\B)}{\V}}}{\many{\handler{op}{\p_{\op}}{\M_{\op}}}}\of\SimType{\manyone{\e}}{\many{\A}}{\many{\IT}}{\e'}\right) \in \delta
    \end{displaymath}
    where $\many{\instid{i}} = \instid{i}_{1}, \ldots, \instid{i}_{n}$.
    Take any distinct sequence $\manyone{\tau_1}, \ldots, \manyone{\tau_n}, \many{\tau''}, \manyone{\tau}$.
    By induction for each $k = 1, \ldots, n$, we have $\langle\manyone{\tau_{k}}\mid\manyone{\alpha_{k}}.\ \Exp_{\instid{i}_{k}}\rangle \init \langle \iota_{\instid{i}_{k}}, \rho_{\instid{i}_{k}}, \mu_{\instid{i}_{k}}, \sigma_{\instid{i}_{k}} \rangle$ producing $\MM_{k}$, $\SS_{k}$, and $\RR_{k}$ such that $(\SS_{k})_{\bullet} = \set{\manyone{\tau_{k}\of\e_{k}}}$, $\Dom[\!\!]{\MM_{k}} \subseteq \Dom[\!\!]{\RR_{k}}$, $\iota_{k} \in \Dom[\!\!]{\RR_{k}}$, and $\infr[\MM_{k}][\SS_{k}][\RR_{k}]{\rho_{k}, \mu_{k}, \sigma_{k}}$.
    As before, the $\MM_{k}$'s, $\SS_{k}$'s, and $\RR_{k}$'s have pairwise disjoint domains.
    Next, for fresh $\tau'$ and by induction we get that $\left\langle \many{\tau''}, \tau' \mid \many{\alpha''}, \alpha'.\ \Exp'\right\rangle \init \langle \iota', \rho', \mu', \sigma' \rangle$ produces $\MM'$, $\SS'$, and $\RR'$ such that $\SS'_{\bullet} = \set{\many{\tau''\of\e''},\tau'\of\e'}$, $\Dom[\!\!]{\MM'} \subseteq \Dom[\!\!]{\RR'}$, $\iota' \in \Dom[\!\!]{\RR'}$, and $\infr[\MM'][\SS'][\RR']{\rho', \mu', \sigma'}$.
    Furthermore, as before, $\MM'$, $\SS'$, and $\RR'$ have disjoint domains from the $\MM_{k}$'s, $\SS_{k}$'s, and $\RR_{k}$'s respectively.

    For fresh $\iota$ and $\many{\refr{r}_{\loc{l}}}$ define
    \begin{displaymath}
      \vec{\refr{r}} \coloneqq \set*{\many{\refr{r}_{\loc{l}} \mapsto \V_{\loc{l}}}}_{\many{\loc{l}}} \qquad
      \vec{\op} \coloneqq \set*{\op \mapsto \p_{\op}.\ {\substitute{\M_{\op}}{\manyone{\for{\tau}{\alpha}}, \many{\for{\V_{\x}}{\x}}, \many{\for{\refr{r}_{\loc{l}}}{\loc{l}}}, \many{\for{\iota_{\instid{i}}}{\instid{i}}}}}}_{\many{\op}}
    \end{displaymath}
    so that that we have
    \begin{gather*}
      \left\langle\manyone{\tau_{1}}, \ldots, \manyone{\tau_{n}}, \many{\tau''}, \manyone{\tau} \mid \manyone{\alpha_{1}}, \ldots, \manyone{\alpha_{n}}, \many{\alpha''}, \manyone{\alpha}.\ \siminst{\simid{s}}{\manyone{\alpha}}{\many{\V_{\x}}}{\many{\Exp_{\instid{i}}}}{\alpha'}{\Exp'}\right\rangle
      \init \\
      \left\langle
      \iota',
      \rho \coloneqq
      \set*{%
        \iota \mapsto \vec{\refr{r}}
      } \cup
      \rho' \cup \left(\medcup_{\many{\instid{i}}} \rho_{\instid{i}}\right),
      \mu \coloneqq
      \mu' \cup \left(\medcup_{\many{\instid{i}}} \mu_{\instid{i}}\right),
      \sigma \coloneqq
      \set*{%
        \manyone{\tau \mapsto \bullet}
      } \cup
      \sigma'[\tau' \mapsto \langle\iota, \vec{\op} \rangle] \cup
      \left(\medcup_{\many{\instid{i}}} \sigma_{\instid{i}}\right)
      \right\rangle.
    \end{gather*}
    Let $\MM \coloneqq \MM_{1}, \ldots, \MM_{n}, \MM'$, $\SS \coloneqq \SS_{1}, \ldots, \SS_{n}, (\SS'[(\tau'\of\e') \mapsto \circ]), \manyone{\langle\tau\of\e, \bullet\rangle}$, $\RR \coloneqq \RR_{1}, \ldots, \RR_{n}, \RR', \iota \of \set{\many{\refr{r}_{\loc{l}}\of\B}}$.
    Clearly $\SS_{\bullet} = \set{\manyone{\tau_{1}\of\e_{1}},\ldots,\manyone{\tau_{n}\of\e_n},\many{\tau''\of\e''},\manyone{\tau\of\e}}$, $\Dom[\!\!]{\MM} \subseteq \Dom[\!\!]{\RR}$ and $\iota' \in \Dom[\!\!]{\RR}$.
    Finally, by \inferref{simdecl}, the static to runtime typing lemma, and the disjoint combination of runtime data lemma, we obtain $\infr{\rho, \mu, \sigma}$ as desired.

    \paragraph{Case \inferref{envinst}}
    Let $\pinf{\envid{z}(\manyone{\alpha}.\Exp)}$ so that by \inferref{envdecl} we have
    \begin{displaymath}
      \left(\env{\envid{z}}{\instid{i}\of\IT}{\P}\of\EnvType{\manyone{\e}}{\IT}\right) \in \delta.
    \end{displaymath}
    For fresh and distinct $\manyone{\tau}$, we have that $\langle \manyone{\tau} \mid \manyone{\alpha}.\ \Exp \rangle \init \langle \iota, \rho, \mu, \sigma \rangle$ produces $\MM$, $\SS$, and $\RR$ such that $\SS_{\bullet} = \set{\manyone{\tau\of\e}}$, $\Dom[\!\!]{\MM} \subseteq \Dom[\!\!]{\RR}$, $\iota \in \Dom[\!\!]{\RR}$, and $\infr{\rho, \mu, \sigma}$.
    We then have that
    \begin{displaymath}
      \envid{z}(\manyone{\alpha}.\Exp)
      \init
      \left\langle
        \substitute{\P}{\manyone{\for{\tau}{\alpha}},\for{\iota}{\instid{i}}},
        \rho,
        \mu,
        \sigma
      \right\rangle
    \end{displaymath}
    and so by \inferref{envdecl} and the static to runtime typing lemma we have, for $\Pr \coloneqq \substitute{\P}{\manyone{\for{\tau}{\alpha}},\for{\iota}{\instid{i}}}$, that $\cinfzr{\cdot}{\cdot}{\Pr}{\EnvBodyType}$ as desired.
  \end{proof}
\end{theorem}

\begin{lemma}[Captured continuation typing]
  If $\cninfr{\F\A_{1}}{\CN\hole}{\F\A_{2}}$ and
  $\kontinfr{\kappa}{\Contr{\emptyset/+}{\A_{2}}{\F\A_{3}}}$,
  then for every fresh $\x$,
  $\kontinfr{\ContCons{\iota}{\x}{\CN[\return\x]}{\kappa}}{\Contr{+}{\A_{1}}{\F\A_{3}}}$.
  \begin{proof}
    By context filling and by either \inferref{conscont-empty} or \inferref{conscont-nonempty}.
  \end{proof}
\end{lemma}

\begin{theorem}[Preservation of normal configurations]
  If $\configninfr{\confign{\Mr}{\iota}{\kappa}{\rho}}{\F\B}$ and $\confign{\Mr}{\iota}{\kappa}{\rho} \reduceston \confign{\Mr'}{\iota'}{\kappa'}{\rho'}$, then $\configninfr{\confign{\Mr'}{\iota'}{\kappa'}{\rho'}}{\F\B}$.
  \begin{proof}
    Suppose we have $\configninfr{\confign{\Mr}{\iota}{\kappa}{\rho}}{\F\B}$.
    Then by \inferref{config-empty-run-n} or \inferref{config-nonempty-run-n}, there exists a normal value type $\A$ such that
    \begin{gather*}
      \Dom[\!\!]{\MM} \subseteq \Dom[\!\!]{\RR}
      \qquad
      \iota \in \Dom[\!\!]{\RR}
      \qquad
      \infr{\rho, \mu, \sigma}
      \\
      \cinfnr{\cdot}{\Mr}{\F\A}
      \qquad
      \kontinfr{\kappa}{\Contr{\emptyset/+}{\A}{\F\B}}.
    \end{gather*}
    We proceed by case splitting on the derivation of $\confign{\Mr}{\iota}{\kappa}{\rho} \reduceston \confign{\Mr'}{\iota'}{\kappa'}{\rho'}$.

    \paragraph{Case \inferref{cong-conf-n}}
    $\Mr = \CN[\Nr]$, $\Mr' = \CN[\Nr']$, $\iota' = \iota$, $\kappa' = \kappa$, $\rho' = \rho$, and $\Nr \breducesto^{\mathbb{n}} \Nr'$.
    By the context decomposition typing lemma, there exists a normal value type $\A'$ such that $\cninfr{\F\A'}{\CN\hole}{\F\A}$ and $\cinfnr{\cdot}{\Nr}{\F\A'}$.
    By preservation of normal computations, $\cinfnr{\cdot}{\Nr'}{\F\A'}$.
    Hence, by the context filling typing lemma, $\cinfnr{\cdot}{\CN[\Nr']}{\F\A}$.
    Therefore $\configninfr{\confign{\CN[\Nr']}{\iota}{\kappa}{\rho}}{\F\B}$ by whichever of \inferref{config-empty-run-n} or \inferref{config-nonempty-run-n} used.

    \paragraph{Case \inferref{set-conf}}
    $\Mr = \CN[\assign{\refr{r}}{\Vr}]$, $\Mr' = \CN[\return{\vunit}]$, $\iota' = \iota$, $\kappa' = \kappa$, and $\rho' = \rho[\iota][\refr{r} \mapsto \Vr]$.
    By the context decomposition typing lemma, there exists a normal value type $\A'$ such that $\cninfr{\F\A'}{\CN\hole}{\F\A}$ and $\cinfnr{\cdot}{\assign{\refr{r}}{\Vr}}{\F\A'}$.
    By \inferref{set-run}, $\A' = \vUnitTypeN$ and there exists a normal value type $\A_{\refr{r}}$ such that, $(\refr{r}\of\A_{\refr{r}}) \in \RR[\iota]$, and $\vinfnr{\cdot}{\Vr}{\A_{\refr{r}}}$.
    We have $\infr{\rho}$, and so by \inferref{state-run} and the store update preservation lemma we obtain $\infr{\rho'}$.
    By \inferref{return-run-n}, $\cinfnr{\cdot}{\return{\vunit}}{\F\vUnitTypeN}$, and therefore $\cinfnr{\cdot}{\CN[\return{\vunit}]}{\F\A}$ by the context filling typing lemma.
    Hence $\configninfr{\confign{\CN[\return{\vunit}]}{\iota}{\kappa}{\rho'}}{\F\B}$ by whichever of \inferref{config-empty-run-n} or \inferref{config-nonempty-run-n} used.

    \paragraph{Case \inferref{get-conf}}
    $\Mr = \CN[\lookup{\refr{r}}]$, $\Mr' = \CN[\return{\Vr}]$, $\iota' = \iota$, $\kappa' = \kappa$, and $\rho' = \rho$ where $\rho[\iota][\refr{r}] = \Vr$.
    By the context decomposition typing lemma, there exists a normal value type $\A'$ such that $\cninfr{\F\A'}{\CN\hole}{\F\A}$ and $\cinfnr{\cdot}{\lookup{\refr{r}}}{\F\A'}$.
    By \inferref{get-run}, $(\refr{r}\of\A') \in \RR[\iota]$.
    We have $\infr{\rho}$, and so by \inferref{state-run} we obtain $\vinfnr{\cdot}{\rho[\iota][\refr{r}]}{\A'}$ and so $\vinfnr{\cdot}{\Vr}{\A'}$.
    Hence $\cinfnr{\cdot}{\return{\Vr}}{\F\A'}$ by \inferref{return-run-n}, and so $\cinfnr{\cdot}{\CN[\return{\Vr}]}{\F\A}$ by the context filling typing lemma.
    Therefore $\configninfr{\confign{\CN[\return{\Vr}]}{\iota}{\kappa}{\rho}}{\F\B}$ by whichever of \inferref{config-empty-run-n} or \inferref{config-nonempty-run-n} used.

    \paragraph{Case \inferref{call-conf}}
    $\Mr = \CN[\apply{\compidr{\iota'}{m}}{\Vr}]$, $\Mr' = \substitute{\Nr}{\for{\Vr}{\x}}$, $\kappa' = \ContCons{\iota}{\y}{\CN[\return{\y}]}{\kappa}$ where $\mu[\iota'][\methodid{m}] = \x.\ \Nr$.
    By the context decomposition typing lemma, there exists a normal value type $\A_{2}$ such that $\cninfr{\F\A_{2}}{\CN\hole}{\F\A}$ and $\cinfnr{\cdot}{\apply{\compidr{\iota'}{m}}{\Vr}}{\F\A_{2}}$.
    By \inferref{call-run}, there exist a normal value type $\A_{1}$ and an instance type $\IT$ such that $(\iota'\of\IT) \in \MM$, $\MethodType{\methodid{m}}{\A_{1}}{\F\A_{2}} \in \IT$, and $\vinfnr{\cdot}{\Vr}{\A_{1}}$.
    We have $\infr{\mu}$, and hence by \inferref{method-run} $\cinfnr[\MM][\SS][\RR][\iota']{\x\of\A_{1}}{\Nr}{\F\A_{2}}$.
    Therefore $\cinfnr[\MM][\SS][\RR][\iota']{\cdot}{\substitute{\Nr}{\for{\Vr}{\x}}}{\F\A_{2}}$ by the substitution lemma.
    By the captured continuation typing lemma, $\kontinfr{\ContCons{\iota}{\y}{\CN[\return{\y}]}{\kappa}}{\Contr{+}{\A_{2}}{\F\B}}$.
    Also, $(\iota'\of\IT) \in \MM$ and $\Dom[\!\!]{\MM} \subseteq \Dom[\!\!]{\RR}$ imply $\iota' \in \Dom[\!\!]{\RR}$.
    Hence $\configninfr{\confign{\substitute{\Nr}{\for{\Vr}{\x}}}{\iota'}{\ContCons{\iota}{\y}{\CN[\return{\y}]}{\kappa}}{\rho}}{\F\B}$ by \inferref{config-nonempty-run-n}.

    \paragraph{Case \inferref{eff-conf-n}}
    $\Mr = \CN[\operation{\tau}{\op}{\Vr}]$, $\Mr' = \substitute{\Nr}{\for{\Vr}{\p}}$, and $\kappa' = \ContCons{\iota}{\y}{\CN[\return{\y}]}{\kappa}$ where $\sigma[\tau] = \langle \iota', \vec{\op}\rangle$ and $\vec{\op}[\op] = \p.\ \Nr$.
    By the context decomposition typing lemma, there exists a normal value type $\Ar{n}'$ such that $\cninfr{\F\Ar{n}'}{\CN\hole}{\F\A}$ and $\cinfnr{\cdot}{\operation{\tau}{\op}{\Vr}}{\F\Ar{n}'}$.
    By \inferref{operation-run}, there exist an effect $\e$ and a normal value type $\Pa{n}'$ such that $(\tau\of\e) \in \SS$, $(\op\Arity{\Ar{n}'}{\Pa{n}'}) \in \e$, and $\vinfnr{\cdot}{\Vr}{\Pa{n}'}$.
    We have $\infr{\sigma}$, and hence by \inferref{tag-run} we obtain $\iota' \in \Dom[\!\!]{\RR}$ and $\cinfnr[\MM][\SS][\RR][\iota']{\p\of\Pa{n}'}{\Nr}{\F\Ar{n}'}$.
    Therefore $\cinfnr[\MM][\SS][\RR][\iota']{\cdot}{\substitute{\Nr}{\for{\Vr}{\p}}}{\F\Ar{n}'}$ by the substitution lemma.
    By the captured continuation typing lemma, $\kontinfr{\ContCons{\iota}{\y}{\CN[\return{\y}]}{\kappa}}{\Contr{+}{\Ar{n}'}{\F\B}}$.
    Hence $\configninfr{\confign{\substitute{\Nr}{\for{\Vr}{\p}}}{\iota'}{\ContCons{\iota}{\y}{\CN[\return{\y}]}{\kappa}}{\rho}}{\F\B}$ by \inferref{config-nonempty-run-n}.

    \paragraph{Case \inferref{return-conf-n}}
    $\Mr = \return{\Vr}$, $\Mr' = \substitute{\Nr}{\for{\Vr}{\x}}$, and $\kappa = \ContCons{\iota'}{\x}{\Nr}{\kappa'}$.
    By \inferref{return-run-n}, $\vinfnr{\cdot}{\Vr}{\A}$.
    By $\kontinfr{\ContCons{\iota'}{\x}{\Nr}{\kappa'}}{\Cont{\bullet}{\A}{\F\B}}$ and \inferref{conscont-empty} or \inferref{conscont-nonempty}, there exists a normal value type $\A'$ such that $\cinfnr[\MM][\SS][\RR][\iota']{\x\of\A}{\Nr}{\F\A'}$ and $\kontinfr{\kappa'}{\Contr{\emptyset/+}{\A'}{\F\B}}$.
    Therefore $\cinfnr[\MM][\SS][\RR][\iota']{\cdot}{\substitute{\Nr}{\for{\Vr}{\x}}}{\F\A'}$ by the substitution lemma.
    The side condition on $\cinfnr{\x\of\A}{\Nr}{\F\A'}$ gives $\iota' \in \Dom[\!\!]{\RR}$.
    Hence $\configninfr{\confign{\substitute{\Nr}{\for{\Vr}{\x}}}{\iota'}{\kappa'}{\rho}}{\F\B}$ by \inferref{config-empty-run-n} or \inferref{config-nonempty-run-n} depending on the type of $\kappa'$.
  \end{proof}
\end{theorem}

\begin{theorem}[Preservation of environment configurations]
  If $\configzinfr{\configz{\Pr}{\rho}}{\EnvBodyType}$ and $\configz{\Pr}{\rho} \reducestoz \configz{\Pr'}{\rho'}$, then $\configzinfr{\configz{\Pr'}{\rho'}}{\EnvBodyType}$.
  \begin{proof}
    Suppose we have $\configzinfr{\configz{\Pr}{\rho}}{\EnvBodyType}$.
    Then by \inferref{config-run-z}, there exist $\MM$, $\SS$, and $\RR$ such that
    \begin{gather*}
      \Dom[\!\!]{\MM} \subseteq \Dom[\!\!]{\RR}
      \qquad
      \infr{\rho, \mu, \sigma}
      \qquad
      \cinfzr{\cdot}{\cdot}{\Pr}{\EnvBodyType}.
    \end{gather*}
    We proceed by case splitting on the derivation of $\configz{\Pr}{\rho} \reducestoz \configz{\Pr'}{\rho'}$.

    \paragraph{Case \inferref{cong-conf-z}}
    $\Pr = \CZ[\Qr]$, $\Pr' = \CZ[\Qr']$, $\rho' = \rho$, and $\Qr \breducesto^{\mathbb{z}} \Qr'$.
    By the context decomposition typing lemma, there exists an environment value type $\X$ such that $\czinfr{\F\X}{\CZ\hole}{\EnvBodyType}$ and $\cinfzr{\cdot}{\cdot}{\Qr}{\F\X}$.
    By preservation of environment computations, $\cinfzr{\cdot}{\cdot}{\Qr'}{\F\X}$.
    Hence, by the context filling typing lemma, $\cinfzr{\cdot}{\cdot}{\CZ[\Qr']}{\EnvBodyType}$.
    Therefore $\configzinfr{\configz{\CZ[\Qr']}{\rho}}{\EnvBodyType}$ by \inferref{config-run-z}.

    \paragraph{Case \inferref{create-conf}}
    $\Pr = \CZ[\Creater{\iota}{\methodid{m}}]$, $\Pr' = \CZ[\return{\ContCons{\iota}{\x}{\Mr}{\ContNil}}]$, $\rho' = \rho$, and $\mu[\iota][\methodid{m}] = \x.\ \Mr$.
    By the context decomposition typing lemma, there exists an environment value type $\X$ such that $\czinfr{\F\X}{\CZ\hole}{\EnvBodyType}$ and $\cinfzr{\cdot}{\cdot}{\Creater{\iota}{\methodid{m}}}{\F\X}$.
    By \inferref{create-run}, there exist normal value types $\A$ and $\B$ and an instance type $\IT$ such that $\X = \Contr{+}{\A}{\F\B}$, $(\iota\of\IT) \in \MM$, and $\MethodType{\methodid{m}}{\A}{\F\B} \in \MM[\iota]$.
    We have $\infr{\mu}$, and hence by \inferref{method-run} $\cinfnr{\x\of\A}{\Mr}{\F\B}$.
    By \inferref{nilcont} and \inferref{conscont-empty}, $\kontinfr{\ContCons{\iota}{\x}{\Mr}{\ContNil}}{\Contr{+}{\A}{\F\B}}$.
    Therefore $\vinfzr{\cdot}{\cdot}{\ContCons{\iota}{\x}{\Mr}{\ContNil}}{\Contr{+}{\A}{\F\B}}$ by \inferref{cont-run}, and so $\cinfzr{\cdot}{\cdot}{\return{\ContCons{\iota}{\x}{\Mr}{\ContNil}}}{\F\X}$ by \inferref{return-run-z}.
    Hence $\cinfzr{\cdot}{\cdot}{\CZ[\return{\ContCons{\iota}{\x}{\Mr}{\ContNil}}]}{\EnvBodyType}$ by the context filling typing lemma.
    Therefore $\configzinfr{\configz{\CZ[\return{\ContCons{\iota}{\x}{\Mr}{\ContNil}}]}{\rho}}{\EnvBodyType}$ by \inferref{config-run-z}.

    \paragraph{Case \inferref{start-conf}}
    $\Pr = \CZ[\Handle{\ContCons{\iota}{\x}{\Mr}{\kappa}}{\Wr}{\Hr}]$, $\Pr' = \CZ[\Execr{\substitute{\Mr}{\for{\Wr_{\star}}{\x}}}{\iota}{\kappa}{\Hr}]$, and $\rho' = \rho$.
    By the context decomposition typing lemma, there exists an environment value type $\X$ such that $\czinfr{\F\X}{\CZ\hole}{\EnvBodyType}$ and
    \begin{displaymath}
      \cinfzr{\cdot}{\cdot}{\Handle{\ContCons{\iota}{\x}{\Mr}{\kappa}}{\Wr}{\Hr}}{\F\X}.
    \end{displaymath}
    By \inferref{handle-run}, there exist normal value types $\A_{1}$ and $\A_{3}$ and environment value types $\X'$ and $\Y$ such that
    \begin{gather*}
      \vinfzr{\cdot}{\cdot}{\ContCons{\iota}{\x}{\Mr}{\kappa}}{\Contr{+}{\A_{1}}{\F\A_{3}}}
      \qquad
      \vinfzr{\cdot}{\cdot}{\Wr}{\X'}
      \\
      \hinfr{\cdot}{\cdot}{\Hr}{\HandlerType{\Y}{\bullet}{\F\X}}
      \qquad
      \A_{1}^{\star} = \X'
      \qquad
      \A_{3}^{\star} = \Y.
    \end{gather*}
    By \inferref{cont-run} and \inferref{conscont-empty} or \inferref{conscont-nonempty}, there exists a normal value type $\A_{2}$ such that $\cinfnr{\x\of\A_{1}}{\Mr}{\F\A_{2}}$ and $\kontinfr{\kappa}{\Contr{\emptyset/+}{\A_{2}}{\F\A_{3}}}$.
    By the first part of the value embedding lemma, $\vinfnr{\cdot}{\Wr_{\star}}{\A_{1}}$.
    Therefore $\cinfnr{\cdot}{\substitute{\Mr}{\for{\Wr_{\star}}{\x}}}{\F\A_{2}}$ by the substitution lemma.
    Hence $\cinfzr{\cdot}{\cdot}{\Execr{\substitute{\Mr}{\for{\Wr_{\star}}{\x}}}{\iota}{\kappa}{\Hr}}{\F\X}$ by \inferref{exec-empty-run} or \inferref{exec-nonempty-run} depending on the type of $\kappa$.
    Thus $\cinfzr{\cdot}{\cdot}{\CZ[\Execr{\substitute{\Mr}{\for{\Wr_{\star}}{\x}}}{\iota}{\kappa}{\Hr}]}{\EnvBodyType}$ by the context filling typing lemma.
    Therefore
    \begin{displaymath}
      \configzinfr{\configz{\CZ[\Execr{\substitute{\Mr}{\for{\Wr_{\star}}{\x}}}{\iota}{\kappa}{\Hr}]}{\rho}}{\EnvBodyType}
    \end{displaymath}
    by \inferref{config-run-z}.

    \paragraph{Case \inferref{step-conf}}
    $\Pr = \CZ[\Execr{\Mr}{\iota}{\kappa}{\Hr}]$, $\Pr' = \CZ[\Execr{\Mr'}{\iota'}{\kappa'}{\Hr}]$, and $\confign{\Mr}{\iota}{\kappa}{\rho} \reduceston \confign{\Mr'}{\iota'}{\kappa'}{\rho'}$.
    By the context decomposition typing lemma, there exists an environment value type $\X$ such that $\czinfr{\F\X}{\CZ\hole}{\EnvBodyType}$ and $\cinfzr{\cdot}{\cdot}{\Execr{\Mr}{\iota}{\kappa}{\Hr}}{\F\X}$.
    By \inferref{exec-empty-run} or \inferref{exec-nonempty-run}, there exist normal value types $\A$ and $\B$ and an environment value type $\Y$ such that
    \begin{gather*}
      \cinfnr{\cdot}{\Mr}{\F\A}
      \qquad
      \kontinfr{\kappa}{\Contr{\emptyset/+}{\A}{\F\B}}
      \\
      \hinfr{\cdot}{\cdot}{\Hr}{\HandlerType{\Y}{\bullet}{\F\X}}
      \qquad
      \B^{\star} = \Y.
    \end{gather*}
    Hence $\configninfr{\confign{\Mr}{\iota}{\kappa}{\rho}}{\F\B}$ by \inferref{config-empty-run-n} or \inferref{config-nonempty-run-n} using the side condition $\iota \in \Dom[\!\!]{\RR}$ from $\cinfnr{\cdot}{\Mr}{\F\A}$.
    By preservation of normal configurations, $\configninfr{\confign{\Mr'}{\iota'}{\kappa'}{\rho'}}{\F\B}$.
    Therefore there exists a normal value type $\A'$ such that
    \begin{gather*}
      \infr{\rho', \mu, \sigma}
      \qquad
      \cinfnr{\cdot}{\Mr'}{\F\A'}
      \qquad
      \kontinfr{\kappa'}{\Contr{\emptyset/+}{\A'}{\F\B}}.
    \end{gather*}
    Hence $\cinfzr{\cdot}{\cdot}{\Execr{\Mr'}{\iota'}{\kappa'}{\Hr}}{\F\X}$ by \inferref{exec-empty-run} or \inferref{exec-nonempty-run}.
    Thus
    \begin{displaymath}
      \cinfzr{\cdot}{\cdot}{\CZ[\Execr{\Mr'}{\iota'}{\kappa'}{\Hr}]}{\EnvBodyType}
    \end{displaymath}
    by the context filling typing lemma.
    Therefore
    \begin{displaymath}
      \configzinfr{\configz{\CZ[\Execr{\Mr'}{\iota'}{\kappa'}{\Hr}]}{\rho'}}{\EnvBodyType}
    \end{displaymath}
    by \inferref{config-run-z}.

    \paragraph{Case \inferref{return-conf-z}}
    $\Pr = \CZ[\Execr{\return{\Vr}}{\iota}{\ContNil}{\Hr}]$, $\Pr' = \CZ[\substitute{\Pr_{0}}{\for{\Vr^{\star}}{\y}}]$, and $\rho' = \rho$ where $\handlerRet{\Hr} = \y.\ \Pr_{0}$.
    By the context decomposition typing lemma, there exists an environment value type $\X$ such that $\czinfr{\F\X}{\CZ\hole}{\EnvBodyType}$ and $\cinfzr{\cdot}{\cdot}{\Execr{\return{\Vr}}{\iota}{\ContNil}{\Hr}}{\F\X}$.
    By \inferref{exec-empty-run} (using syntax directedness), there exist normal value types $\A$ and $\B$ and an environment value type $\Y$ such that
    \begin{gather*}
      \cinfnr{\cdot}{\return{\Vr}}{\F\A}
      \qquad
      \kontinfr{\ContNil}{\Contr{\emptyset}{\A}{\F\B}}
      \qquad
      \hinfr{\cdot}{\cdot}{\Hr}{\HandlerType{\B}{\bullet}{\F\X}}.
    \end{gather*}
    By \inferref{return-run-n}, $\vinfnr{\cdot}{\Vr}{\A}$.
    By \inferref{nilcont}, we have $\A = \B$.
    By \inferref{handler-run}, $\cinfzr{\cdot}{\y\of\Y}{\Pr_{0}}{\F\X}$ and $\A^{\star}= \Y$.
    Therefore $\vinfzr{\cdot}{\cdot}{\Vr^{\star}}{\Y}$ by the second part of the value embedding lemma.
    Hence $\cinfzr{\cdot}{\cdot}{\substitute{\Pr_{0}}{\for{\Vr^{\star}}{\y}}}{\F\X}$ by the substitution lemma.
    Thus $\cinfzr{\cdot}{\cdot}{\CZ[\substitute{\Pr_{0}}{\for{\Vr^{\star}}{\y}}]}{\EnvBodyType}$ by the context filling typing lemma.
    Therefore $\configzinfr{\configz{\CZ[\substitute{\Pr_{0}}{\for{\Vr^{\star}}{\y}}]}{\rho}}{\EnvBodyType}$ by \inferref{config-run-z}.

    \paragraph{Case \inferref{eff-conf-z}}
    $\Pr = \CZ[\Execr{\CN[\operation{\tau}{\op}{\Vr}]}{\iota}{\kappa}{\Hr}]$,
    $\Pr' = \CZ[\substitute{\Pr_{0}}{\for{\Vr^{\star}}{\p},\for{(\ContCons{\iota}{\z}{\CN[\return{\z}]}{\kappa})}{\k}}]$,
    $\rho' = \rho$, $\tau \in \Dom[\!\!]{\sigma}$, $\sigma[\tau] = \bullet$, $\tau.\op \in \Dom[\!\!]{\Hr}$, $\handlerOp{\Hr}{\tau.\op} = \p,\k.\ \Pr_{0}$, and $\z$ is fresh.
    By the context decomposition typing lemma, there exists an environment value type $\X$ such that $\czinfr{\F\X}{\CZ\hole}{\EnvBodyType}$ and $\cinfzr{\cdot}{\cdot}{\Execr{\CN[\operation{\tau}{\op}{\Vr}]}{\iota}{\kappa}{\Hr}}{\F\X}$.
    By \inferref{exec-empty-run} or \inferref{exec-nonempty-run}, there exist normal value types $\A$ and $\B$ and an environment value type $\Y$ such that
    \begin{gather*}
      \cinfnr{\cdot}{\CN[\operation{\tau}{\op}{\Vr}]}{\F\A}
      \qquad
      \kontinfr{\kappa}{\Contr{\emptyset/+}{\A}{\F\B}}
      \qquad
      \hinfr{\cdot}{\cdot}{\Hr}{\HandlerType{\B}{\bullet}{\F\X}}.
    \end{gather*}
    By the context decomposition typing lemma, there exists a normal value type $\Ar{n}'$ such that $\cninfr{\F\Ar{n}'}{\CN\hole}{\F\A}$ and $\cinfnr{\cdot}{\operation{\tau}{\op}{\Vr}}{\F\Ar{n}'}$.
    By \inferref{operation-run}, there exist an effect $\e$ and a normal value type $\Pa{n}'$ such that $(\tau\of\e) \in \Dom[\!\!]{\SS}$, $(\op\Arity{\Ar{n}'}{\Pa{n}'}) \in \e$, and $\vinfnr{\cdot}{\Vr}{\Pa{n}'}$.
    We have $\infr{\sigma}$, and so by \inferref{tag-run} $\sigma[\tau] = \bullet$ implies $(\tau\of\e) \in \SS_{\bullet}$.
    By \inferref{handler-run}, there exists environment value type $\Pa{z}'$ such that $\Pa{n}'^{\star} = \Pa{z}'$, and $\cinfzr{\cdot}{\p\of\Pa{z}',\k\of\Contr{+}{\Ar{n}'}{\F\B}}{\Pr_{0}}{\F\X}$.
    By the second part of the value embedding lemma, $\vinfzr{\cdot}{\cdot}{\Vr^{\star}}{\Pa{z}'}$.
    By the captured continuation typing lemma, $\kontinfr{\ContCons{\iota}{\z}{\CN[\return{\z}]}{\kappa}}{\Contr{+}{\Ar{n}'}{\F\B}}$.
    Hence $\cinfzr{\cdot}{\cdot}{\substitute{\Pr_{0}}{\for{\Vr^{\star}}{\p},\for{(\ContCons{\iota}{\z}{\CN[\return{\z}]}{\kappa})}{\k}}}{\F\X}$ by the simultaneous substitution lemma.
    Thus $\cinfzr{\cdot}{\cdot}{\CZ[\substitute{\Pr_{0}}{\for{\Vr^{\star}}{\p},\for{(\ContCons{\iota}{\z}{\CN[\return{\z}]}{\kappa})}{\k}}]}{\EnvBodyType}$ by the context filling typing lemma.
    Therefore $\configzinfr{\configz{\CZ[\substitute{\Pr_{0}}{\for{\Vr^{\star}}{\p},\for{(\ContCons{\iota}{\z}{\CN[\return{\z}]}{\kappa})}{\k}}]}{\rho}}{\EnvBodyType}$ by \inferref{config-run-z}.
  \end{proof}
\end{theorem}

\begin{definition}[Reducible computation]
  A computation $\Mr$ (respectively $\Pr$) is \emph{reducible} if it is occurs in the domain of $\breducesto^{\mathbb{n}}$ (respectively $\breducesto^{\mathbb{z}}$).
\end{definition}

\begin{lemma}[Normal computation decomposition]
  Suppose $\cinfnr{\cdot}{\Mr}{\F\A}$.
  Then exactly one of the following holds:
  \begin{itemize}
    \item $\Mr = \CN[\Nr]$ for a unique $\CN$ and a unique reducible $\Nr$;
    \item $\Mr = \CN[\Nr]$ for a unique $\CN$ and a unique $\Nr$ which is one of $\assign{\refr{r}}{\Vr}$, $\lookup{\refr{r}}$, $\apply{\compidr{\iota'}{\methodid{m}}}{\Vr}$, or $\operation{\tau}{\op}{\Vr}$; or
    \item $\Mr = \return{\Vr}$ for a unique $\Vr$.
  \end{itemize}
  \begin{proof}
    By induction on $\Mr$.

    \paragraph{Case \inferref{return-run-n}}
    $\Mr = \return{\Vr}$ is the third option.

    \paragraph{Case \inferref{let-run-n}}
    $\Mr = \Let{\x}{\Mr_1}{\Mr_2}$.
    Then there exists a normal value type $\B$ such that $\cinfnr{\cdot}{\Mr_1}{\F\B}$ and $\cinfnr{\x\of\F\B}{\Mr_2}{\F\A}$.
    We can thus apply the induction hypothesis to $\Mr_1$.
    Suppose $\Mr_1 = \CN_{1}[\Nr_1]$ for a unique reducible $\Nr_1$.
    Then we can take $\CN\hole = \Let{\x}{[\CN_1\hole]}{\Mr_2}$ (context concatenation) and $\Nr = \Nr_1$.
    Suppose $\Mr_1 = \CN_{1}[\Nr_1]$ for a unique $\Nr_1$ which is on of $\assign{\refr{r}}{\Vr}$, $\lookup{\refr{r}}$, $\apply{\compidr{\iota}{\methodid{m}}}{\Vr}$, or $\operation{\tau}{\op}{\Vr}$.
    Then we likewise take $\CN\hole = \Let{\x}{[\CN_1\hole]}{\Mr_2}$ and $\Nr = \Nr_1$.
    Finally, suppose $\Mr_1 = \return{\Vr}$ so that $\Mr = \Let{\x}{\return{\Vr}}{\Mr_2}$.
    Then we take $\CN\hole = \hole$ and $\Nr = \Let{\x}{\return{\Vr}}{\Mr_2}$, which is reducible.

    \paragraph{Cases \inferref{app-run-n},\inferref{split-run-n},\inferref{case-run-n}, \inferref{loop-run-n}}
    Each of these cases has $\Mr$ reducible, and so take $\Nr = \Mr$ and $\CN\hole = \hole$ gives the first option.

    \paragraph{Cases \inferref{operation-run},\inferref{set-run},\inferref{get-run},\inferref{call-run}}
    Taking $\Nr = \Mr$ and $\CN\hole = \hole$ gives us the second option.
  \end{proof}
\end{lemma}

Note that $\Let{\x}{\return{\Vr}}{\Mr}$ can be decomposed as $\Let{\x}{\hole}{\Mr}$ filled with $\return{\Vr}$ or $\hole$ filled with $\Let{\x}{\return{\Vr}}{\Mr}$, but the first decomposition does not match any rule for $\reduceston$ and so does not match any option above.

\begin{theorem}[Progress of normal configurations]
  If $\configninfr{\confign{\Mr}{\iota}{\kappa}{\rho}}{\F\B}$, then exactly one of the following holds:
  \begin{itemize}
    \item $\confign{\Mr}{\iota}{\kappa}{\rho} \reduceston \confign{\Mr'}{\iota'}{\kappa'}{\rho'}$ for some $\Mr'$, $\iota'$, $\kappa'$, and $\rho'$;
    \item $\Mr = \CN[\operation{\tau}{\op}{\Vr}]$ for some $\CN\hole$, $\tau$, $\op$, and $\Vr$ where $\tau \in \Dom[\!\!]{\sigma}$ and $\sigma[\tau] = \bullet$; or
    \item $\Mr = \return{\Vr}$ for some $\Vr$ and $\kappa = \ContNil$.
  \end{itemize}
  \begin{proof}
    Suppose we have $\configninfr{\confign{\Mr}{\iota}{\kappa}{\rho}}{\F\B}$.
    Then by \inferref{config-empty-run-n} or \inferref{config-nonempty-run-n}, there exists a normal value type $\A$ such that
    \begin{gather*}
      \Dom[\!\!]{\MM} \subseteq \Dom[\!\!]{\RR}
      \qquad
      \iota \in \Dom[\!\!]{\RR}
      \qquad
      \infr{\rho, \mu, \sigma}
      \\
      \cinfnr{\cdot}{\Mr}{\F\A}
      \qquad
      \kontinfr{\kappa}{\Contr{\emptyset/+}{\A}{\F\B}}.
    \end{gather*}
    We proceed by case splitting on $\cinfnr{\cdot}{\Mr}{\F\A}$ using the normal computation decomposition lemma.

    \paragraph{Context with reducible}
    The first case is that $\Mr = \CN[\Nr]$ for a unique $\CN$ and a unique reducible $\Nr$.
    Thus there exists an $\Nr'$ such that $\Nr \breducesto^{\mathbb{n}} \Nr'$, and so by \inferref{cong-conf-n} the first option avails us.

    \paragraph{Context with other}
    The second case is that $\Mr = \CN[\Nr]$ for a unique $\CN$ and a unique $\Nr$ which is one of $\assign{\refr{r}}{\Vr}$, $\lookup{\refr{r}}$, $\apply{\compidr{\iota'}{\methodid{m}}}{\Vr}$, or $\operation{\tau}{\op}{\Vr}$.

    \subparagraph{Case $\Nr = \assign{\refr{r}}{\Vr}$:}
    By the context decomposition typing lemma, we have that $\cinfnr{\cdot}{\assign{\refr{r}}{\Vr}}{\F\B'}$ and so by \inferref{set-run} there is a normal value type $\A'$ such that $(\refr{r}\of\A') \in \RR[\iota]$ and $\B' = \vUnitTypeN$.
    Thus, by \inferref{state-run}, $\iota \in \Dom[\!\!]{\RR} = \Dom[\!\!]{\rho}$ and $\refr{r} \in \Dom[\!\!]{\RR[\iota]} = \Dom[\!\!]{\rho[\iota]}$.
    Therefore the first option applies by \inferref{set-conf}.

    \subparagraph{Case $\Nr = \lookup{\refr{r}}$:}
    By the context decomposition typing lemma, we have that $\cinfnr{\cdot}{\lookup{\refr{r}}}{\F\A'}$ for some normal value type $\A'$ and so by \inferref{get-run} we have $(\refr{r}\of\A') \in \RR[\iota]$.
    Thus, by \inferref{state-run}, $\iota \in \Dom[\!\!]{\RR} = \Dom[\!\!]{\rho}$ and $\refr{r} \in \Dom[\!\!]{\RR[\iota]} = \Dom[\!\!]{\rho[\iota]}$.
    Therefore the first option applies by \inferref{get-conf}.

    \subparagraph{Case $\Nr = \apply{\compidr{\iota'}{\methodid{m}}}{\Vr}$:}
    By the context decomposition typing lemma, we have that $\cinfnr{\cdot}{\apply{\compidr{\iota'}{\methodid{m}}}{\Vr}}{\F\B'}$ for some normal value type $\B'$.
    Furthermore, by \inferref{call-run}, we have that $(\iota'\of\IT) \in \MM$ and $\MethodType{\methodid{m}}{\A'}{\F\B'} \in \IT$ for some instance type $\IT$ and normal value type $\A'$.
    Thus, by \inferref{method-run} we have $\iota' \in \Dom[\!\!]{\MM} = \Dom[\!\!]{\mu}$ and $\methodid{m} \in \Dom[\!\!]{\IT} = \Dom[\!\!]{\mu[\iota']}$.
    Therefore the first option applies by \inferref{call-conf}.

    \subparagraph{Case $\Nr = \operation{\tau}{\op}{\Vr}$:}
    By the context decomposition typing lemma, we have that $\cinfnr{\cdot}{\operation{\tau}{\op}{\Vr}}{\F\Ar{n}'}$ for some normal value type $\Ar{n}'$.
    Furthermore, by \inferref{operation-run}, we have $(\tau\of\e) \in \Dom[\!\!]{\SS}$ and $(\op\Arity{\Ar{n}'}{\Pa{n}'}) \in \e$ for some effect type $\e$ and normal value type $\Pa{n}'$.
    Thus, by \inferref{tag-run} we have $(\tau\of\e) \in \Dom[\!\!]{\SS} = \Dom[\!\!]{\sigma}$ and $\SS[\tau]$ is one of $\bullet$ or $\circ$.
    If $\SS[\tau] = \bullet$ then $\sigma[\tau] = \bullet$ by \inferref{tag-run}, and we satisfy the second option.
    Otherwise, $\SS[\tau] = \circ$, and so by \inferref{tag-run} again get that $\sigma[\tau] = \langle\iota', \vec{\op}\rangle$ for some $\iota'$ and $\vec{\op}$ such that $\Dom[\!\!]{\vec{\op}} = \Dom[\!\!]{\e}$.
    Thus, $\op \in \Dom[\!\!]{\e} = \Dom[\!\!]{\vec{\op}}$ and so the first option applies by \inferref{eff-conf-n}.

    \paragraph{Return}
    The third case is that $\Mr = \return{\Vr}$ for a unique $\Vr$.
    If $\kappa = \ContNil$, then we are in the third option.
    Otherwise, $\kappa = \ContCons{\iota'}{\x}{\Nr}{\kappa'}$, and so the first option applies by \inferref{return-conf-n}.
  \end{proof}
\end{theorem}

\begin{lemma}[Environment computation decomposition]
  Suppose $\cinfzr{\cdot}{\cdot}{\Pr}{\F\X}$.
  Then exactly one of the following holds:
  \begin{itemize}
    \item $\Pr = \CZ[\Qr]$ for a unique $\CZ$ and a unique reducible $\Qr$;
    \item $\Pr = \CZ[\Qr]$ for a unique $\CZ$ and a unique $\Qr$ which is one of $\Creater{\iota}{\methodid{m}}$, $\Handle{\kappa}{\Wr}{\Hr}$, or $\Execr{\Mr}{\iota}{\kappa}{\Hr}$; or
    \item $\Pr = \return{\Wr}$ for a unique $\Wr$.
  \end{itemize}
  \begin{proof}
    By induction on $\Wr$, with the same structure as the normal computation decomposition lemma.
  \end{proof}
\end{lemma}

\begin{theorem}[Progress of environment configurations]
  \label{thm:progress-environment}
  If $\configzinfr{\configz{\Pr}{\rho}}{\EnvBodyType}$, then exactly one of the following holds:
  \begin{itemize}
    \item  $\configz{\Pr}{\rho} \reducestoz \configz{\Pr'}{\rho'}$ for some $\Pr'$ and $\rho'$; or
    \item $\Pr = \return{\Wr}$ for some $\Wr$.
  \end{itemize}
  \begin{proof}
    Suppose we have $\configzinfr{\configz{\Pr}{\rho}}{\EnvBodyType}$.
    Then by \inferref{config-run-z} we have
    \begin{gather*}
      \Dom[\!\!]{\MM} \subseteq \Dom[\!\!]{\RR}
      \qquad
      \infr{\rho, \mu, \sigma}
      \qquad
      \cinfzr{\cdot}{\cdot}{\Pr}{\EnvBodyType}.
    \end{gather*}
    We proceed by case splitting on $\cinfzr{\cdot}{\cdot}{\Pr}{\EnvBodyType}$ using the environment computation decomposition lemma.

    \paragraph{Context with reducible}
    The first case is that $\Pr = \CZ[\Qr]$ for a unique $\CZ$ and a unique reducible $\Qr$.
    Thus there exists an $\Qr'$ such that $\Qr \breducesto^{\mathbb{z}} \Qr'$, and so by \inferref{cong-conf-z} the first option avails us.

    \paragraph{Context with other}
    The second case is that $\Pr = \CZ[\Qr]$ for a unique $\CZ$ and a unique $\Qr$ which is one of $\Creater{\iota}{\methodid{m}}$, $\Handle{\kappa}{\Wr}{\Hr}$, or $\Execr{\Mr}{\iota}{\kappa}{\Hr}$.

    \subparagraph{Case $\Qr = \Creater{\iota}{\methodid{m}}$:}
    By the context decomposition lemma, we have $\cinfzr{\cdot}{\cdot}{\Creater{\iota}{\methodid{m}}}{\F\Z}$ and thus by \inferref{create-run} there exist normal value types $\A$ and $\B$ such that $(\iota\of\IT) \in \MM$, $\MethodType{\methodid{m}}{\A}{\F\B} \in \MM[\iota]$, and $\Z = \Contr{+}{\A}{\B}$.
    By \inferref{method-run} we have $\iota \in \Dom[\!\!]{\MM} = \Dom[\!\!]{\mu}$ and $\methodid{m} \in \Dom[\!\!]{\IT} = \Dom[\!\!]{\mu[\iota']}$.
    Therefore the first option applies by \inferref{create-conf}.

    \subparagraph{Case $\Qr = \Handle{\kappa}{\Wr}{\Hr}$:}
    By the context decomposition lemma, we have $\cinfzr{\cdot}{\cdot}{\Handle{\kappa}{\Wr}{\Hr}}{\F\Z}$.
    Thus, using \inferref{handle-run} there exist normal value types $\A$ and $\B$ such that $\vinfzr{\cdot}{\cdot}{\kappa}{\Contr{+}{\A}{\F\B}}$ and so by either \inferref{conscont-empty} or \inferref{conscont-nonempty}, $\kappa = \ContCons{\iota}{\x}{\Mr}{\kappa'}$.
    Therefore the first option applies by \inferref{start-conf}.

    \subparagraph{Case $\Qr = \Execr{\Mr}{\iota}{\kappa}{\Hr}$:}
    By the context decomposition lemma, we have $\cinfzr{\cdot}{\cdot}{\Execr{\Mr}{\iota}{\kappa}{\Hr}}{\F\Z}$.
    Thus, using \inferref{exec-empty-run} or \inferref{exec-nonempty-run} we obtain
    \begin{gather*}
      \cinfnr{\cdot}{\Mr}{\F\A}
      \qquad
      \kontinfr{\kappa}{\Contr{\emptyset/+}{\A}{\F\B}}
    \end{gather*}
    whereby we have $\iota \in \Dom[\!\!]{\RR}$ as a side condition from the typing of $\Mr$.
    We already have $\Dom[\!\!]{\MM} \subseteq \Dom[\!\!]{\RR}$ and $\infr{\rho,\mu,\sigma}$ by \inferref{config-run-z}.
    Thus, we can use either \inferref{config-empty-run-n} or \inferref{config-empty-run-n} as appropriate to obtain
    \begin{displaymath}
      \configninfr{\confign{\Mr}{\iota}{\kappa}{\rho}}{\F\B}.
    \end{displaymath}
    Thus, by the progress of normal configurations theorem, we have precisely one of
    \begin{enumerate}[label=(\roman*)]
      \item $\confign{\Mr}{\iota}{\kappa}{\rho} \reduceston \confign{\Mr'}{\iota'}{\kappa'}{\rho'}$ for some $\Mr'$, $\iota'$, $\kappa'$, and $\rho'$;
      \item $\Mr = \CN[\operation{\tau}{\op}{\Vr}]$ for some $\CN\hole$, $\tau$, $\op$, and $\Vr$ where $\tau \in \Dom[\!\!]{\sigma}$ and $\sigma[\tau] = \bullet$; or
      \item $\Mr = \return{\Vr}$ for some $\Vr$ and $\kappa = \ContNil$.
    \end{enumerate}
    If we have (i), then \inferref{step-conf} applies.
    If we have (iii), then \inferref{return-conf-z} applies.
    If we have (ii), then by \inferref{tag-run} we have that $\sigma[\tau] = \bullet$ implies $\langle\tau\of\e, \bullet\rangle \in \SS$ for some effect type $\e$.
    Furthermore, by \inferref{operation-run} we have that $\op \in \Dom[\!\!]{\e}$.
    Thus, by \inferref{handler-run}, $\Dom[\!\!]{\Hr} = {\set{\tau'.\op' \given (\tau' \of \e') \in \SS_{\bullet}, (\op'\Arity{\Ar{n}'}{\Pa{n}'}) \in \e'}} \ni \tau.\op$ and so \inferref{eff-conf-z} applies.
    Therefore, in all three cases we satisfy the first option.

    \paragraph{Return}
    The third case is that $\Pr = \return{\Wr}$ for a unique $\Wr$ and so we are in the third option.
  \end{proof}
\end{theorem}

Thus, by combining the initialization, progress, and preservation theorems, we obtain type safety.

\begin{theorem}[Type safety]
  \label{thm:type-safety}
  Let $\delta$ be a finite set of well-typed box declarations.
  If $\pinf{\envid{z}(\manyone{\alpha}.\Exp)}$, then there exists $\Pr$, $\rho$, $\mu$, $\sigma$ such that $\envid{z}(\manyone{\alpha}.\Exp) \init \langle \Pr, \rho, \mu, \sigma \rangle$.
  Furthermore, there exist $\MM$, $\SS$, and $\RR$ such that $\configzinfr{\configz{\Pr}{\rho}}{\EnvBodyType}$.
  Finally, any $\reducestoz$-reduction sequence of $\configz{\Pr}{\rho}$ is either infinite or terminates in a configuration of the form $\configz{\return{\Wr}}{\rho'}$ where $\vinfzr{\cdot}{\cdot}{\Wr}{\VariantTypeZ{\VariantConstructor{\text{real}}{\vUnitTypeZ}\vand\VariantConstructor{\text{ideal}}{\vUnitTypeZ}}}$.
\end{theorem}

In other words, every well-typed complete system successfully initializes and executes, producing either a well-typed value or diverging.

\section{Extra code}\label{sec:extra-code}

\begin{figure}[h]
\centering
\begin{subfigure}[t]{0.28\textwidth}
\begin{center}
\begin{lstlisting}[numbers=left,xleftmargin=16pt,breaklines=true]
type signing_key:
  SigKey of string

type verification_key:
  VerKey of string

type message:
  Message of string

type signature:
  Signature of string
\end{lstlisting}
\end{center}
\end{subfigure}%
~
\begin{subfigure}[t]{0.72\textwidth}
\begin{center}
\begin{lstlisting}[numbers=left,xleftmargin=16pt,breaklines=true,firstnumber=13]
define gen() -> verification_key * signing_key:
   return (VerKey("my_secret"), SigKey("my_secret"))

define sign(sk : signing_key, m : message) -> signature:
  match (sk, m):
    case (SigKey(sk'), Message(m')):
      return Signature(sk' ++ ":" ++ m')

define ver(vk : verification_key, m : message, sig : signature) -> bool:
  match (vk, m, sig):
    case (VerKey(vk'), Message(m'), Signature(sig')):
      return (vk' ++ ":" ++ m') = sig'
\end{lstlisting}
\end{center}
\end{subfigure}
\vspace{-9pt}
\caption{Stub digital signature scheme}
\label{fig:sig_scheme}
\end{figure}

\end{document}